\documentclass[11pt,letterpaper]{article}
\usepackage[T1]{fontenc}
\usepackage[margin=1.07in,headheight=15pt,footskip=29pt]{geometry}
\usepackage{amsmath,amssymb,mathtools,amsthm}
\usepackage{newtxtext,newtxmath}
\usepackage{microtype,booktabs,enumitem,array,graphicx,xcolor}
\usepackage{tikz}
\usetikzlibrary{arrows.meta,calc,positioning,fit,backgrounds,decorations.pathreplacing}
\usepackage{titlesec,fancyhdr}
\definecolor{ink}{HTML}{132E49}
\definecolor{teal}{HTML}{09605F}
\definecolor{muted}{HTML}{455C71}
\definecolor{rulecolor}{HTML}{A6BFCA}
\usepackage[font=small,labelfont=bf,labelsep=period]{caption}
\usepackage{xurl}
\usepackage[colorlinks=true,linkcolor=teal,citecolor=teal,urlcolor=teal,
 pdfauthor={Wenjie Jian and Kun He},
 pdftitle={Decidability of the Skolem Problem for Integer Linear Recurrence Sequences},
 bookmarksnumbered=true]{hyperref}
\usepackage{bookmark,aliascnt}
\usepackage[capitalise,nameinlink,noabbrev]{cleveref}
\newtheorem{theorem}{Theorem}[section]
\newaliascnt{lemma}{theorem}
\newtheorem{lemma}[lemma]{Lemma}
\aliascntresetthe{lemma}
\crefname{lemma}{Lemma}{Lemmas}
\Crefname{lemma}{Lemma}{Lemmas}
\newaliascnt{proposition}{theorem}

\aliascntresetthe{proposition}
\crefname{proposition}{Proposition}{Propositions}
\Crefname{proposition}{Proposition}{Propositions}
\newaliascnt{corollary}{theorem}
\newtheorem{corollary}[corollary]{Corollary}
\aliascntresetthe{corollary}
\crefname{corollary}{Corollary}{Corollarys}
\Crefname{corollary}{Corollary}{Corollarys}
\newaliascnt{claim}{theorem}

\aliascntresetthe{claim}
\crefname{claim}{Claim}{Claims}
\Crefname{claim}{Claim}{Claims}
\theoremstyle{definition}
\newaliascnt{definition}{theorem}
\newtheorem{definition}[definition]{Definition}
\aliascntresetthe{definition}
\crefname{definition}{Definition}{Definitions}
\Crefname{definition}{Definition}{Definitions}
\newaliascnt{example}{theorem}
\newtheorem{example}[example]{Example}
\aliascntresetthe{example}
\crefname{example}{Example}{Examples}
\Crefname{example}{Example}{Examples}
\newaliascnt{remark}{theorem}

\aliascntresetthe{remark}
\crefname{remark}{Remark}{Remarks}
\Crefname{remark}{Remark}{Remarks}
\newcommand{\R}{\mathbb{R}}
\newcommand{\Z}{\mathbb{Z}}
\newcommand{\Q}{\mathbb{Q}}
\newcommand{\N}{\mathbb{N}}

\newcommand{\F}{\mathbb{F}}
\newcommand{\Pone}{\mathbb{P}^1}

\newcommand{\ZC}{\mathsf{ZC}}

\newcommand{\ThPlus}{\mathcal{T}^+}
\newcommand{\ThA}{\mathcal{T}(\calA)}

\newcommand{\preceqM}{\preceq_{\mathrm{M}}}
\newcommand{\preceqbl}{\preceq_{\mathrm{bl}}}
\newcommand{\Xrule}{\mathcal{X}}
\newcommand{\Obs}{\mathcal{O}}
\newcommand{\Pline}{P_{\mathrm{line}}}

\newcommand{\calA}{\mathcal{A}}
\newcommand{\calB}{\mathcal{B}}

\newcommand{\calD}{\mathcal{D}}
\newcommand{\calE}{\mathcal{E}}
\newcommand{\calF}{\mathcal{F}}
\newcommand{\calG}{\mathcal{G}}
\newcommand{\calH}{\mathcal{H}}

\newcommand{\calL}{\mathcal{L}}
\newcommand{\calM}{\mathcal{M}}

\newcommand{\calP}{\mathcal{P}}

\newcommand{\calR}{\mathcal{R}}

\newcommand{\calT}{\mathcal{T}}
\newcommand{\calU}{\mathcal{U}}

\newcommand{\calX}{\mathcal{X}}

\newcommand{\calZ}{\mathcal{Z}}

\newcommand{\bsim}{b_{\mathrm{sim}}}

\newcommand{\lker}{\lambda_{\mathrm{ker}}}
\newcommand{\Wrk}{W_{\mathrm{rk}}}

\newcommand{\Cmask}{C_{\mathrm{mask}}}
\newcommand{\Cdim}{C_{\mathrm{dim}}}

\newcommand{\Usub}{\mathcal{U}_0}

\DeclareMathOperator{\rank}{rank}
\DeclareMathOperator{\codim}{codim}

\DeclareMathOperator{\Tr}{Tr}
\DeclareMathOperator{\conv}{conv}
\DeclareMathOperator{\diam}{diam}
\DeclareMathOperator{\per}{per}
\DeclareMathOperator{\wt}{wt}
\DeclareMathOperator{\en}{en}
\DeclareMathOperator{\ord}{ord}
\DeclareMathOperator{\disc}{disc}

\DeclareMathOperator{\st}{st}
\DeclareMathOperator{\Lip}{Lip}
\DeclareMathOperator{\Act}{Act}
\DeclareMathOperator{\im}{im}
\DeclareMathOperator{\id}{id}
\DeclareMathOperator{\Id}{Id}

\DeclareMathOperator{\Gal}{Gal}

\DeclareMathOperator{\GL}{GL}

\DeclareMathOperator{\diag}{diag}

\newcommand{\ind}{\mathbf{1}}

\numberwithin{equation}{section}
\allowdisplaybreaks[2]
\setlist{itemsep=2pt,parsep=1pt,topsep=4pt,leftmargin=*}
\titleformat{\section}{\color{ink}\Large\bfseries}{\thesection}{.65em}{}
\titleformat{\subsection}{\color{ink}\large\bfseries}{\thesubsection}{.65em}{}
\titleformat{\subsubsection}{\color{teal}\normalsize\bfseries}{\thesubsubsection}{.65em}{}
\begin{document}
\pagenumbering{roman}
\thispagestyle{empty}
\pdfbookmark[0]{Decidability of the Skolem problem}{cover}
\noindent{\small\sffamily\color{teal}\bfseries RESEARCH DRAFT\hfill 13 DECEMBER 2026}\par
\noindent{\color{teal}\rule{\linewidth}{.8pt}}
\vspace{16pt}

\begin{center}
{\fontsize{23}{27}\selectfont\bfseries\color{ink}
Decidability of the Skolem Problem\\[4pt]
for Integer Linear Recurrence Sequences\par}
\vspace{16pt}
\begin{tabular*}{.91\linewidth}{@{\extracolsep{\fill}}cc@{}}
\large Wenjie Jian & \large Kun He\\[3pt]
\small Beijing Institute of Technology & \small Renmin University of China\\
\small\texttt{1120233310@bit.edu.cn} & \small\texttt{hekun2023@ruc.edu.cn}
\end{tabular*}
\end{center}
\vspace{12pt}
\begin{center}
\begin{minipage}{.91\linewidth}
\small
{\large\bfseries\color{ink}Abstract}\par\smallskip
We study how to certify that an integer linear recurrence has no further
zeros after a given index. We present a uniform algorithm for computing
its complete zero set in arbitrary order, including repeated roots.
After splitting the recurrence into residue classes, the algorithm enumerates
proofs of upper bounds for the exceptional indices. Failure of this search
would yield an infinite zero in a saturated model. At the scale of this zero
the polynomial coefficients have small height, while distinct exponential
terms remain independent over the relative algebraic closure of the
small-height field. We derive this independence from a joint count of
primes on marked rational lines. The count is enforced by an enumerable
family of finite matrix obstructions, using Witt vector interpolation and
a geometric comparison of rational tensors. The geometric input begins with
a single computer-checked assertion excluding a four-terminal crossing rule.
The argument gives no practical running-time bound.
\end{minipage}
\end{center}
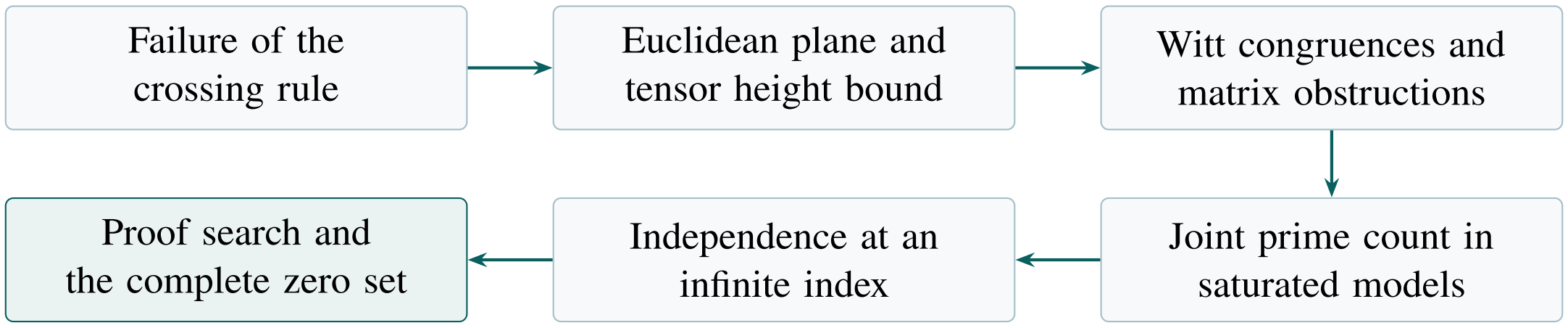
\vspace{12pt}

\begin{center}
\begin{tikzpicture}[every node/.style={font=\small},flow/.style={-{Stealth[length=5pt]},draw=teal,thick},
 box/.style={draw=rulecolor,fill=ink!3,rounded corners=2pt,align=center,minimum height=32pt,text width=4cm,inner sep=3pt}]
\node[box] (a) at (0,1.75) {Failure of the\\crossing rule};
\node[box] (b) at (5,1.75) {Euclidean plane and\\tensor height bound};
\node[box] (c) at (10,1.75) {Witt congruences and\\matrix obstructions};
\node[box] (d) at (10,0) {Joint prime count in\\saturated models};
\node[box] (e) at (5,0) {Independence at an\\infinite index};
\node[box,fill=teal!8,draw=teal] (f) at (0,0) {Proof search and\\the complete zero set};
\draw[flow] (a)--(b);\draw[flow] (b)--(c);\draw[flow] (c)--(d);
\draw[flow] (d)--(e);\draw[flow] (e)--(f);
\end{tikzpicture}
\end{center}

\vfill
\noindent{\color{rulecolor}\rule{\linewidth}{.5pt}}\par
\noindent\small\textbf{\color{ink}AI disclosure and status of this draft.}
GPT-6.3 Astra produced the core proof of the main theorem.
Over the next few weeks, we will revise the entire manuscript for clarity,
precision, and consistency.
\par\smallskip
\noindent The geometric and arithmetic arguments are presented in condensed
form. Only the crossing lemma is imported from Lean.
\normalsize
\clearpage
\pdfbookmark[0]{Contents}{contents}
\begingroup
\linespread{1}\fontsize{9.8}{10.65}\selectfont
\tableofcontents
\endgroup
\clearpage

\pagenumbering{arabic}
\section{The zero-set problem}\label{sec:intro}

Consider the sequence determined by $d\ge1$, integers $a_0,\ldots,a_{d-1}$
with $a_0\ne0$, and initial integers $u_0,\ldots,u_{d-1}$ through
\begin{equation}\label{eq:input}
 u_{n+d}=\sum_{j=0}^{d-1} a_j u_{n+j},\qquad n\in\N=\{0,1,2,\ldots\}.
\end{equation}
Computing successive terms finds a zero whenever one exists. What could make
that computation stop when no zero exists? The Skolem--Mahler--Lech
theorem describes the zero set as a finite union of arithmetic progressions
and a finite exceptional set \cite{survey,bilu}. The description alone
does not tell us how far away the last exception might be.

\begin{theorem}[Uniform computation of the zero set]\label{thm:main}
There is a Turing machine that, on every input \eqref{eq:input}, halts with
an integer $A\ge1$, a set $R\subseteq\{0,\ldots,A-1\}$ and an explicit finite
set $F\subseteq\N$ such that
\[
 \{n\in\N:u_n=0\}=F\ \cup\ \bigcup_{r\in R}(r+A\N).
\]
The machine is independent of the order $d$.
\end{theorem}
\begin{corollary}\label{cor:decision}
The Skolem problem for integer linear recurrences is decidable.
\end{corollary}
\begin{proof}
Accept exactly when $R$ or $F$ is nonempty. A vanishing initial value is
covered, including one at index zero.
\end{proof}

Two elementary extensions are useful. If the characteristic polynomial
is $X^j g(X)$ with $g(0)\ne0$, test the first $j$ terms directly and apply
the theorem to the tail starting at $j$ with characteristic polynomial $g$.
If $g=1$ the tail vanishes identically. For rational data take a positive
common denominator $D$ and set $v_n=D^{n+1}u_n$. Its initial values and
coefficients $a_iD^{d-i}$ are integral, and the zero set is unchanged.

\subsection{The choice of certificate}

Bilu, Luca, Nieuwveld, Ouaknine, Purser and Worrell \cite{bilu} give
certificates for simple recurrences and establish termination under
the exponential local--global principle and a $p$-adic Schanuel hypothesis.
Another approach restricts the indices to universal Skolem sets. Luca,
Maynard, Noubissie, Ouaknine and Worrell \cite{bh} construct such a set of
lower density at least $1/8$. Luca, Ouaknine and Worrell \cite{low} reach
density one and prove a conditional result for unrestricted indices under
a strengthened prime-gap hypothesis. An exceptional zero can still lie in a
set of density zero. This is the issue addressed here by a different kind of
certificate.

After grouping roots whose ratios are roots of unity, fix one surviving
branch $\sum_iP_i(m)\beta_i^m$. The certificate consists of a natural
number $B$ and a formal derivation that the sum is nonzero for $m>B$.
A proposed proof can be checked using finitely many enumerated axioms.
Its existence is a much stronger demand than finiteness of the set of
standard zeros. For instance, a consistent theory could fail to rule out
solutions beyond \emph{every} standard bound in some model. We must
exclude precisely those solutions.

Suppose such a solution occurs at an infinite integer $N$. The crucial
asymmetry is
\[
 h(N)=\log N=o(N),\qquad
 h(\text{each rational coordinate of }\beta_i^N)=O(N).
\]
The first estimate makes the repeated-root factors $P_i(N)$ coefficients
over a small field. The second leaves room for the exponentials to be
independent over that field. The primes supporting the powers belong to a
fixed finite set. The main arithmetic work is to turn this support condition
into linear independence.

\subsection{How the arithmetic enters the search}

We first prove the logical reduction in \cref{sec:algorithm}. The remaining
sections construct a theory meeting its hypothesis. Here are the three
changes of viewpoint that make this possible.
\begin{enumerate}
\item \textbf{Tensor cost.} A bit shared between two sites is assigned the
distance between them. A crossing between opposite corners of a unit
square then costs $2\sqrt2$ in distance units, whereas a pairing along two
opposite edges costs $2$. To turn the gap into a comparison under errors we
need a Euclidean plane in the appropriate spectrum. \Cref{sec:crossing,sec:spectra,sec:height}
obtain the plane and a simultaneous height inequality.
\item \textbf{Finite sentences.} A short description of certain integer
matrices would allow a marked tensor factor to be moved between positions
with incompatible costs. The six-point configuration in \cref{sec:four}
detects the move. The construction in \cref{sec:witt} performs it with
controlled errors using interpolation in truncated Witt coordinates. What
survives for the algorithm is an enumeration of parameter tuples for which
the matrices cannot exist.
\item \textbf{Counting and independence.} In \cref{sec:count}, simultaneous
contacts of several rational points with marked sections are counted once
per prime. A violation would give exactly the forbidden matrices in the
model. A logarithmic Jacobian estimate converts this count into the
independence needed in \cref{sec:algorithm}. The theory's consistency and
its behavior in nonstandard models have separate proofs.
\end{enumerate}

\paragraph{Sources and scope.}
The geometric and arithmetic methods here draw extensively on OpenAI's
work on Euclidean tensor geometry \cite{eg}, arithmetic tensor geometry
\cite{atg}, adelic tensor comparison \cite{adelic}, and the constructions
in its manuscripts on the $abc$ conjecture and Vojta's conjecture
\cite{abc,vojta}. In particular the use of a spectral plane, the block
comparison, the Witt interpolation method and the proof-search viewpoint
have antecedents in those manuscripts. We give a specialized route to
recurrences, with the rational line count as an intermediate goal. We
do not invoke the announced general Diophantine conclusions as theorems.
The exact imported proof term and its mathematical interpretation are
specified in \cref{sec:crossing}. Throughout, $\log$ is natural unless a
base is indicated. A site is a position at which all local tensor indices
are grouped together.

\section{Finding an upper bound by enumerating proofs}\label{sec:algorithm}

There are two logically separate tasks. We can decide by finite algebra which
residue classes vanish identically. For every other class we need a stopping
rule. We first give the rule under a precise hypothesis on a theory $T$.
This isolates the arithmetic assertion the rest of the paper must supply.

\subsection{Removing torsion without removing multiplicities}\label{sec:branches}
\begin{lemma}[Effective branches]\label{lem:branches}
One can compute a finite Galois extension $K/\Q$, an integer $A>0$ and,
for $0\le r<A$, a finite list of nonzero polynomials $P_{ri}\in K[X]$ of
degree less than $d$ and nonzero algebraic integers $\beta_{ri}\in K$ with
\begin{equation}\label{eq:branch}
 u_{Am+r}=\sum_{i=1}^{t_r} P_{ri}(m)\beta_{ri}^{m} \qquad (m\in\N).
\end{equation}
Within a list, the quotient of two distinct indexed bases is never a root of
unity. The subsequence is identically zero exactly when its list is empty.
\end{lemma}
\begin{proof}
Write $f(X)=X^d-\sum_{j<d}a_jX^j$. We give a deliberately slow algorithm
to specify the representation used later in the logical language.
Enumerate monic irreducible $g\in\Z[X]$ together with rational power-basis
coordinates of complete splittings of both $f$ and $g$ over
$K=\Q[\theta]=\Q[X]/(g)$. Bound degrees, coefficients, numerators and
denominators simultaneously at each stage. The tests use rational arithmetic
and reduction modulo $g$. A monic rational factor of a monic integral
polynomial is integral, since primitive integer polynomials have primitive
product by reduction modulo each prime. Evaluate at $\deg g+1$ distinct
integers where $g$ does not vanish. A monic factor must take signed divisor
values there. Interpolate all possibilities and test division and degrees.

For existence take the splitting field of $f$. Each embedding of a partial
tower of root adjunctions extends in as many ways as the degree of the next
step, by separability and splitting. For distinct roots $\alpha_1,\ldots,\alpha_l$,
two different embeddings agree on $\sum_j b^{j-1}\alpha_j$ for only finitely
many integers $b$, since their difference is a nonzero polynomial in $b$.
Avoiding these choices gives an element with as many conjugates as the degree
of the field. It generates the field and an integer multiple has monic integral
minimal polynomial. This supplies the witnesses. The search returns a Galois
field even if the first successful presentation is larger than necessary.

Let $e_j$ be the multiplicity of $\alpha_j$ and $E$ the shift of sequences.
All roots are nonzero by $a_0\ne0$. In
\[
 (E-\lambda)(\alpha^nP(n))
       =\alpha^n\big(\alpha P(n+1)-\lambda P(n)\big)
\]
the degree drops for $\lambda=\alpha$ and is preserved otherwise.
Thus $\alpha_j^n n^k$ for $0\le k<e_j$ are solutions. They are independent,
since applying $\prod_{i\ne j}(E-\alpha_i)^{e_i}$ to an identity isolates
the $j$th group and preserves the degree of any nonzero polynomial in it.
A nonzero polynomial cannot vanish at all nonnegative integers.
The solution space has dimension $d$ by initial conditions. Solving the
first $d$ equations gives $u_n=\sum_j\alpha_j^n Q_j(n)$ in this basis.

For $D=[K:\Q]$ every root of unity in $K$ has order at most
\[
 D\sum_{e=1}^D(2^{D+1}+1)^e .
\]
Indeed, all its distinct powers have monic integral minimal polynomials of
degree at most $D$ and coefficients of modulus at most $2^D$ by the unit
circle bound on their conjugates. Count possible polynomials and then their
roots. Testing up to this bound determines all torsion quotients
$\alpha_i/\alpha_j$ and their orders. Take $A$ to be the least common
multiple of the orders, with empty least common multiple one. Group indices
with the same $\alpha_j^A=\beta_G$ and put
\[
 P_{rG}(X)=\sum_{j\in G}\alpha_j^r Q_j(AX+r).
\]
Delete zero polynomials. If two remaining bases had torsion quotient, the
original quotient would already have had order dividing $A$. The same
shift argument now proves the last assertion.
\end{proof}

\begin{example}[An infinite branch and an isolated zero]\label{ex:branch}
Take $u_n=(1+(-1)^n)(n-4)2^n$. The annihilating polynomial
$(X^2-4)^2$ gives $u_{n+4}=8u_{n+2}-16u_n$ with initial values
$(-8,0,-16,0)$. The two roots merge after squaring. The odd list is empty,
whereas the even list gives $u_{2m}=4(m-2)4^m$. The output is
$(1+2\N)\cup\{4\}$. Even here, discarding the polynomial factor
on the surviving branch would lose a zero.
\end{example}

\subsection{The exact hypothesis used by the search}

Write $\ZC$ for ZFC with the schema of replacement removed, retaining full
separation and choice. Work externally with a first-order model $M$ of this
theory. A star denotes the objects or operations of $M$ viewed from outside.
At an internal real $H$ greater than every standard integer, write $O(H)$ for
an absolute bound by some standard multiple of $H$, and $o(H)$ for a bound
by every positive standard rational multiple. For a reduced internal rational
$a/b$ put $h(a/b)=\log\max(|a|,|b|)$, and form the external fields
\[
 k=\{x\in{}^*\Q:h(x)=o(H)\},\qquad L=\{x\in{}^*\Q:h(x)=O(H)\}.
\]
The product and sum bounds for rational heights give closure. For a
standard finite Galois extension $K/\Q$ presented in the rational power basis
$1,\theta,\ldots,\theta^{[K:\Q]-1}$ of an algebraic integer $\theta$
generating $K$, let
$k'$ be the relative algebraic closure of $k$ in $^*K$.
The irreducibility test in \cref{lem:branches} also works inside $M$ for
each fixed standard monic integral polynomial. All divisors of a nonzero
standard integer are standard, so interpolation turns any internal
factorization into a standard one. Scaling the variable gives the same
conclusion for monic rational polynomials.

\begin{definition}[Small support]\label{def:support}
A theory $T\supseteq\ZC$ has property $\mathsf{S}$ if the following holds
in every countably saturated model of $T$ at every such $H$ and for every
such $K$. Let $y_1,\ldots,y_t\in({}^*K)^\times$ be a standard finite
family whose rational coordinates lie in $L$. Suppose there is an internally
finite set $S_0$ of rational places containing infinity, with
\[
 s(S_0)=\sum_{p\in S_0,\ p<\infty}\log p=o(H),
\]
such that $|y_i|_v=1$ at every internal extension of every finite place outside
$S_0$. If $y_i/y_j\notin k'$ for $i\ne j$, then the $y_i$ are linearly
independent over $k'$.
\end{definition}

Countable saturation means that each countable, finitely satisfiable
type with parameters is realized. The property is a statement \emph{about}
models. There is no predicate for $k$ or for standardness in the search
language. Only a single instance $H=N$ at a hypothetical infinite zero $N$
will be needed.

\subsection{Powers at an infinite index}

\begin{lemma}\label{lem:power}
If $N\in{}^*\N$ exceeds every standard integer and $\alpha\in K^\times$
is standard and has infinite multiplicative order, then $\alpha^N$ is
transcendental over $k$ at scale $H=N$.
\end{lemma}
\begin{proof}
Suppose otherwise. Clearing the finitely many denominators in a relation
over $k$ gives
\[
 P(\alpha^N)=0,\quad P(Y)=bY^s+\sum_{i<s}b_iY^i,\quad
 b\in{}^*\N_{>0},\quad b_i\in{}^*\Z,\quad
 \log B=o(N),\quad B=\max(b,\max_{i<s}|b_i|).
\]
The degree $s$ is standard. Write $f=X^q+c_1X^{q-1}+\cdots+c_q$ for the
standard monic minimal polynomial of $\alpha$. By internal irreducibility,
$f$ divides $P(X^N)$ internally. For each complex conjugate $\lambda$ of
$\alpha$ we have $P(\lambda^N)=0$ in the internal complex numbers.
Internally, existence of the roots follows by minimizing the modulus of a
polynomial on a sufficiently large square, outside which the leading term
dominates. Successive bisections in both coordinates preserve the infimum
on some subsquare and give a common point by completeness. At a nonzero
minimum, divide by the value and write the expansion as $1+az^j+\cdots$.
For $j=2^h l$ with $l$ odd choose $v\in\{\pm1,\pm i\}$ with
$\Re(av^l)<0$ and take $h$ successive square roots of $v$. A sufficiently
small positive multiple of the resulting direction decreases the modulus
squared. One can now factor out a linear term and repeat.

First we show $c_j\in\Z$. Take the positive internal real $w$ with $w^N=b$.
Every $w\lambda$ satisfies the monic integral equation
\[
 X^{Ns}+\sum_{i<s} b_i b^{s-1-i} X^{Ni}=0 .
\]
Hence $w^jc_j$ is integral over $^*\Z$ in the internal sense, by elementary
symmetric functions. To justify closure under sums and products even for
this degree, a finite list of integral elements generates a ring spanned as
a module by the monomials with each exponent below its monic degree.
Multiplication on this generating list is represented by an integer matrix.
The list includes $1$, so the adjugate identity for the matrix minus the
multiplier times the identity gives a monic equation for the multiplier.
Determinants use finite sums over permutations, valid for internal sizes by
induction. The rational algebraic integer $(w^jc_j)^N=b^jc_j^N$ is
therefore an integer. A standard reduced denominator $d_j>1$ of $c_j$
would imply $d_j^N\mid b^j$ and $N\log 2\le j\log b$, which is impossible.

Now set $R=q(2\cdot 3^q+1)^q+1$. If all $q$ roots $\lambda_i$ satisfied
$|\lambda_i|\le1+1/(2R)$, then $|\lambda_i^m|\le2$ for $1\le m\le R$
by the binomial expansion. The monic polynomials
\[
 F_m(X)=\prod_{i=1}^q(X-\lambda_i^m)
\]
have integral coefficients. Indeed they are the characteristic polynomials
of multiplication by $X^m$ in the power basis modulo $f$, as is seen by
diagonalizing via evaluation at the distinct roots. Evaluation at
$\alpha$ gives a nonzero left eigenvector with eigenvalue $\alpha^m$,
so $F_m(\alpha^m)=0$. Each coefficient has
modulus at most $3^q$. The resulting polynomials can accommodate at most
$q(2\cdot3^q+1)^q$ distinct roots in $^*K$, yet $\alpha,\ldots,\alpha^R$
are distinct by standard finite computations. Thus some
$|\lambda_i|>1+1/(2R)$. The leading term of $P$ bounds every root by
$1+sB$ in modulus. We get
\[
 N\log(1+1/(2R))<\log|\lambda_i^N|\le\log(1+sB)=o(N),
\]
a contradiction.
\end{proof}

The internal constructions just used require no replacement. Separation
on $\omega$ gives induction for formulas with parameters. Finite computations
using a fixed set of states $U$ can be coded by subsets of $\omega\times U$,
and a unique sequence of states can be collected by separation. Matrices,
permutations and lists use finitely many such power sets. Dedekind cuts and
unions of bounded families of cuts give the internal completeness used above.

\subsection{Termination and correctness are different assertions}

\begin{theorem}[Proof search]\label{thm:search}
Given an enumerator for a consistent, computably enumerable first-order
theory $T\supseteq\ZC$ with property $\mathsf S$, one can uniformly compute
the complete zero set in \cref{thm:main}.
\end{theorem}
\begin{proof}
Fix a nonempty list from \eqref{eq:branch} and drop $r$ from its coefficients.
Write $\Phi_r(m)$ for the set-theoretic formula that all rational coordinates
of $\sum_iP_i(m)\beta_i^m$ vanish. The power basis and multiplication table
are fixed rational data. A witness for powering is the table of successive
products starting with $1$ and ending after $m$ multiplications. All fixed
data can thus be encoded by numerals. We do not need $T$ to establish
the branch decomposition. The search target, for a standard integer $B\ge0$,
is a proof in $T$ of
\begin{equation}\label{eq:certificate}
 \sigma_r(B)\ :=\ \forall m\in\omega\,
   \big(m>\overline B\ \Longrightarrow\ \neg\Phi_r(m)\big).
\end{equation}

\paragraph{Excluding infinite witnesses.}
Take any countably saturated $M\models T$ and any infinite $N\in{}^*\N$.
Put $H=N$ and $y_i=\beta_i^N$. Write the matrix of multiplication by $\beta_i$
as $D_i/q_i$ with $D_i$ integral and $q_i>0$. For a standard integer $C\ge2$
dominating all $q_i$ and all absolute row sums of the $D_i$, the coordinates
of $D_i^Ne_1/q_i^N$ have height at most $N\log C$ by internal induction.
Here $e_1$ represents $1$. Thus these coordinates lie in $L$.

Let $S_0$ consist of infinity and the denominator primes of the coordinates
of $\beta_i$ and $\beta_i^{-1}$ for every $i$. This standard finite set has
$s(S_0)=o(N)$. At any internal extension of a finite place outside $S_0$, the
integral generator $\theta$ has absolute value at most one by its monic
equation. The ultrametric inequality follows also for an extension initially
given as an absolute value, by expanding $(a+b)^m$, taking $m$th roots
and letting $m$ grow internally. Both $\beta_i$ and its inverse therefore have
absolute value at most one. This gives the unit condition for $y_i$.
Finally \cref{lem:power} applied to $\beta_i/\beta_j$ shows that
$y_i/y_j\notin k'$ for $i\ne j$.

By property $\mathsf S$ the $y_i$ are independent over $k'$. Since
$\log N=o(N)$, the integer $N$ lies in $k$, so $P_i(N)\in k'$.
A nonzero rational coordinate polynomial of $P_i$ cannot vanish at $N$,
as its leading term dominates all lower terms beyond a standard threshold.
Consequently $M\models\neg\Phi_r(N)$. This argument includes a one-term list.

\paragraph{Why some proof exists.}
If no $\sigma_r(B)$ were provable, the theory with a fresh constant $c$
\[
 T\ \cup\ \{c\in\omega,\Phi_r(c)\}\ \cup\
           \{c>\overline j:j\in\N\}
\]
would be consistent. A finite contradiction would use only finitely many
lower bounds. Taking their maximum (or zero) and generalizing on the fresh
constant would give \eqref{eq:certificate}. By completeness the extended
theory has a model $M_0$. Explicitly, decide the sentences in a countable
language with spare constants one at a time, preserving consistency, and
add a fresh witness for each existential sentence chosen. A contradiction
using that witness would generalize to the negation of the chosen sentence.
The union stays consistent by finiteness of proofs. Closed terms modulo
provable equality give the model, by induction on formulas using the
witnesses at the existential step.

Take a nonprincipal ultrafilter $\mathcal U$ on the external $\N$ extending
the cofinite filter. The ultrapower $M_0^\N/\mathcal U$ satisfies the same
sentences by induction on formulas, choosing witnesses coordinatewise at
the existential step. For saturation, represent all parameters of a finitely
satisfiable list $\psi_1,\psi_2,\ldots$ by sequences. Let $A_n$ consist of
coordinates $j\ge n$ where the first $n$ formulas have a common witness.
The $A_n$ decrease and belong to $\mathcal U$. At $j$ choose a witness
for the largest such $n\le j$, allowing $n=0$. The resulting sequence
satisfies each $\psi_n$ at least on $A_n$. Forgetting the constant leaves
a countably saturated model of $T$ in which its former value is an infinite
zero, contrary to the preceding paragraph.

\paragraph{Why every proof found is safe.}
If some standard $m>B$ satisfied $\Phi_r(m)$, its finite tables would give
a proof in $\ZC$ of $\Phi_r(\overline m)$ and of $\overline m>\overline B$.
This contradicts consistency of $T$ whenever $T\vdash\sigma_r(B)$.
The argument uses no general soundness assumption about the arithmetic of $T$.

\begin{figure}[htbp]
\hrule\smallskip
\noindent\textbf{Algorithm 1.}\quad Complete zero set, with a fixed enumerator for $T$
\begin{enumerate}[label=\arabic*.,leftmargin=1.65em]
\item Compute the lists of \cref{lem:branches}. Initialize $F=R=\varnothing$.
\item For each $0\le r<A$, if the list is empty, insert $r$ in $R$ and continue.
\item Otherwise, at stage $j=0,1,\ldots$, use axioms seen in the first $j$ steps
of the enumerator. Check all proof codes and bounds $B$ at most $j$ for
a derivation of \eqref{eq:certificate}. Stop this search on its first success.
\item For this $r$, evaluate $u_{Am+r}$ exactly for $0\le m\le B$ and insert
the vanishing indices $Am+r$ in $F$. Continue with the next list.
\item Return $(A,R,F)$, including $A$ even when $R$ is empty.
\end{enumerate}
\hrule
\end{figure}

Every required proof is finite and each of its finitely many axioms eventually
appears. Thus each search terminates. The bounds are valid by consistency,
the prefix tests use the original recurrence, and the empty lists are exact
by \cref{lem:branches}. This proves the claim.
\end{proof}

\section{The four-terminal input}\label{sec:crossing}

The one imported formal result is a statement about integer tables.
We give its quantifiers before introducing any spectral machinery.
Set $[w]_2=\{0,\ldots,2^w-1\}$ for $w\in\N$. For $x\in[w]_2^4$
put $X(x)=\ind_{x_1=x_3,\ x_2=x_4}$.
A term $t$ of width $w$ consists of two nonnegative integers $u,v$
with $u+v\le w$, an integer $e_t$ and four tables
$t_k:[w]_2\times[u]_2\times[v]_2\to\Z$. Define
\[
 U_t(x)=\sum_{i,j\in[u]_2}\sum_{a,b\in[v]_2}
 t_1(x_1,i,b)t_2(x_2,i,a)t_3(x_3,j,a)t_4(x_4,j,b).
\]
Call a term $C$-bounded if $|e_t|\le Cw$ and all table entries
have modulus at most $2^{Cw}$. One may take $u=0$ or $v=0$ since
a zero-width index has one value.

\begin{figure}[htbp]
\centering
\begin{tikzpicture}[x=1cm,y=1cm,
 site/.style={draw=ink,fill=white,circle,minimum size=16pt,inner sep=1pt,font=\small},
 edge/.style={line width=1.15pt,draw=teal}]
\foreach \x/\n in {0/L,7/R}{
 \coordinate (\n1) at (\x,2.2);
 \coordinate (\n2) at (\x+3.25,2.2);
 \coordinate (\n3) at (\x+3.25,0);
 \coordinate (\n4) at (\x,0);}
\draw[edge] (L1)--(L3);
\draw[edge,preaction={draw=white,line width=4pt}] (L2)--(L4);
\draw[edge] (R1)--node[above]{$i$}(R2)--node[right]{$a$}(R3)
  --node[below]{$j$}(R4)--node[left]{$b$}(R1);
\foreach \i in {1,2,3,4}{
 \node[site] at (L\i) {$x_{\i}$};
 \node[site] at (R\i) {$t_{\i}$};}
\node at (1.625,-.83) {\small Two independent labels};
\node at (8.625,-.83) {\small A square contraction};
\end{tikzpicture}
\caption{On the left the crossing is not a vertex. On the right each
table sees one external label and the two incident edge labels. Opposite
edges have equal widths.}\label{fig:cross}
\end{figure}
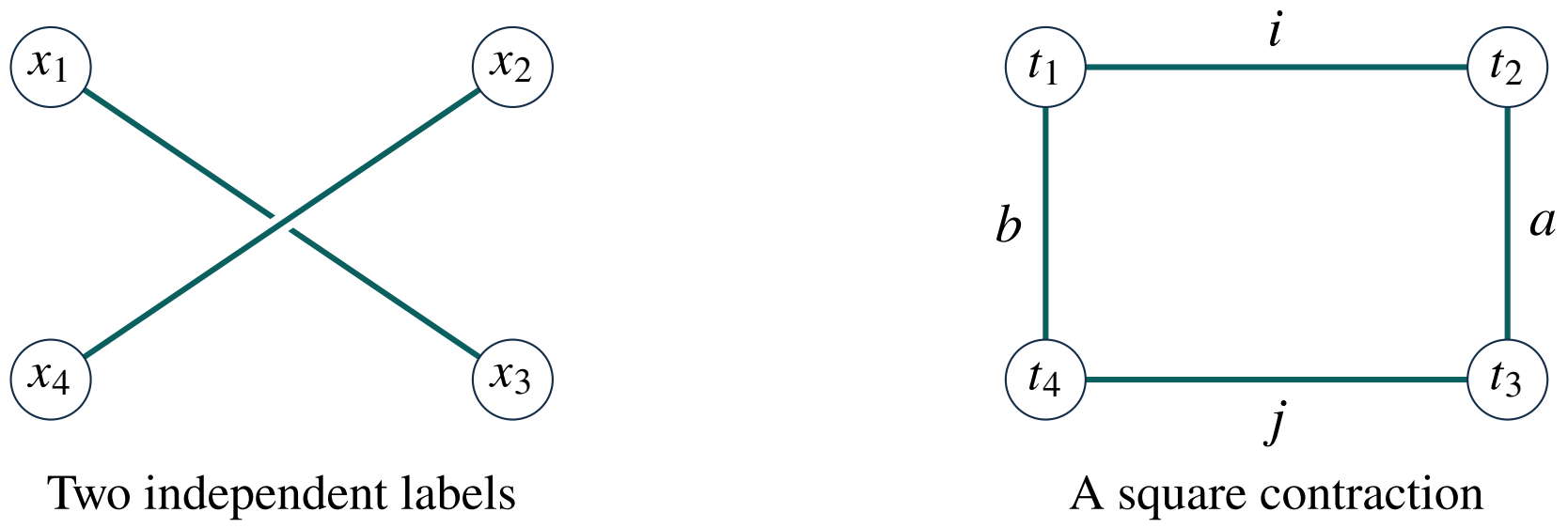

\begin{definition}[Crossing rule $\Xrule$]\label{def:crossing}
For all integers $A\ge0$ and $D\ge1$ there exist integers $C,w_0\ge0$
such that, for every $w\ge w_0$, there is a list of $C$-bounded width-$w$
terms of length $r\le 2^{\lfloor w/D\rfloor}$ for which
\begin{equation}\label{eq:crossing}
 \forall x\in[w]_2^4\ \exists z\in\Z\qquad
 \left|X(x)-\sum_{\nu=1}^r 2^{e_{t_\nu}} U_{t_\nu}(x)-2^{Aw}z\right|
 \le 2^{-Aw}.
\end{equation}
The list may be empty and may contain repetitions.
\end{definition}

\begin{lemma}[Computer-assisted input, OpenAI]\label{lem:machine}
The rule $\Xrule$ is false. In particular there are positive integers
$A,D$ such that, for every $C$ and $w_0$, some $w\ge w_0$ defeats
\emph{all} the permitted lists. For each such list there is an $x$ at
which the left side of \eqref{eq:crossing} exceeds $2^{-Aw}$ for every $z$.
\end{lemma}

\begin{proof}[Identification of the proof term]
In the Lean files of \cite{lean}, all names below are relative to
\begin{center}\small\texttt{OAI.NumberTheory.Transcendence.Tensor.Diagonal}.\end{center}
\noindent In \texttt{PatchCrossing.lean},
\texttt{Label w} is the finite type of size $2^w$ and the four internal
pairs of \texttt{Term.contract} are $(i,b),(i,a),(j,a),(j,b)$ in that order.
The bounds in \texttt{Term.Small} are non-strict. The exponent of the
coefficient is signed, so negative exponents give dyadics. Natural division
in the length bound is floor division. Eventual truth at the top of $\N$
gives the common threshold $w_0$. The list is chosen before the four
external labels, the integer $z$ afterwards. This identifies
\texttt{CrossingRule} with \cref{def:crossing}, including both errors.

The class \texttt{NoCrossing} has one field,
$\mathtt{impossible}:\neg\mathtt{CrossingRule}$. The assembly step
in \texttt{Final.lean} takes five inputs. In \texttt{PadicLogarithms/Theorems.lean}
the closed term \texttt{NoCrossing.assembled} supplies all five, using
the assembled terms for the following five propositions.
\begin{center}
\small\ttfamily
\begin{tabular}{@{}ll@{}}
HostDiagonal & CompressionImpliesPhaseA\\
CrossingImpliesPatch & CompressionImpliesPhaseB\\
PatchImpliesCompression & \\
\end{tabular}
\end{center}
\noindent The field of index zero of the closed term proves the
required negation. The export check described below covers this projection.
Negating \eqref{eq:crossing} with the preceding quantifiers yields the
stated order of witnesses. The case $A=0$ always works by taking the
empty list and $z=0$, so a witness to failure has $A>0$.
\end{proof}

\subsection{What the export check establishes}\label{sec:replay}

The export used here is the solution file from the MIT archive \cite{mit},
with metadata Lean 4.34.1 and export format 3.1.0. The relevant subproof
is independent of the statement that names the archive. We record enough
information to distinguish the extraction from a check of that statement.

\begin{enumerate}
\item Start at \texttt{NoCrossing.assembled}. Follow constants occurring
in types, definitions and proofs, retaining each referenced inductive
family with its constructors and recursors and retaining the quotient
records together. This gives 25,184 declaration blocks. The only axioms are
\texttt{propext}, \texttt{Classical.choice} and \texttt{Quot.sound}.
\item Renumber names, universes and expressions in their original order.
Append the theorem \texttt{PFcheckNoCrossingField}, whose value is
projection zero of the closed term and whose type is the actual field
domain in the constructor. The resulting file has 158,198,099 bytes.
Both \texttt{con-leche --verified --jobs=2} and
\texttt{leanchecker --from-export} of Lean 4.36.0 accepted it.
The first checker models the \texttt{Lean.Syntax} inductive block in process.
\item For a separate check on the vocabulary of the statement, traverse
just the definition of \texttt{CrossingRule}. Of its 6,431 blocks, 14
are local to the OpenAI development. Canonicalize the remaining blocks and
the challenge export with the same structural numbering. Of the 6,417
library blocks, 6,412 agree and five are absent from the challenge.
The five implement equality on \texttt{Fin}, branching on equality of the
underlying natural numbers. No shared name has a different declaration.
\end{enumerate}
\begin{center}
\footnotesize
\begin{tabular}{@{}ll@{}}
\toprule
Object & SHA-256 of uncompressed data\\\midrule
Solution & \texttt{b79c97f7d5e9717965b87f8d491e9661642ddad8f9949be8b7815ecffeb54556}\\
Challenge & \texttt{9bfa6f50ceaf5420107453e7ed71a693e91cab78e1d8488b74f575a2f87cc400}\\
With projection & \texttt{ab806d8089609874a9b2a8e4cadaf6f0c04120d647216e4e01442cf2e7129c52}\\
\bottomrule
\end{tabular}
\end{center}

The inference accepts the usual classical interpretation of Lean's logic,
its standard number systems and finite sums, and the checkers on these
specific terms. It makes no claim about a recompilation of the whole
development. Everything that follows is an ordinary mathematical argument.

\section{From a forbidden crossing to a Euclidean plane}\label{sec:spectra}

We use the geometry of spectral tensor values developed in
\cite{eg} and the modular comparison of \cite{atg}. We give the
arguments over $\Q$ in the form needed for a single planar flat.

The geometric argument depends on what counts as an approximation to a
tensor. We use three comparisons. The weakest requirement on a map is
that it produce the target up to two errors, one negligible over the reals
and the other divisible by a large power of two. This comparison detects a
crossing. An intermediate comparison remembers how the map acts on
groups of tensor factors. We will need that information when we pass
from individual places to a global inequality.

\subsection{Three spectra}

A tensor on a finite set $I$ is a rational array with one index at each
site. We group indices at the same site, allow permutations within a site,
and insert trivial indices freely. Write $A\le B$ if a product of local
linear maps takes $B$ to $A$. Modulo mutual restriction we obtain a
commutative semiring, with sitewise tensor product and with direct sum
$\oplus$ taken at \emph{every} site. We work with $|I|\ge2$. Put
\[
 D_S(q)=\sum_{j=1}^q\bigotimes_{x\in S}e_j,\qquad
 L_{ab}=D_{\{a,b\}}(2),\qquad kA=\bigoplus_{i=1}^k A.
\]
In particular $D_I(k)=k1$. This multiplicity convention applies to
semiring expressions. Scaling the entries by a nonzero rational number
leaves the restriction class unchanged. A nonzero tensor lies between $1$ and some
$k1$, by extracting a coordinate and by expanding in the coordinate basis.

For integral representatives, $A\preceqM B$ means that for every
$c\in\N_{>0}$ and $\epsilon>0$, for all sufficiently large $n$,
\begin{equation}\label{eq:sp-double}
 A^n=\sum_{\nu\le e^{\epsilon n}} M_\nu(B^n)+G+E,\qquad
 G_j\in 2^{cn}\Z,\qquad |E_j|\le 2^{-cn}.
\end{equation}
Here $M_\nu$ is a product of local dyadic matrices whose entries and
reduced denominators are bounded in absolute value by $2^{O(n)}$.
The implied constant may depend on the test. For $A\preceqbl B$,
quantify also over a fixed positive integer $b$ and require the same
conclusion uniformly for every partition of the $n$ factors into
\emph{seeds} of size at most $b$. In each summand one may coarsen the
seed partition differently. The resulting work blocks have bounded size
and each carries an integral local map from a fixed finite list. Their
product is multiplied by one dyadic scalar with the same exponential
bounds. The list, size bound, threshold and scalar bounds are uniform
in the partition and $n$. Thus
the block comparison includes exact restriction and implies modular
comparison, as justified below.

A character is a homomorphism to $\R_{\ge0}$ preserving $0,1$ and
monotone for the specified comparison. We speak of ordinary, block and
modular characters, respectively. We use natural logarithms for tensor
values throughout and measure distances in units of a binary line by setting
\[
 h=a\log\varphi,\qquad
 \delta(S)=h(D_S(2))/\log 2,\qquad d(x,y)=\delta(\{x,y\}),\qquad a>0.
\]
Set $h(0)=-\infty$. A spectral space of a given kind carries values on
all finite placements, given on each finite subset of size at least two
by a single such $h$ of that kind, with metric $d$. On a singleton
nonzero tensors have value zero. A flat is a spectral space isometric to
Euclidean space. Its tensor values need not a priori be invariant under
rigid motions.

\begin{lemma}[Comparison]\label{lem:sp-compare}
Each spectrum is nonempty and compact for pointwise convergence.
For ordinary characters, strict inequality $\varphi(A)<\varphi(B)$
everywhere implies $A^n\le C B^n$ for one integer $C$ and every $n$.
For the other two spectra, weak inequality everywhere is equivalent
to the corresponding comparison.
\end{lemma}
\begin{proof}
We give the details that account for the two errors and the uniformity
in the seeds. A finite list of integral block maps has product row-sum
norm at most $K^n$. In the modular test the same bound follows from the
entry bound and the dimensions. With one unit of spare precision we
may round real matrices of at most exponential size to a mesh $2^{-Ln}$
for sufficiently large fixed $L$. Telescoping over the fixed number of
sites costs $2^{O(n)}2^{-Ln}$ in total. In the block test round only the
scalar. In particular exact restrictions work, by clearing denominators
on each factor and putting their inverses in the scalar. For transitivity,
first use the outer test at precision $c+1$ and half the rate. For each
outer term take its work blocks as the new seeds, and use the inner test
at half the rate and precision $c'$ large enough to absorb the exponential
row sums, number of terms and dyadic denominators of the outer maps.
Composition leaves a finite list since the inner blocks coarsen the outer
ones. This also proves independence of the integral representatives.
Multiplication by a fixed tensor only costs an exponential real factor
on $E$, and merging sites or adding trivial sites preserves the tests.

To see why addition preserves the block test, group the seeds greedily
into packets of sizes $[d,3d]$, $d\ge b$, absorbing the final short
packet. Expand $(A\oplus Z)^n$ by words. Record only the number of
$A$'s in each packet. There are at most $(3d+1)^{n/d}$ records. For a
fixed record with total $j\ge\theta n$, apply the comparison on these
$j$ slots, taking each nonempty packet of selected slots as one seed,
at precision $c'$ with $2^{-c'\theta}\max(1,\|Z\|_{\max})<2^{-c-1}$.
Enlarge each resulting block to include the whole packets, leaving empty
packets separate. Local maps act diagonally by word, killing wrong counts
and acting identically on the $Z$ slots. The block sizes increase by at
most a fixed factor $3d$. For $j<\theta n$ use a fixed exact
$A\le rB$ and expand in $r^j$ terms, clearing denominators. The case
$B=0$ follows from the integer test below, or directly from
\eqref{eq:sp-double}. Choose $d$ large and $\theta$ small so each of
$\log(3d+1)/d$ and $\theta\log r$ costs less than a third of the rate.
Use the remaining third for comparison and round the scalars. Each
coordinate sees errors from only one word. For modular comparison use
one packet of length $n$, allowing arbitrary local matrices and rounding
them at the end.

Neither comparison reverses the order on integers. Indeed, if
$D_I(u)\preceqM D_I(v)$ with $u>v$, flatten at one site and select the
$N=u^n$ square identity minor. The main term $P$ has rank
$r\le e^{\epsilon n}v^n=o(N)$ for small $\epsilon$ and entries at most
$2^{Kn}$. Since $\det(I-G)$ is odd, expansion by columns gives
\[
 1\le |\det(P+E)|\le 2^N N!\,2^{Knr-cn(N-r)}.
\]
Taking $c>\log_2 u$ contradicts this inequality as $n$ grows.

Here is the algebraic separation argument for any of the three orders
$\preceq$. In the rational vector space on the semiring modulo
$[u+v]=[u]+[v]$, form the cone generated by $[v]-[u]$ for $u\preceq v$
and $[tA]-[tB]$ for all $t$. If it contains $-[1]$, clearing denominators
gives
\[
 m+tA+d\preceq tB+d,\qquad m\ge1.
\]
Indeed the additive relations contribute the same summands on both
sides and one may increase each smaller ordered summand on the right.
Reuse the same $d$ through $k$ repetitions. If $d\preceq h$ for an
integer $h$, then $tB\ne0$ by the integer order and
$1+(k+h)tA\preceq(k+h)tB$ once $km$ dominates $1+htA$.
Consequently $A^n\preceq C B^n$ by reusing $w=(k+h)t$ with
$1\preceq w\preceq C$.

Otherwise extend the functional $[1]\mapsto1$ positively one generator
at a time, choosing each value between its lower and upper bounds in the
previous span. These bounds exist since $[1]$ is an order unit. This
gives a nonempty compact convex set of normalized positive additive
monotones $f$ satisfying $f(tA)\ge f(tB)$ for all $t$. It is invariant
under $T_vf(s)=f(vs)/f(v)$ for $v\ne0$. On any such compact convex
invariant set put $a_n=\max_f f(v^n)$ and $r=\inf_{n>0}a_n^{1/n}$.
Submultiplicativity gives convergence of
$G_\lambda(f)=\sum_{n\ge0}\lambda^{-n}f(v^n)$ for $\lambda>r$.
Its supremum diverges as $\lambda\downarrow r$. Otherwise $G_r\le M$
would give
\[
 f(v)G_r(T_v f)/r=G_r(f)-1\le(1-1/M)G_r(f)
\]
and iteration would contradict $a_n\ge r^n$. Choose $f,\lambda$ along
this divergence. A limit of the convex averages
$\sum_{n\ge0}\lambda^{-n}f(v^n s)/G_\lambda(f)$ satisfies
$g(vs)=rg(s)$ by shifting the series. Imposing this equation keeps the
set compact, convex and invariant. Enumerating the countable semiring and
intersecting gives a character with $\varphi(A)\ge\varphi(B)$. For
$(A,B)=(1,0)$ the first alternative is impossible, proving existence.
Compactness follows from the coordinate bounds and closed equations.

Thus strict inequality forces the first alternative. Under weak
inequality, for nonzero $B$ apply strict comparison to $A^j$ and $2B^j$,
then absorb fewer than $j$ remaining factors using $A\le rB$.
The least multipliers $l_n$ in $A^n\preceq l_nB^n$ satisfy
$\limsup n^{-1}\log l_n\le(\log 2)/j$ for every $j$. To remove them in
the two approximation tests fix $j$ with $\log l_j<\epsilon j/3$.
Batch equal-sized seeds in groups of $j$, leaving at most
$(j-1)b(b+1)/2$ slots. Regard a group of $j$ seeds of length $s$ as
one seed of $s$ columns of length $j$. Apply the comparison for $A^j$
and $l_j B^j$ to the columns at precision $(c+1)j$ and rate
$\epsilon j/3$. Expanding the direct sums costs at most $l_j^{n/j}$.
Handle leftover slots by exact restriction with boundedly many copies
and round as above. No seed is split. The modular case uses singleton
seeds and no block condition. The zero cases follow from existence of
characters.
\end{proof}

\subsection{Inserting and moving sites}

\begin{lemma}\label{lem:sp-insert}
For each spectrum we may insert a midpoint between two sites while
preserving every old tensor value.
\end{lemma}
\begin{proof}
Let $U=L_{az}$, $V=L_{zb}$, $W=L_{ab}$ for a new site $z$.
Prescribe $\sqrt{\varphi(W)}$ on both new lines and the old values on
tensors padded at $z$. If this fails, compactness gives finitely many
nonzero tests $Z_i$ with targets $f_i$, including the lines, such that
$\max_i|\log(\psi(Z_i)/f_i)|\ge\eta>0$ for every enlarged character.
Write $s$ for their number, $T=\prod_i Z_i^e$ for an even $e$ with
$\exp(e\eta)>8s$, and $T_j$ for the $2s$ products obtained by changing
one exponent to $0$ or $2e$. Evaluate $f$ formally by multiplication.
Choose positive integers $r,r_j$ with
\[
 (8s)^{-1}<r_j f(T_j)/(r f(T))<(4s)^{-1}.
\]
Then $A=rT$ has strictly smaller value than $B=\bigoplus_j r_jT_j$
for every enlarged character, whereas $f(A)>2f(B)$.

On the old sites replace $U^uV^v$ in each summand by $W^{(u+v)/2}$
to obtain $A',B'$. Contract $z$ on the target by testing equality of
the two bundles of bits in each copy. This sends $A^n$ to $(A')^n$
and costs at most $(r2^e)^n$ in the small error. On a source word the
contracted row at $z$ is a matrix of dimensions $2^{u_*},2^{v_*}$,
where the stars denote sums over the word. It factors through the
available $2^{(u_*+v_*)/2}$ coordinates by putting the identity on the
smaller side. Concatenate the maps by input word. This uses no extra
terms and works within each work block, preserving integrality and
finiteness of the list. For unrestricted dyadic maps, products and sums
over exponentially many entries retain exponential bounds by the common
power-of-two denominator. Thus \cref{lem:sp-compare} implies the old
comparison, with a constant multiplier on all powers in the exact case.
Taking $n$th roots gives $f(A)\le f(B)$, a contradiction.
\end{proof}

Squeezing $q^k$ between consecutive powers of two gives
$h(D_S(q))=\delta(S)\log q$. A tree connecting $S$ distributes a
common bit by enforcing equality at each vertex. Thus
$\diam S\le\delta(S)\le\sum_{xy\text{ in tree}}d(x,y)$ and $d$ is a
pseudometric. To move an index of size $q$ between two sites multiply by
a $q$-line and contract at the departure site. Moving it back proves
\begin{equation}\label{eq:sp-move}
 |h(T;\mathbf x)-h(T;\mathbf y)|
 \le \sum_i d(x_i,y_i)\log q_i\quad(T\ne0).
\end{equation}
In particular we can identify sites at distance zero. For a direct sum over a nonempty $S\subseteq I$ we require $S$ to
contain every nontrivial site of each summand. Pad with trivial indices
outside $S$. Put $B_b(c_i)=b\log\sum_i\exp(c_i/b)$ for $b>0$ and
$B_0(c_i)=\max_i c_i$, with $\log 0=-\infty$. Then
\begin{equation}\label{eq:sp-sum}
 h\left(\bigoplus_{S,i}T_i\right)=B_{\delta(S)}(h(T_i)).
\end{equation}
Indeed, in the $n$th power of a binary sum, the words of weight $j$
give a restriction equivalent to $D_S(\binom nj)T_1^jT_2^{n-j}$.
The largest value among these restrictions is within $a\log(n+1)$
of the full value, by folding a direct sum on $I$. Divide by $n$ and
apply the binomial theorem. A vanishing width gives the maximum
directly. This proves consistency on subsets, since all comparisons
are preserved by adding trivial indices.

\begin{lemma}[Simultaneous interpolation]\label{lem:sp-sync}
Let $T\ne0$ and $0\le t\le1$. Suppose $d(a_i,z_i)=t\,d(a_i,b_i)$ and
$d(z_i,b_i)=(1-t)d(a_i,b_i)$ for each $i$. Then
\[
 h(T;\mathbf z)\le (1-t)h(T;\mathbf a)+t h(T;\mathbf b).
\]
In particular proportional division is unique in the metric quotient.
\end{lemma}
\begin{proof}
Consider one moving index of dimension $q>1$ with endpoints $a,b$ at
distance $d>0$. Write $N_x$ for the value at position $x$, suppressing
the other positions. On the $k$th power write the tensor as
$\sum_{j=1}^{Q}e_j\otimes T_j$, $Q=q^k$. Let $L_i$ denote exterior
multiplication by $e_i$ and $D_j$ contraction by $e_j^*$. On degree $l$
the identity $D_jL_i+L_iD_j=\ind_{i=j}\Id$ splits the tensor times a
line of size $R=\binom Ql$ on $ab$ into arrays $U,V$ with entries
$\sum_j(D_jL_i)_{rs}T_j,\sum_j(L_iD_j)_{rs}T_j$,
where $s$ lies at $a$ and $r$ at $b$. Normalize their values by
subtracting $d\log R$ and dividing by $k$, writing the results as
$\nu_x$. Folding the sum gives $N_x\le\max(\nu_x(U),\nu_x(V))+O(1/k)$.
At the endpoints each normalized value is at most $N_x$ by local
application of the corresponding matrix. At a proportion $t$ point,
factoring through exterior degrees $l+1,l-1$, respectively, gives
\[
 \nu_x(U)\le N_b+(1-t)c_+,\qquad
 \nu_x(V)\le N_a+t c_-,\qquad
 c_\pm=\frac d k\log\frac{\binom Q{l\pm1}}R .
\]
For example $U$ uses a line of size $R$ from $a$ to $x$ and a line
of size $\binom Q{l+1}$ from $x$ to $b$, applying $L_i$ at $x$ and
$D_j$ at $b$. For $|c|\le d\log q$, take $l$ nearest to
$Q/(1+\exp(kc/d))$. Then $1\le l<Q$ and $c_\pm=\pm c+O(d/k)$ by
the adjacent binomial ratios. Choosing $c=N_a-N_b$ proves interpolation
for one index by \eqref{eq:sp-move}.

For the induction step, let $N_{ix}$ denote the four values with the
other moving indices at their initial or final positions $i=0,1$,
and $x=a,b$. Write $\Delta_i=N_{ia}-N_{ib}$. Separate interpolation
bounds the desired value by
\[
 F_\gamma(N)=(1-t)N_{0a}+tN_{1b}+\gamma(\Delta_1-\Delta_0),
 \qquad \gamma=t(1-t).
\]
If this bound holds universally for a given $\gamma\in[0,t(1-t)]$,
apply it to both split arrays, using $c=(\Delta_0+\Delta_1)/2$.
The endpoint bounds allow us to replace column $a$ of $U$ by
$\min(N_{ia},N_{ib}+c)$ and column $b$ of $V$ by
$\min(N_{ib},N_{ia}-c)$, leaving the other columns unchanged, up to
$O(d/k)$. All weights in $F_\gamma$ are nonnegative. The two resulting
column differences are $\min(\Delta_i,c)$ and $\max(\Delta_i,c)$,
so in either table the difference between rows of these differences
is halved. The diagonal entries have only decreased. Letting $k$ tend
to infinity therefore proves the bound with $\gamma/2$. Iterate.
Applying the result to a line gives convexity of distance between
synchronously divided segments and hence uniqueness.
\end{proof}

Insert midpoints successively for all pairs of each finite stage and
complete the union. Dyadic interpolation and convexity of distance give
a complete geodesic space. Indeed, endpoints approaching prescribed
limits give uniformly Cauchy paths. All tensor values extend by
\eqref{eq:sp-move}. The same construction works for pointed
ultralimits of rescaled spaces, on sequences of bounded base distance.
For any fixed finite configuration its width is bounded by a tree and
bounded below by its diameter. For positive limiting diameter the
normalized characters therefore pass to the limit by compactness.
At zero diameter \eqref{eq:sp-move} suffices. Geodesics in an ultralimit
are obtained by pointwise interpolation.

\subsection{Why a two-dimensional norm must be Euclidean}

We first prove a rank estimate in which the cost can be shifted between
the two possible cuts. This freedom will force the parallelogram law.
\begin{lemma}\label{lem:sp-rank}
Let $t,u>0$, $S=t^2+u^2$ and $|\Delta|<S$. There exist two lines on
$X_+X_-$ and $Y_+Y_-$ of dimensions $2^{nt+o(n)}$ and $2^{nu+o(n)}$
whose product is $T_++T_-$ over $\Q$. The flattening of $T_\sigma$
across $(X_+,Y_\sigma)\mid(X_-,Y_{-\sigma})$ has rank at most
$2^{n\sqrt{S+\sigma\Delta}+o(n)}$.
\end{lemma}
\begin{proof}
Index an exterior algebra basis by finite subsets $I$ of nonnegative
integers, with energy $h_I=\sum_{i\in I}(i+1/2)$.
Let $N(H)$ count states of energy at most $H$. Then
$\log_2 N(H)\sim c\sqrt H$, where
$c=2\sqrt A/\log 2$ and $A=\int_0^\infty\log(1+e^{-x})\,dx$.
Indeed, the partition function $Z(\lambda)=\prod_{r\ge0}
(1+e^{-\lambda(r+1/2)})$ has $\log Z\sim A/\lambda$.
Under weights proportional to $e^{-\lambda h_I}$ the occupancies are
independent, so the mean energy is asymptotic to $A/\lambda^2$ and the
variance is $O(\lambda^{-3})$, by midpoint sums and integration by parts.
Use $N(H)\le Z e^{\lambda H}$ at $\lambda=\sqrt{A/H}$. For the lower
bound use $\lambda=\sqrt{A/((1-\eta)H)}$ and count the states in
$[(1-2\eta)H,H]$, which have probability $1-o(1)$ in total. Each has
probability at most $e^{-\lambda(1-2\eta)H}/Z$. Let $\eta\downarrow0$.

With creation and annihilation operators $c_r,a_r$ define
\[
 F_i(z)=\sum_{r\ge0}\left[\binom ri z^{r-i}c_r+
 \binom{-r-1}i z^{-r-1-i}a_r\right],\qquad
 U_I(z)={:}\!\prod_{i\in I}^{\nearrow}F_i(z)\!{:}.
\]
Colons move creations to the left with the permutation sign, omitting
all contractions. The coefficient of $z^b$ changes energy by $b+h_I$.
For $|I|=|J|=m>0$ and $l=h_I+h_J-1$ one has
\begin{align}
 &(z-w)^l\big(U_I(z)U_J(w)-(-1)^{m^2}U_J(w)U_I(z)\big)
   =C_{IJ}\sum_{s\in\Z}z^{-s-1}w^s\Id,\label{eq:sp-field}\\
 &C_{IJ}=(-1)^{\binom m2+\sum_{i\in I}i}
     \det\left(\binom{i+j}i\right)_{i\in I,j\in J}.\nonumber
\end{align}
To check this, truncate the modes at a finite bound. Reordering by
$a_rc_v=\ind_{r=v}\Id-c_va_r$ expands the product by partial matchings
between blocks. For a matched pair the contraction as the cutoff grows is
\[
 \sum_{r\ge0}\binom{-r-1}i\binom rj z^{-r-1-i}w^{r-j}
 =(-1)^i\binom{i+j}i(z-w)^{-i-j-1}
\]
expanded in $w/z$, by extracting $[x^iy^j]$ in $(z+x-w-y)^{-1}$.
The opposite order uses the reverse expansion of the same rational
function, since reversing each matched pair contributes a minus sign
besides the block sign. The unmatched normal product has Laurent
polynomial matrix entries for fixed input and output, since its deletions
come from the input and insertions from the output. At fixed bidegree
the kernel indices are bounded by the total nonnegative $w$-degree
in the forward expansion, or $z$-degree in reverse. This justifies
coefficientwise stabilization. Every incomplete matching has pole
order at most $l$ and cancels after multiplication. The full matchings
have order $l+1$, and interleaving the two lists contributes
$(-1)^{\binom m2}$ times the permutation sign. The difference between
the two expansions of $(z-w)^{-1}$ gives the displayed series.

Restrict $I,J$ to nonempty states of energy at most $H$ and input and
output states $\beta,\alpha$ to energy at most $E$. Put $C_{IJ}=0$
between distinct cardinalities. In \eqref{eq:sp-field} extract
$[z^{-s-1}w^s]$. For each term $z^{l-j}(-w)^j$ in the multiplier the
intermediate state has energy at most $E+H+s$ in the first order and
$E+H-s$ in the second, by the energy shift. Each intermediate state
contributes rank at most one on the corresponding cut. Summing also over
$m,h_I,h_J,j$ bounds the ranks by $(2H+1)^4 N(E+H\pm s)$.
Within each cardinality block $C$ is invertible. Indeed
$\binom{i+j}i=(PP^{\mathsf T})_{ij}$ for $P_{ir}=\binom ir$.
On exterior powers the minor with columns $r_k$ vanishes unless
$r_k\le i_k$ for all $k$. Thus restricting to the energy cutoff preserves
the factorization into a unit triangular matrix and its transpose, up to
row signs. Applying $C^{-1}$ at the first site leaves the product of
two identity matrices. Take $H=(nt/c)^2$, $E=(nu/c)^2$ and
$s=\lfloor\Delta n^2/c^2\rfloor$ to conclude.
\end{proof}

Suppose an open set in a normed plane embeds isometrically in a spectral space.
For unit vectors $x,y,z_+,z_-$ place the line endpoints at $\pm x,\pm y$
and use centers $\pm\epsilon z_\sigma$ for the two sides of cut $\sigma$,
after a common translation and rescaling into this set. Move each pair to
its center and factor the resulting matrix through a line of its rank.
By \eqref{eq:sp-move}, \cref{lem:sp-rank} and the sum bound, after
division by twice the spatial scale times $n\log 2$ we obtain in the limit
\[
 t+u\le\max_{\sigma=\pm1}\big(t\|x-\epsilon z_\sigma\|
   +u\|y-\sigma\epsilon z_\sigma\|+\epsilon\sqrt{S+\sigma\Delta}\big).
\]
At smooth $x,y$ let $f,g$ be the norm derivatives. Choose $z_\sigma$
maximizing $tf+\sigma ug$. If
$\|tf+ug\|_*^2+\|tf-ug\|_*^2>2S$, we could choose $\Delta$ strictly
between $S-\|tf-ug\|_*^2$ and $\|tf+ug\|_*^2-S$, making both
first-order variations negative. This is impossible. The closed convex
hull of smooth derivatives is the dual unit ball. Indeed along a line
$w+sv$ transverse to $w\ne0$ the norm is differentiable except at
countably many parameters. By homogeneity these are smooth points
wherever the line derivative exists, and their support functionals
as $s\to0$ approach the value $\|w\|$ at $w$. Separation proves the
claim. By convexity the inequality extends to the dual ball. Scaling
gives one direction of the parallelogram law, and substitution of
$p+q,p-q$ for $p,q$ gives the other. Polarization yields a Euclidean
dual norm and hence a Euclidean norm.

\subsection{Sectors, curvature and the four-point alternative}

For two geodesics $\alpha,\beta$ from $o$ of speeds $A,B$ suppose
$d(\alpha(r),\beta(r))=Cr$ on $[0,R]$. Parametrize the sector by
\[
 F(u,v)=[\alpha(u+v),\beta(u+v)]_{v/(u+v)},\qquad F(0,0)=o.
\]
Here brackets denote constant-speed interpolation. At affine combinations
of parameter pairs, synchronous convexity bounds distances from the
interpolated image to the two rays by $Cv,Cu$. Their sum forces equality.
Thus $F$ sends affine segments to constant-speed segments. On the interior
the speed in a direction $h$ is independent of the starting point.
To prove this for interior $P,Q$, choose a small $\lambda>0$ and contract the segment from $P$
to $P+th$ toward $(Q-\lambda P)/(1-\lambda)$ by factor $\lambda$.
The resulting speed at $Q$ is at most that at $P$, and conversely.
This gives a seminorm by the triangle inequality, extending to the closed
sector by continuity. By the preceding argument, or by passage to a
one-dimensional quotient, its square is
\[
 A^2u^2+2kuv+B^2v^2,\qquad 2k=A^2+B^2-C^2.
\]

At any point rescale distances by $n$ and take a pointed ultralimit.
Segments from that point give rays by evaluating at $r/n$. For each pair
the quotient of synchronous distance by parameter is nondecreasing,
so their new synchronous distance is linear. At the midpoint $m$ of
$xy$ use the rays toward $x,y,z$ with speeds $A,A,B$, where
$A=d(x,y)/2>0$ and $B=d(m,z)$. Let the mixed coefficients for the
two sectors involving $z$ be $k_x,k_y$. The distances from the first
two rays at $T$ to the third at $1$ are
$AT-k_i/A+o(1)$ as $T\to\infty$. Their sum is at least $2AT$,
so $k_x+k_y\le0$. Since the limiting synchronous distances at $1$
are bounded by the original distances, this gives
$2(A^2+B^2)\le d(x,z)^2+d(y,z)^2$. Dyadic subdivision yields
\begin{equation}\label{eq:sp-cat}
 d(z,[x,y]_t)^2\le(1-t)d(z,x)^2+t d(z,y)^2-t(1-t)d(x,y)^2.
\end{equation}
This is the $\mathrm{CAT}(0)$ inequality.

If there is no Euclidean plane of the given kind, every such sector
is degenerate, since another rescaling at an interior point would
produce the whole plane. Thus two unit rays in the limit have distance
$0$ or $2$ at time $1$. In the second case monotonicity and convexity
give distance equal to the sum of lengths on the original segments,
also for unequal lengths by interpolating on the longer segment.
At an interior point $p$ of $ab$, distance $r$ from $a$, the opposite
directions to $a,b$ have distance $2$, so at least one is opposite
to the direction to $z$. Writing $L=d(a,b)$ we obtain
\[
 d(p,z)=\max\{d(a,z)-r,d(b,z)-L+r\},
\]
also true for $p=z$ or an endpoint. With
$r=(L+d(a,c)-d(b,c))/2$, the two entries agree for $z=c$. The
triangle inequality through $p$ gives the tree inequality
\begin{equation}\label{eq:sp-tree}
 d(a,b)+d(c,e)\le\max\{d(a,c)+d(b,e),d(a,e)+d(b,c)\}.
\end{equation}

\subsection{The scale on a flat and the crossing test}

\begin{lemma}\label{lem:sp-width}
On a convex Euclidean planar region the width of a nonempty finite
set $S$ is $W(S)=\frac12\per(\conv S)$, with a segment counted twice
in the perimeter. On the full plane every tensor value is translation
invariant.
\end{lemma}
\begin{proof}
First, filtering a tensor to the zero level of a sum of local integer
weights nonnegative on its support cannot increase its value. In the
$n$th power project separately to all vectors of local weight totals
summing to zero. There are polynomially many and their sum is the
$n$th power of the filtered tensor. Folding and dividing by $n$ gives
the claim.

If an index of size $q$ is shared over $I=\{y_1,\ldots,y_r\}$,
copying it to $z$ costs at most
$(\delta(I\cup\{z\})-\delta(I))\log q$. To see this, use the $n$th
power with shared label $h$ of size $Q=q^n$, and add labels
$v_j$ at $y_j$ and $g$ at $z$ in $[0,Q-1]$. Impose
$g-h=\sum_j c_jv_j$ with $c_1=1-r$ and all other $c_j=1$.
This costs a common label of size $2r(Q-1)+1$ on $I\cup\{z\}$:
interpolate the indicator of zero as a rational linear combination of
$t^k$ for distinct nonzero rational $t$, where $k=g-h-\sum c_jv_j$.
This is an invertible Vandermonde system and the powers factor locally.
Filter first by $g^2-h^2-2\sum c_jhv_j=(g-h)^2$, then by
$\sum c_jv_j^2=\sum_{j>1}(v_j-v_1)^2$ on the remaining support.
The result includes an independent common label of size $Q$ on $I$.
Subtract its value and let $n$ tend to infinity.

Copying successive bits from $A\cap B$ and its enlargements gives
$\delta(A\cup B)+\delta(A\cap B)\le\delta(A)+\delta(B)$ when
$A\cap B\ne\varnothing$. Around a triangle take three $q$-lines of
indices $i,j,k$. The square $(i-2j+k)^2$ splits into local weights,
since each pair is visible at a vertex. Filtering retains at least
$q^2/2$ triples, each determined by any two labels, hence a diagonal
of that size. Let $q\to\infty$ to get twice the width bounded by the
perimeter. Triangulation and the intersecting-set inequality give the
same upper bound on any cycle, since each shared chord is subtracted
twice. By \cref{lem:sp-sync}, adding points inside a convex hull leaves
the width unchanged.

For the reverse bound take the origin inside the polygon $K=\conv S$,
the collinear case being immediate. For any finite $A$ in the plane set
$V(\conv A)=\lim_{t\downarrow0}\delta(tA)/t$. Convexity gives existence
and $V(K)\le\delta(S)$. This function retains all preceding inequalities
and is translation invariant, since it is convex and bounded above along
every translation line by the length of a connecting tree.
For any polygon $P$ and vector $v$ we have
$V(P+[0,v])\ge V(P)+|v|$. Indeed, take the union of consecutive pairs
of translates of the vertex set by $iv$ for $0\le i\le m$. Consecutive
pairs share a translate, so the union has value at most
$V(P)+m(V(P+[0,v])-V(P))$, and diameter at least $m|v|$.
For the directed edges $e_i$ of $K$,
we have $(K-K)/2=\sum_i[0,e_i/2]$ because in any direction the sum of absolute
projected edge lengths is twice the projection length, giving identical
support functions. Thus
\[
 \tfrac12\per(K)\le V((K-K)/2)
 \le\tfrac12(V(K)+V(-K))\le\tfrac12\per(K).
\]
The middle inequality uses simultaneous interpolation on all ordered
pairs of vertices. This forces equality for $K$. Finally on the full
plane \eqref{eq:sp-move} bounds the value of a common translate by
the cost of moving all legs to a common translated site. Convexity
again forces constancy.
\end{proof}

\begin{theorem}\label{thm:sp-flat}
For four cyclically ordered sites let $X_q,Y_q,Z_q$ be the products
of two $q$-lines on the pairings $13|24$, $12|34$, $14|23$,
respectively. Then
\[
 \text{a modular Euclidean plane exists}
 \quad\Longleftrightarrow\quad \neg\Xrule
 \quad\Longleftrightarrow\quad X_8\not\preceqM Y_8\oplus Z_8 .
\]
In particular \cref{lem:machine} supplies a modular Euclidean plane.
\end{theorem}
\begin{proof}
On a unit square the width is two. The base-two logarithms of the
character on $X_8,Y_8,Z_8$ are $3\sqrt2,3,3$. Thus $3\sqrt2>4$
precludes the comparison. Conversely, if $\Xrule$ holds, apply
\cref{def:crossing} at width $3n$ and precision $A=c$. Each summand
is a restriction of $Y_2^u Z_2^v$ times $2^e$. Group the bits in
threes. The complete groups use one word of $(Y_8\oplus Z_8)^n$,
pinning unused groups, and the at most four leftover bits of paired
lines expand into at most $256$ coordinate terms. Choose $D$ with
$3\log 2/D<\epsilon$. The overhead and entry bounds then give
\eqref{eq:sp-double}.

Finally if there is no modular plane, \eqref{eq:sp-tree} gives
$\varphi(X_2)\le\max(\varphi(Y_2),\varphi(Z_2))$ on every modular
character. Hence $X_2^b\preceqM Y_2^b\oplus Z_2^b$ for every $b$ by
\cref{lem:sp-compare}. Given $A,D$, take $b>4D$, write $w=bn+r$
with $0\le r<b$, and use precision $2b\max(1,A)$ and rate
$b\log 2/(4D)$. Expand the $2^n$ words and the bounded coordinate
expansion of $X_2^r$. There are at most $2^{\lfloor w/D\rfloor}$
terms for large $w$. Clear the dyadic denominators at each site by
a common power of two, absorbing their product in $2^e$. The four
integer maps have exactly the table domains in \cref{def:crossing}
and exponential entry bounds, with $|e|=O(w)$. The remainder tensor
has entries zero or one, so the two error bounds imply $\Xrule$.
\end{proof}

\section{From a flat to a height obstruction}\label{sec:height}

We specialize the block comparison, square amplification and trace
argument of \cite{adelic} to the rational field. In this setting the
passage between places can be carried out using an explicit split
real algebra and ordinary integer congruences.

For a rational tensor write $F_\infty$ for its Euclidean coefficient
norm and $F_p$ for the maximum $p$-adic coefficient norm, with
$|p|_p=p^{-1}$. A rational plane functional $\calH$ assigns finite
values to nonzero rational tensors on rational planar sites, zero to
nonzero scalars and $-\infty$ to zero. It is translation invariant,
monotone under restriction, additive on products, and obeys
\eqref{eq:sp-sum} with $\delta(S)=W(S)$.
\begin{theorem}[Power-height obstruction $\calB$]\label{thm:sp-height}
Given a modular Euclidean plane, there exists a rational plane
functional $\calH$ with the following property. Fix a nonzero $T$, a
finite set $\Sigma$ of places containing $\infty,2$ and all denominator
primes of $T$, a number $\delta>0$ and reals $a_v$ with
$\sum_{v\in\Sigma}a_v<0$. For all sufficiently large $m$ the following
same-format rational decompositions cannot exist simultaneously at every
$v\in\Sigma$:
\[
 T^m=E_v+Z_v,\qquad
 \calH(Z_v)\le m(\calH(T)-\delta),\qquad
 \log F_v(E_v)\le ma_v.
\]
\end{theorem}

Since every modular character is a block character, block planes exist.
Choose a \emph{minimal} block plane $H$, meaning that a block plane on
the same Euclidean space with every value at most $H$ must equal $H$.
Indeed enumerate the countably many nonzero rational placements, with
values $p_i$ bounded above by $B_i$ via \eqref{eq:sp-move}, and minimize
$\sum_i2^{-i}p_i/(1+B_i)$. The tables form a compact set by coordinatewise
compactness, \cref{lem:sp-width} and continuous extension from rational
placements using the movement bound. For $0<t<1$, the plane
$H(T;t\mathbf x)/t$ lies below $H$ by convexity, so equality holds.
Thus $H$ is homogeneous for all positive dilations. We shall show that
its rational restriction has the asserted property.

\subsection{Combining the local approximations}

The next lemma explains why the block condition survives the passage
through several different local norms. The sites retained after the
construction will be called boundary sites. All others are hidden,
and have output dimension one.

\begin{lemma}[Local simulation]\label{lem:sp-local}
Fix nonzero integral tensors $D,Y$ on the same boundary. Suppose that
for arbitrarily large integers $J$ one has a rational tensor $R$ on an
enlargement and a finite $\Sigma$ containing $\infty,2$ and the
denominator primes of $R$, with $D^J\preceqbl R$.
For each $v\in\Sigma$ suppose there are rational arrays $U_{l,i}$ of
the format of $R^l$ with rational weights $w_{l,i}$, numbering at most
$(l+1)^a$ at length $l$, where $a$ is fixed for this $J,v$. Assume
the following.
\begin{enumerate}
\item For all large $n$ there is one array $C_v$ with
$F_v(R^n-C_v)\le e^{-10J^2 n}$. For \emph{every} partition into blocks
of lengths $l_j$, restoring the original order of the factors gives
\[
 C_v=\sum_{\sum_j w_{l_j,i_j}\ge0}
       \bigotimes_j U_{l_j,i_j}.
\]
\item For every nonempty block list of nonnegative total weight,
allowing repetitions, and any integral local maps $M_j$ to the formats
of $D^{Jl_j}$, all ordinary boundary characters satisfy
\[
 \varphi\Big(\bigotimes_j M_j U_{l_j,i_j}\Big)
    <\varphi(Y)^{J\sum_j l_j}.
\]
\end{enumerate}
Then $D\preceqbl Y$.
\end{lemma}

\begin{proof}
Fix precision $c$, rate $0<\epsilon<1$ and put
$\tau=\epsilon/100$. Choose an available $J$ so large that, with
$H_0=J^2$ and $h=(c+4)J$, the format of $D^J$ has at most $e^{H_0}$
entries and $5H_0\ge2h\log 2$. For any seed bound, use
$D^J\preceqbl R$ at precision $2h$ and rate $\tau$:
\[
 D^{Jn}=P+G_0+E_0.
\]
Here $P$ is a sum of at most $e^{\tau n}$ block maps on $R^n$ with
overall scalars bounded by $e^{Ln}$. Any denominator-clearing factor
for $R$ goes in these scalars. We will replace $P$ by a sum of maps on
$Y^{Jn}$. The issue is that $L$ and the norms of the maps can be very
large compared to $J^2$.

\paragraph{Exact simulation after regrouping.}
For a large fixed $d$ take any finite list of integral local maps for
blocks of length $d\le l\le 3d$. A product of these maps applied to
$C_v$ can be represented \emph{exactly} by at most
$\exp((a\log(3d+1)/d+\tau)n)$ bounded block terms on $Y^{Jn}$,
without splitting any of the blocks. Their scalars are rational, of
at most exponential magnitude with denominators dividing $L_1^{L_1 n}$
for some fixed integer $L_1$.

Indeed the expansion of $C_v$ costs at most $(3d+1)^{an/d}$ words.
For one word take the multiplicities $m_t$ of types $t=(l,i,M)$.
After clearing the weight denominators the nonnegative condition is
$\sum b_t m_t=s$ with integer $s\ge0$. The nonzero nonnegative
integral solutions $(m,s)$ have finitely many coordinatewise minimal
elements since any infinite sequence has a nondecreasing subsequence by
successive extraction in each coordinate. Subtraction of minimal
elements decomposes the word into finitely many types of groups,
each having nonnegative total weight. Pick one decomposition only.
For a group of type $g$ and total length $l_g$, its mapped product
$Z_g$ satisfies $Z_g^r\le C_g Y^{Jl_g r}$ for all $r$ by
\cref{lem:sp-compare}. Batch identical groups in lots of a fixed size
$M_0$ plus one remainder per type, with
$\log(\max_g C_g)/M_0<\tau/2$. Expanding the direct sums costs at
most $e^{\tau n}$ terms for large $n$. Only finitely many maps and
permutations within bounded blocks occur. Clearing their denominators
proves the assertion. This argument permits the map list to be fixed
\emph{after} $d$.

\paragraph{A trace construction.}
For any $B,\xi>0$ we can lift a real number $v$ randomly to an element
$\widehat v$ of a free integral algebra of fixed rank $q$, with $q$
real components. For all sufficiently large lengths $l$ the lift has
\begin{equation}\label{eq:sp-lift}
 \mathbb E\widehat v=(v,0,\ldots,0),\qquad
 |\widehat v^{(1)}-v|\le e^{-Bl},\qquad
 |\widehat v^{(j)}|\le e^{\xi l}\quad(j>1).
\end{equation}
In fact take the quotient of $\Z[t]$ by
$\prod_{i=0}^{q-1}(t-4i)-1$. There is one root within distance one of
each $4i$ by the intermediate value theorem. The first has absolute
value at most $3^{1-q}$ and all have absolute value at most $4q$.
Evaluation gives the real splitting, so the sum of components is the
integral trace. As $t$ is a unit, the elements $t^{N+i}$, $0\le i<q$,
form an integral basis for $N=\lceil\xi l/(2\log(4q))\rceil$.
Express $(v,0,\ldots,0)$ in this basis over the reals and round each
coordinate to an adjacent integer with its expectation unchanged.
The errors are at most $q3^{(1-q)N}$ and $q(4q)^{N+q}$ in the indicated
components. First choosing $q$ large proves \eqref{eq:sp-lift}.
For bounded $v$ and fixed $l$ the possible lifts form a finite set by
invertibility of the evaluation matrix.

We now construct a rational $U$, integral outside $\Sigma$, and
expressions $V_v$ in maps applied to $C_v$, with
\begin{equation}\label{eq:sp-trace}
 F_p(U-V_p)\le e^{-5H_0n},\qquad
 \|U-P-V_\infty\|_{\max}\le e^{-5H_0n}.
\end{equation}
Write $s$ for the number of sites. Choose $K\ge1$ so that $e^K$
bounds the input format size, entries of $R$ in absolute value and
all local matrix entries in the original list. Put
$K_1=s(K+1)+\log s$. Choose $0<\theta<1$ and $\xi>0$ with
$(s+1)(K\theta+\xi)\le H_0/2$, then
\[
 B\theta\ge2K+K_1+L+1+\log 2+\tau+7H_0.
\]
After fixing the algebra take $d$ above the old block sizes and the
lifting threshold. Writing $a_v$ for the exponent of the number of
arrays at $v$, choose $d$ large enough that
\[
 \max\{\log 3,s\log q,\max_v a_v\log(3d+1)\}<\tau d .
\]
In each original term group whole blocks greedily to lengths
$l_I\in[d,3d]$, merging the last short remainder. Lift the scalar $a'$
at length $n$ and independently each entry of each local matrix on
block $I$ at length $l_I$. Write $M_I$ for the product of the original
local matrices and $\widehat M_I$ for the product of their lifts.
Replace the operator of this term by
\[
 \widehat{a'}\!
 \sum_{\sum_{I\in E} l_I\le\theta n}
   \bigotimes_{I\in E}(M_I-\widehat M_I)
   \otimes\bigotimes_{I\notin E}\widehat M_I .
\]
Let $\mathcal L$ be the sum of the replacements. Expanding all retained
differences costs at most $3^{n/d}$ per term. In each expanded term
the unlifted blocks have total length at most $\theta n$.

In component one, the entries of the lifted maps are bounded by
$e^{K_1 l_I}$ and the differences by $e^{(K_1-B)l_I}$, by telescoping
over sites. The discarded terms on $R^n$ together contribute at most
$\exp((2K+K_1+L+1+\log2+\tau-B\theta)n)$ per output coordinate.
The scalar error contributes at most $e^{(2K+K_1+\tau-B)n}$.
Thus $\|\mathcal L^{(1)}(R^n)-P\|_{\max}\le2e^{-7H_0n}$.

For any component $j>1$ set $X=R^n-C_\infty$. For one output coordinate
of one expanded term contract the original rows first. Cauchy--Schwarz
bounds the remaining Euclidean norm by
$e^{(s+1)K\theta n}F_\infty(X)$. Distinct remaining input coordinates
give zero cross expectation, because some independent mean-zero entry
occurs only once. By \eqref{eq:sp-lift} the root mean square of the
result is at most
$e^{(s+1)(K\theta+\xi)n}F_\infty(X)\le e^{-(19/2)H_0n}$.
The $L^2$ triangle inequality over at most $(q-1)e^{2\tau n}$ terms
and components gives a bound $e^{-9H_0n}$ per coordinate for large $n$.
The expectation of the full squared norm is therefore at most
$e^{-17H_0 n}$. Fix one outcome achieving this bound. Set
\[
 U=\Tr(\mathcal L(R^n)),\qquad
 V_p=\Tr(\mathcal L(C_p)),\qquad
 V_\infty=\sum_{j>1}\mathcal L^{(j)}(C_\infty).
\]
The trace matrix is integral and hence nonexpanding at every finite
place. This proves \eqref{eq:sp-trace}. Expanding the matrices in the
fixed $\Z$-basis $1,t,\ldots,t^{q-1}$ costs at most $q^{sn/d}$ choices, one per site
per block. Thus each $V_v$ uses at most $e^{4\tau n}$ products of
integral local maps on $C_v$ from a finite list. Scalars are integral
at the finite places and real at infinity, all bounded exponentially
by the component bounds and the fixed basis. Applying the exact
simulation above leaves at most $e^{6\tau n}$ terms per place on
$Y^{Jn}$, with denominators at the finite places dividing a common
$D_0=L_1^{L_1n}$ after increasing $L_1$.

\paragraph{Patching the scalars.}
For each scalar $c_{p,j}$ of a finite-place term choose
$0\le r_{p,j}<D_0 2^{hn}$ congruent to $D_0c_{p,j}$ at the full
$p$-primary factor of this modulus and to zero at \emph{all} other
primary factors. Let $W$ be the sum of those terms using
$r_{p,j}/D_0$. At primes in $\Sigma$ this agrees with $V_p$ up to an
integral error, divisible by $2^{hn}$ at $2$. At every other prime it
is integral, including the primes introduced by $D_0$. Thus
$U-W\in 2^{hn}\Z$ entrywise. Round the scalars in $W-V_\infty$ to
dyadics with total error at most $2^{-hn}$ as in
\cref{lem:sp-compare}. Adding the errors in \eqref{eq:sp-trace} and
the original test gives precision $(c+1)J$ and rate $\epsilon$ for
$n$ units of length $J$. The seed bound was arbitrary and the
thresholds are uniform in the seed partition. Finally batch equal
seeds in lots of $J$ as in \cref{lem:sp-compare}, using a smaller
initial rate if needed. The bounded leftover slots are handled by
exact restrictions with rounding. This proves the desired comparison.
\end{proof}

\subsection{Two grids on the unit square}

The geometry has to supply two estimates with different quantifiers.
The lower bound must survive \emph{every} placement of the hidden sites
in a block space. The upper bound can choose a convenient placement in
an ordinary space. The same boundary tensors will be used in both.

\begin{figure}[htbp]
\centering
\begin{tikzpicture}[x=.42cm,y=.42cm,font=\small]
 \draw[rulecolor,thin] (0,0) grid[step=1] (8,8);
 \foreach \i in {0,...,8} {
   \foreach \j in {0,...,8} {\fill[muted] (\i,\j) circle (1.05pt);}
 }
 \foreach \i in {0,4,8} {
   \foreach \j in {0,4,8} {\draw[ink,line width=.85pt] (\i,\j) circle (3.2pt);}
 }
 \draw[teal,line width=1.6pt] (0,4)--(0,5)--(2,5);
 \draw[ink,line width=1.6pt] (2,5)--(5,5);
 \draw[teal,line width=1.6pt] (5,5)--(8,5);
 \draw[ink,line width=1.6pt] (8,5)--(8,4);
 \foreach \i in {2,5,8} {\fill[white] (\i,5) circle (2pt);
   \draw[ink] (\i,5) circle (2pt);}
 \filldraw[fill=teal!14,draw=teal,line width=.9pt]
   (2,1)--(5,1)--(4,3)--(2,2)--cycle;
 \foreach \x/\y in {2/1,5/1,4/3,2/2} {\fill[teal] (\x,\y) circle (2pt);}
 \draw[ink,line width=.85pt] (10,7) circle (3.2pt);
 \node[anchor=west] at (10.55,7) {Retained site in $B$};
 \fill[muted] (10,5.5) circle (1.15pt);
 \node[anchor=west] at (10.55,5.5) {Hidden site};
 \draw[teal,line width=1.6pt] (9.65,4)--(10.35,4);
 \node[anchor=west] at (10.55,4) {One piece of an anchored row};
 \filldraw[fill=teal!14,draw=teal] (9.7,2.2)--(10.3,2.2)--(10.1,2.8)--cycle;
 \node[anchor=west] at (10.55,2.5) {One translate of $S/J$};
\end{tikzpicture}
\caption{A row for $J=8$ has ten edges including the two links to
retained sites. The four pieces have lengths $3,3,3,1$. Coincident
sites of the two grids have different labels.}
\label{fig:sp-grid}
\end{figure}
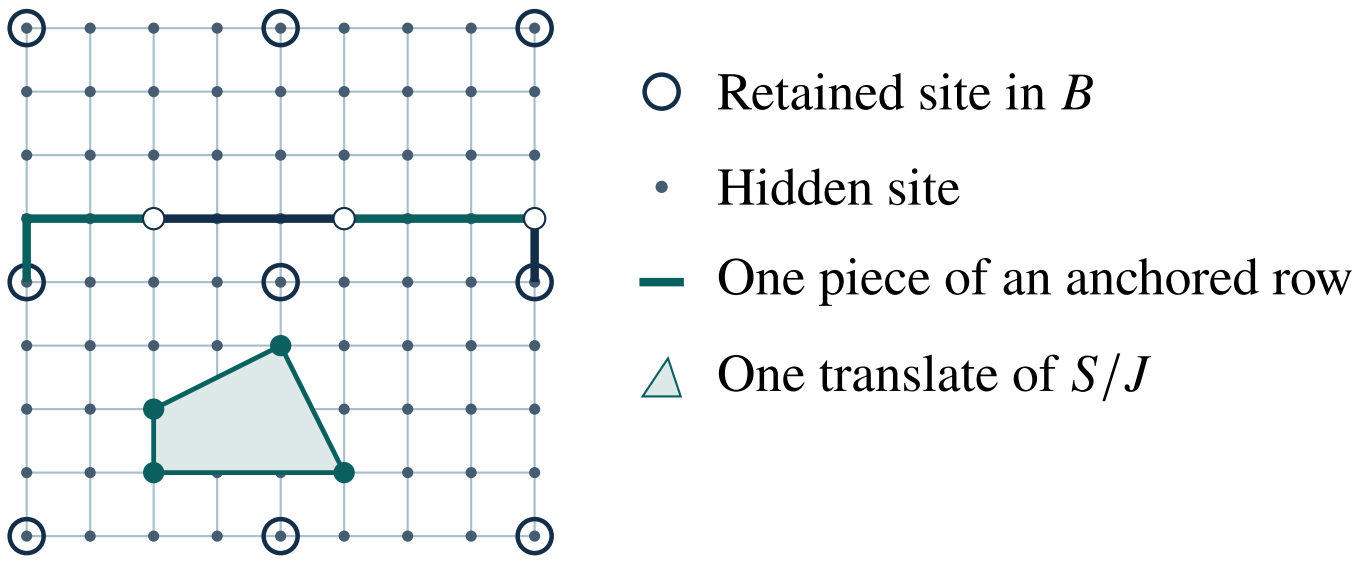

Put a finite set $S\subset\Z^2$ containing $0$ on a spanning tree of
total Euclidean length $l$, and set $W_*=1+4l$. Take as boundary $B$
all sites of a dyadic grid on the closed unit square, including the
interior grid points. Separately label the sites of a hidden grid of
mesh $1/J$. For each $x$ with $x+S/J$ in this grid put one copy of
$T$ there, called a tile. Their number is $b_J=J^2+O_S(J)$.
Append the nearest boundary site to each end of each hidden row and
column, breaking ties consistently. Cut each extended path into
successive pieces of $\lceil\sqrt J\rceil$ edges and one possibly
shorter piece. Adjacent pieces share their endpoint. Put one common
$q$-label on all sites of each piece and denote the product of the
resulting diagonals by $P_J$. Let $G_J$ be $P_J$ times the tiles.
\Cref{fig:sp-grid} shows one row and one tile.

\begin{lemma}[Grid estimates]\label{lem:sp-grid}
Given $T\ne0$ and finitely many nonzero test tensors $L$ on $S$, one
can choose $q,B$ and an open neighborhood $\mathcal U$ of $H|_B$
in the ordinary boundary spectrum normalized to width two, with
$A=\log q$ and $N=2A+H(T)>2$, such that both properties below hold for every sufficiently large $J$.
\begin{enumerate}
\item Every block extension $p$ of a boundary value in $\mathcal U$
satisfies $p(G_J)\ge(N-1)J$.
\item Every boundary value in $\mathcal U$ has an ordinary extension
$p$ with $p(P_J)\le(2A+1)J$, tile widths at most $W_*/J$, and
\[
 Jp(L;x+S/J)\le H(L)+e_x,\qquad
 e_x\ge0,\qquad b_J^{-1}\sum_x e_x\le1
\]
simultaneously for all the tests. Here $x+S/J$ specifies labels,
even when their images have different distances.
\end{enumerate}
An extension preserves the values of all tensors on the old sites.
\end{lemma}

\begin{proof}
We establish the two limiting estimates used in the argument.

\paragraph{Smoothing.}
Let $a$ map the unit square to a complete spectral space with pairwise
distances accurate to $\epsilon=o(1)$, and let $f$ have
$D=\int d(f,a)=o(1)$, both maps measurable with finite image.
Fix a smooth radial nonincreasing probability density $\rho$ supported
in a disk of radius $r<1/2$. On the inner square define $g(x)$ as the
barycenter of $f(x+u)$ with law $\rho(u)\,du$.

For a finite-valued random point $Z$, its barycenter $b$ uniquely
minimizes $E(q)=\mathbb E d(q,Z)^2$. By \eqref{eq:sp-cat} minimizing
sequences are Cauchy and $E(q)\ge E(b)+d(b,q)^2$ by interpolation
from $b$ and passage to the derivative at zero. For independent samples
$Z_k$ form $Y_1=Z_1$ and $Y_k=[Y_{k-1},Z_k]_{1/k}$. Applying
\eqref{eq:sp-cat} and this variance bound conditionally gives
\[
 \mathbb E d(Y_k,b)^2\le(1-1/k)^2\mathbb E d(Y_{k-1},b)^2+E(b)/k^2
 \le E(b)/k.
\]
A continuous convex function at $Y_k$ is bounded by its empirical
average, hence its value at $b$ is bounded by its expectation.
This applies on finite products with the sum of squared distances,
whose barycenters are coordinatewise. In particular the distance
between two barycenters is bounded by the mean paired distance under
any coupling, and we can apply the convexity bound to tensor values
using a common shift.

For $a$ in place of $f$, pairing $x\pm u$ bounds the average squared
distance to any point below by $\int |u|^2\rho(u)\,du-r\epsilon$.
At $a(x)$ it is at most the same second moment plus
$2r\epsilon+\epsilon^2$. Hence
$d(g(x),a(x))\le\|\rho\|_\infty D+\sqrt{3r\epsilon+\epsilon^2}$.
For two centers couple the common density identically and reflect the
excess about the perpendicular bisector. Radial monotonicity makes each
displacement a nonnegative multiple of $y-x$, so the mean displacement
length is $|y-x|$. Each excess density is bounded by
$\|\nabla\rho\|_\infty |y-x|$. Thus
$\Lip(g)\le1+\|\nabla\rho\|_\infty(\epsilon+2D)=1+o(1)$.

\paragraph{Values on the scale of a tile.}
Suppose $g=g_J$ on an open square has $\Lip(g)\le1+o(1)$, and all
fixed tensor placements along $g$ converge in value to $H$. On a
compactly contained closed square $Q$, for fixed rational offsets $w_i$,
put $A_J(x)=Jp(U;(g(x+w_i/J))_i)$ with $U\ne0$. We claim
\begin{equation}\label{eq:sp-micro}
 \int_Q(A_J(x)-H(U;\mathbf w))_+\,dx\to0,
\end{equation}
and in block spaces the same holds with absolute values.

For a nonzero offset $w$ choose a small fixed $\delta'>0$ and divide
$Q$ into squares of diameter at most $h<\delta'|w|/2$. On a square
centered at $b$ let $y=g(b+\delta'w)$, $f_0(x)=d(g(x),y)$ and
$D_J(x)=J(f_0(x)-f_0(x+w/J))$. The function $f_0$ converges uniformly
on compact sets to $|x-b-\delta'w|$ by the Lipschitz bound and finite
nets. In the integral of the difference quotient, translation leaves
only strips of area $O(1/J)$, so replacing $f_0$ by its limit costs
$o(1)$ for fixed subdivision. The limiting negative directional
derivative tends uniformly to $|w|$ as $h\downarrow0$. Since
$D_J\le Jd(g(x),g(x+w/J))\le(1+o(1))|w|$, both approach $|w|$ in
mean in this order of limits. This also handles pairwise distances of
offsets by translating $Q$ by $O(1/J)$.

Replace $g(x+w/J)$ by $z=[g(x),y]_t$ with $t=1/(J\delta')$. By
\eqref{eq:sp-cat},
\[
 J^2d(g(x+w/J),z)^2\le (1-t)(1+o(1))|w|^2
 -2f_0D_J/\delta'+tD_J^2+f_0^2/(\delta')^2.
\]
The mean tends to zero as $J\to\infty$ and then $h\downarrow0$,
since $|f_0/\delta'-|w||\le h/\delta'+o(1)$. For $w=0$ take $y=g(b)$. The corresponding scaled
distance is at most $(1+o(1))h/\delta'$. The movement cost therefore
vanishes in mean. By simultaneous convexity the scaled value after
replacement is bounded by
$p(U;(g(b+\delta'w_i))_i)/\delta'$, which tends to $H(U;\mathbf w)$
by homogeneity and translation invariance. This proves
\eqref{eq:sp-micro}. If a fixed positive deficit persisted on a set
of positive area in block spaces, select centers there along a
subsequence with positive excesses and distance errors tending to zero
on successively longer finite lists of all rational tests. This is
possible by the integral estimates. A diagonal limit of the scaled
values gives a block plane bounded by $H$ with that strict deficit.
Indeed the distances converge to Euclidean distances, the widths are bounded
by the tree estimates, and the extension to real sites uses
\eqref{eq:sp-move}. This contradicts minimality.

\paragraph{Ordinary upper bound.}
At dyadic level $m$ take a neighborhood enforcing errors less than
$1/m$ on all boundary distances and the first $m$ available tests from
an enumeration of rational tensors on dyadic sites. Write $a(x)$ for
the nearest boundary label in the geodesic extension of that configuration.
Then $a$ has uniformly vanishing distance error and all fixed tests
converge to $H$, by dyadic approximation. For fixed large $q$ the second
assertion must hold on all sufficiently fine levels for all sufficiently
large $J$ on each level. Otherwise pass to a failing sequence with
$m,J\to\infty$. Smooth $a$ itself and compose with a contraction about
the center of ratio $\lambda<1$ close to one, taking the smoothing
radius smaller than $(1-\lambda)/4$. This defines $g$ on a neighborhood
of the closed square. Rescaling the values and metric by $1/\lambda$
allows application of \eqref{eq:sp-micro}, since the original values
converge to $\lambda H$. Put the hidden sites at $g(x+u)$ for one
common shift uniform on $[0,1/J]^2$, keeping the boundary fixed.
Coincidences are handled by grouping indices, which respects restrictions
and sums on the full set of labels. The translated tile cells have
disjoint interiors and total area tending to one. Thus the expected
average maximum positive excess over the finite tests tends to zero,
and some shift attains average at most one. The tree bound gives tile
width at most $\lambda(1+o(1))l/J$. Each row or column has length at
most $1+4(1-\lambda)+o(1)$ including the anchors. Taking
$8A(1-\lambda)<1$ proves the required upper bound, a contradiction.

\paragraph{Block lower bound.}
If no common choice worked, let $A=\log q\to\infty$ and choose levels
already satisfying the upper bound, with mesh and distance errors
$o(1/A)$. Choose arbitrarily large $J$ and violating block extensions
along this sequence. In each row or column let $D_i$ be the sum of the
piece diameters and $d_i=1+o(1/A)$ the distance between its two
anchors. Since the width dominates the diameter,
$p(P_J)\ge A\sum_i D_i\ge(2A-o(1))J$. Violation and nonnegative tile
values imply that $D_i-d_i$ has mean $O(1/A)$. For a hidden site its
triangle excess relative to the two anchors is at most $D_i-d_i$ plus
the diameter of its own piece. This last contribution has mean
$O(J^{-1/2})$ over sites, since each piece meets $O(\sqrt J)$ of them.

Thus almost all hidden sites are close to the boundary label nearest
their prescribed coordinate. Indeed, on a sequence with both excesses
tending to zero and coordinates tending to $(x,y)$, write $s,t$ for
distances to row anchors. The squared distance to their segment at
proportion $s/(s+t)$ is at most
$st((s+t)^2-d_i^2)/(s+t)^2$ by \eqref{eq:sp-cat}. Passing to a
subsequence, the proportion tends to $v$, and the same inequality puts
the nearest label to $(v,y)$ at vanishing distance. The column gives
a label near $(x,w)$, so the anchor distances force $(v,y)=(x,w)$.
This proves convergence in measure, and the bound by a fixed constant
plus the row excess gives convergence in mean.

Let $f$ be the hidden placement extended constantly from the lower left
corner of each cell. It satisfies the smoothing hypothesis. On an inner
square $Q'$ apply the block version of \eqref{eq:sp-micro} to its
smoothing and then convexity at the barycenter to obtain
\[
 |Q'|H(T)+o(1)\le J^{-1}\sum_x p(T;x+S/J).
\]
Indeed, the simultaneous shifts select actual tiles almost everywhere
since the offsets are integral mesh steps. Each cell has integrated
weight at most $J^{-2}$ by normalization of the kernel. Choose the
radius sufficiently small and $Q'$ sufficiently large that
$(1-|Q'|)H(T)<1/2$. Adding the lower bound on $p(P_J)$ contradicts
the assumed violation.
\end{proof}

\subsection{Amplifying a violation}

\begin{proof}[Proof of \cref{thm:sp-height}]
Assume a violation for $T_0$ along an unbounded sequence of powers
$m$. A nonzero scalar alone cannot give a violation, since then every
$Z_v$ vanishes and the product formula applies, with integrality outside
$\Sigma$. Translate and dilate the sites to $S\subset\Z^2$ containing
zero, multiplying the gap $\delta$ by the same dilation. Put
$\eta=-\sum_v a_v/(2|\Sigma|)$, choose $k_p$ nearest to
$m(a_p+2\eta)/\log p$ and multiply the entire decomposition by
$u_m=\prod_{p\in\Sigma,\ p<\infty}p^{k_p}$. Then
$\log|u_m|_v=-m(a_v+2\eta)+O(1)$, including infinity by the product
formula. Write the rescaled decomposition as $T=E_v+Z_v$, where
$T=u_mT_0^m$ remains integral outside $\Sigma$. For large $m$,
\[
 \begin{aligned}
 \log F_v(E_v)&\le-\eta m,& \log F_v(Z_v)&\le C_*m,\\
 H(Z_v)&\le H(T)-m\delta,& H(E_v)&\le H(T)+W(S)\log 2 .
 \end{aligned}
\]
Here $C_*$ is independent of $m$ by the triangle inequality. Fix
rational $0<\alpha<1$ with $-(1-\alpha)\eta+\alpha C_*\le-\eta/2$.
Choose the tree for $W_*$, then fix one sufficiently large $m$ so
that, ignoring zero terms,
\begin{equation}\label{eq:sp-gaps}
 \begin{aligned}
 (1-t)\log F_v(E_v)+t\log F_v(Z_v)&\le-100&& (0\le t\le\alpha),\\
 (1-t)H(E_v)+tH(Z_v)&\le H(T)-100W_*&&(\alpha\le t\le1).
 \end{aligned}
\end{equation}

Use \cref{lem:sp-grid} for $T$ and all nonzero $E_v,Z_v$. Only
$O(J)$ label factors meet the boundary, so the sum of logarithms of
boundary dimensions of $G_J$ is at most $c_1J$ for a fixed $c_1$.
Choose $M>\max\{N,2c_1+1\}$. We next construct nonzero integral boundary
tensors $C,D,Y$ and an integer $m_0>0$, all independent of $J$.
Writing $p_0=H|_B$ and
\[
 d(p)=\frac{p(D)-p(C)}{m_0},\qquad y(p)=\frac{p(Y)-p(C)}{m_0}
\]
for normalized ordinary boundary values $p$, we require
\begin{equation}\label{eq:sp-sep}
 \begin{gathered}
 d(p_0)>y(p_0),\qquad d(p)<N-1,\qquad y(p)>N-10,\\
 p\notin\mathcal U\ \Longrightarrow\ d(p)<0,\quad y(p)>M.
 \end{gathered}
\end{equation}
To construct them, take finitely many nonzero integral tests $T_i$ with
$\max_i|p(T_i)-p_0(T_i)|<\epsilon'$ implying $p\in\mathcal U$.
For $P=\prod_i T_i^k$ let $P_i^\pm$ replace one exponent by $2k$ or
$0$. Choose integer multiplicities $l,l_i^\pm$ with
$|2\log(l_i^\pm/l)\pm kp_0(T_i)|<1$, possible by rational approximation.
For $P'=lP$ and $Q=\bigoplus_{i,\pm} l_i^\pm P_i^\pm$, the difference
$b(p)=p(Q)-p(P')$ is within $1+2\log(2\#\{i\})$ of
$k\max_i|p(T_i)-p_0(T_i)|$ by \eqref{eq:sp-sum}. Put
$C=sP'Q$, $D=u(P')^2$, $Y=vQ^2$, choosing positive integers
$s,u,v$ with $2\log(u/s),2\log(v/s)$ within one of
$m_0(N-2),m_0(N-5)$, respectively. Then
$m_0 d(p)=2\log(u/s)-b(p)$ and $m_0 y(p)=2\log(v/s)+b(p)$.
First taking $m_0$ large compared with the fixed errors, and then
$k\epsilon'/m_0$ large compared with $M+N$, gives \eqref{eq:sp-sep}.

Now set
\[
 R=G_J^{m_0}C^J .
\]
For all large $J$ we have $D^J\preceqbl R$. Indeed, if the boundary
width is zero the value of $D$ is zero. Otherwise normalize the
boundary width to two. For block characters whose restriction belongs
to $\mathcal U$ this follows from $p(G_J)\ge(N-1)J$ and
\eqref{eq:sp-sep}. Outside the neighborhood $p(D)<p(C)$ suffices.
Apply \cref{lem:sp-compare}, clearing denominators as needed.

There are $a=m_0 b_J$ tile slots in $R$. At $v$ expand the $an$
tiles in $R^n$ using $T=E_v+Z_v$. Keep the sum $C_v$ of words with at
least $\alpha an$ occurrences of $Z_v$. Each discarded nonzero word
has tile log norm at most $-100an$ by \eqref{eq:sp-gaps}. The
$O(J^{3/2})$ labels of fixed size in $P_J$ give
\[
 \log F_v(R^n-C_v)\le(-100+\log2)an+O(m_0J^{3/2}n+Jn)
 \le-10J^2n .
\]
For a block of length $s'$ specify the number $i_j$ of occurrences
of $Z_v$ in each of the $a$ slots. Multiply the corresponding sums
of words by $P_J^{m_0s'}C^{Js'}$ to get a block array of weight
$\sum_j i_j-\alpha as'$. There are at most $(s'+1)^a$ arrays.
For every partition the products of nonnegative total weight count
each retained word exactly once.

Consider any such nonempty block list of total length $L$, after
arbitrary integral local maps to the required boundary output. Call
its product $V$. For $p\in\mathcal U$ use the \emph{same} ordinary
extension of \cref{lem:sp-grid} throughout. A slot at $x$ with count
$i$ in a block of length $s'$ costs at most
\[
 J^{-1}\big((s'-i)H(E_v)+iH(Z_v)+s'e_x+W_*s'\log2\big)
\]
by folding at most $2^{s'}$ words only on its tile. The maps cannot
increase value. The total fraction is at least $\alpha$, so
\eqref{eq:sp-gaps} and the mean error bound give
\begin{align*}
 p(V)&\le JL p(C)+m_0 L\left((2A+1)J+
 \frac{b_J}{J}\big(H(T)-100W_*+1+W_*\log 2\big)\right)\\
 &\le JL\big(p(C)+m_0(N-10)\big)<JLp(Y).
\end{align*}
Here $b_J/J^2\to1$ and $W_*\ge1$, so the required $J$ is independent
of the list. For $p\notin\mathcal U$ first contract the hidden sites,
which do not touch $C^{JL}$. The remaining factor has at most
$\exp(c_1Jm_0 L)$ boundary coordinates. Expanding in that basis at width
two gives $p(V)\le JL(p(C)+2c_1m_0)<JLp(Y)$ even after the boundary
maps. Zero products satisfy the strict inequality automatically.
This verifies both hypotheses of \cref{lem:sp-local} for the same
$D,Y$ and arbitrarily large $J$. Hence $D\preceqbl Y$, contradicting
$d(p_0)>y(p_0)$ on the minimal block plane.
\end{proof}

\section{A matrix obstruction from the position of a marked factor}\label{sec:four}

Suppose one could encode a distinguished matrix and a large family of
approximations to it by polynomial identities. An upper bound from the
product formula would then make one marked substitution in a long
tensor power inexpensive, even with its position recorded at one vertex.
Over a residue field we can test for the substitution. A successful test
makes the very same position visible at every vertex. The price of
recording a shared index is the semiperimeter of a polygon times the
logarithm of its size. The test costs only the length of the base times
that logarithm, up to an overhead independent of the number of tests.
We make the resulting discrepancy quantitative by specializing the
one-target argument of \cite[Sections~3 and~5]{vojta} to one
auxiliary center at each prime. The position test originates in
\cite[Sections~11--12]{abc}.

\subsection{The forbidden data}

We use $p$-typical Witt vectors of length $s$. The ghost polynomials
$w_j(Z)=\sum_{i=0}^{j}p^i Z_i^{p^{j-i}}$ specify addition and
multiplication by coordinatewise operations on ghosts over $\Z$ followed
by reduction of the resulting coordinate polynomials modulo $p$.
Integers enter through the unit $(1,0,\ldots,0)$. Assign weight $p^j$
to coordinate $j$, starting at zero. A scalar polynomial is a formal
polynomial in these coordinates, with degree measured by weight. Its jet
at $z$ through weight $u$ retains all terms of weight at most $u$ in
$f(z+\Xi)$, using Witt addition. In particular all the following
identities of jets are polynomial identities. We recall the algebra
behind these conventions in \cref{sec:witt}.

\begin{definition}[One center per auxiliary prime]\label{def:obstacle}
Let $s,C,K,X,H_0$ be positive integers with $s\ge2$ and let
$0<\rho<1/4$, $0<\zeta\le1$ be rational.
Write $\Obs(s,C,\rho,\zeta,K,X,H_0)$ for the assertion below.
For integers $T\ge H_0$ and $f,r,d\ge1$ satisfying
\[
 f^4\le X,\qquad d\le r,\qquad \log r\le T,\qquad
 \log(r/d)\le\sqrt X ,
\]
the following data cannot coexist. All vectors are in $\Z^f$,
all constant matrices in $\Z^{r\times d}$, and $\|\cdot\|$ is the
largest absolute entry. Put $\bsim=\lfloor e^{-10X}T\rfloor$.
\begin{enumerate}[label=(\roman*)]
\item A center $\|z_*\|\le e^{2T/K}$ and matrices
$S_1,S_2$ of full column rank over $\Q$, supported on disjoint sets of
rows, with $\|S_i\|\le e^{3T^2}$ and
\[
 \log\|S_1\|-\log\gcd(S_2)\le-\zeta T^2 ,
\]
where the gcd of all entries is taken positive.
\item A set $\calP$ of $\lceil e^{901X}\rceil$ primes with
$e^{-400X}T\le\log\ell\le e^{-399X}T$. Each $\ell$ has a center and a
matrix, possibly repeated across primes, with
\[
\begin{aligned}
 \log\max(1,\|z_\ell\|)&\le e^{-390X}T,&
 z_\ell&\equiv z_*\pmod{\ell^s},\\
 \log\max(1,\|D_\ell\|)&\le e^{-150X}T^2,&
 D_\ell&\equiv S_1-S_2\pmod{\ell^{\bsim}} .
\end{aligned}
\]
\item For arbitrarily large primes $p\equiv1\pmod4$ there is a
$d\times r$ scalar polynomial matrix $G$ over $\F_p$ on $f$ Witt
vectors, of degree at most $CTP$ where $P=p^{s-1}$. Through weight
$\rho TP$ its jets satisfy
\[
 GS_1=GS_2=I_d\ \text{at }z_*,
 \qquad GD_\ell=0\ \text{at }z_\ell\quad(\ell\in\calP).
\]
Matrices are reduced modulo $p$, whereas centers enter the Witt ring.
\end{enumerate}
A set $\calA$ of tuples is \emph{sufficient} if it is computably
enumerable and, for every allowed $s,C,\rho,\zeta$, it contains tuples
with arbitrarily large $K$ and, for each such chosen $K$, arbitrarily
large $X$ with some $H_0$. Thus $K$ is fixed before the lower bound on
$X$ is imposed. Write $\ThA$ for $\ZC$ extended by the corresponding
sentences with standard numerals.
\end{definition}

\paragraph{Parameters.}
In this and the next section write $W=\Wrk$, $\lambda=\lker$ and
$M_0=\Cmask$. Set
\[
\begin{gathered}
 c=10^{-4},\quad \gamma=c/(4C),\quad a=\rho\gamma/4,\quad
 L_0=4s^2,\quad W=\binom{s+2}{3},\quad U_s=3s^3 2^s,\\
 \beta=a/L_0,\quad \Cdim=(2L_0/a)^W,\quad
 J=1000,\quad \kappa=10J/\beta,\quad
 r_0=1+1/(8s),\quad \lambda=1/(128sW),\\
 M_0=\min\{r_0^j:j\in\N,\ \lambda r_0^j\ge\kappa+1\}.
\end{gathered}
\]
Choose an integer $R>10^6$ at least as large as every member of
\[
 \{24s,L_0,W,(2U_s)^s,2160sL_0U_s,\gamma^{-1},a^{-1},
 \beta^{-1},\Cdim,\lambda^{-1},\kappa,M_0,\zeta^{-1}\}.
\]
Take integers $B>R^{1000}$ and $K>2^{B^4}$. Let $Q\ge2$ be a power of
two with $Q^2>K$.

\begin{theorem}\label{thm:obstacle}
Assume the power-height obstruction of \cref{thm:sp-height}.
For all the choices above, put
\[
 n=Q^2,\qquad X=nB,\qquad H_0=2^{X^2}+1 .
\]
Then $\Obs(s,C,\rho,\zeta,K,X,H_0)$ holds. The resulting tuples
form a sufficient set $\calA$.
\end{theorem}

All tests in this enumeration use integer arithmetic and rational
comparisons. In particular $r_0^j\ge 1+j/(8s)$ guarantees termination.
After fixing $R,B$, one may increase $K$ arbitrarily and then let $Q$
grow. It remains to prove the assertions being enumerated.

\subsection{What is needed from the two constructions}

For a contradiction fix forbidden data. Thus $f\le Q$ and
$\log(r/d)\le n$ since $n>B$. Two inputs to the argument are proved
below. We give their precise statements here so the reader can see
where the losses occur.

\paragraph{Rational and residue-field comparison.}
Set $l=1/100$, $G_0=2M_0$, $c_0=l\beta\lambda/100$ and
$t=c_0/(100(J+M_0+5))$. Use the points
\[
 A=(-1,0),\quad L=(0,t),\quad M=(l,t),\quad T_0=(l+G_0,0),
 \qquad O=(0,0),\quad N_0=(l,0).
\]
Let $a_0=|AL|$, $g_0=|MT_0|$, $s_A=|AT_0|$, and
$w=(a_0+l+g_0+s_A)/2=s_A+e_0$.
The two lower interior points are used only during decoding. In the
diagram the vertical separation and the short edge are enlarged.
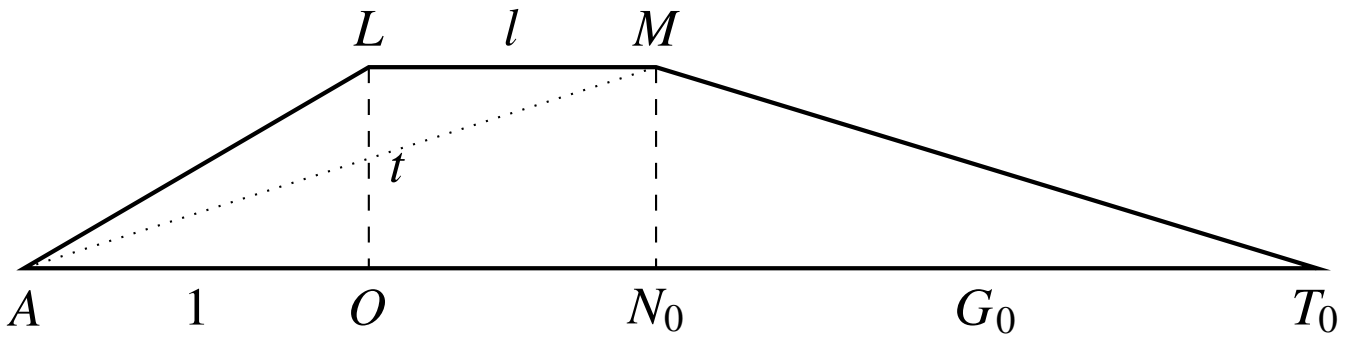
\begin{center}
\begin{tikzpicture}[scale=.95, every node/.style={font=\small}]
\draw[thick] (0,0) node[below]{$A$} -- (2.4,1.4) node[above]{$L$}
 -- node[above]{$l$} (4.4,1.4) node[above]{$M$}
 -- (9,0) node[below]{$T_0$} -- cycle;
\draw[dashed] (2.4,1.4)--node[right]{$t$}(2.4,0)node[below]{$O$}
 (4.4,1.4)--(4.4,0)node[below]{$N_0$};
\draw[dotted] (0,0)--(4.4,1.4);
\node[below] at (1.2,0) {$1$};
\node[below] at (6.7,0) {$G_0$};
\end{tikzpicture}
\end{center}

We need a real functional $\calH$ on nonzero rational tensors
($\calH(0)=-\infty$), additive on products and monotone under
restriction. On a configuration of semiperimeter $w>0$,
$\mathcal N(Y)=\exp(\calH(Y)/w)$ adds on direct sums and is
subadditive on sums. Nonzero scalars have value zero and an identity
$I_{ab}(u)$ between sites $a,b$ has value $|ab|\log u$. For any fixed
nonzero array on the trapezoid, $\calH$ is convex in the common height
of $L,M$ over all rational heights. For any finite set $S$ of primes,
decompositions $Y=A_p+B_p$ of a nonzero four-site tensor and $\eta>0$,
we shall use
\begin{equation}\label{eq:fourlocal}
 0\le\eta\sum_{v\notin S}\log F_v(Y)+
 \sum_{p\in S}w\log\left(
 \sum_{Z\in(A_p,B_p)}
 \frac{\mathcal N(Z)}{\mathcal N(Y)}F_p(Z)^{\eta/w}\right).
\end{equation}
Here $F_v$ is the Euclidean norm at infinity and the maximum entry
norm elsewhere, with $|p|_p=p^{-1}$.

Along a subsequence of certificate primes we need functionals $H_p$
on tensors over $\F_p$ supported on subsets of the six sites. On a
prescribed finite list of nonzero rational tensors they agree on
reductions with $\calH+o(1)$. The restriction, product, sum, direct
sum and identity rules hold up to additive $o(1)$ in logarithmic
values. Two further rules apply.
\begin{itemize}
\item Copying an index of size $u$ already equal at $a,b$ on the
support to a third site $z$ costs at most
$(|az|+|zb|-|ab|)\log u+o(1)$.
\item For a nonzero tensor on the rectangle $L,M,O,N_0$, with left--right and top--bottom
flattening ranks $r_h,r_v$, the value is at most
$l\log r_h+t\log r_v+o(1)$.
\end{itemize}
Only a fixed number of operations on arrays of prescribed polynomial
size in $p$ are required, uniformly for varying entries. We justify
these statements in \cref{subsec:fourcomparison}.

\paragraph{Transport.}
A mask is a unit upper triangular integer matrix of size $s+1$.
Write $[D]=\{1,\ldots,D\}$. Let $\calX_L$ consist of masks bounded in absolute value by $e^{w'L}$
on superdiagonal $w'$. Write $L_-=B/(2W)$, $L_+=M_0L_-$,
$m_\pm=|\calX_{L_\pm}|$. For a family $\calR$ of rational matrices put
$h(\calR)=\sum_v\log\max(1,\max_{R'\in\calR}\|R'\|_v)$, using
maximum entry norms throughout. Labels are $*$ and the primes
$i=\ell\in\calP$. By \cref{thm:transport}, $\log m_-\le B$,
$\log m_+\le M_0 B$ and we have the following objects.
\begin{enumerate}[label=(\alph*)]
\item There are balanced surjections (all fibers equal)
$m^\pm:[D]\to\calX_{L_\pm}$ with $\log D\le T$, and invertible
$D\times D$ rational matrices $R_{ij}$ for $j\in[n]$, integral at all
auxiliary primes, satisfying
\[
\begin{gathered}
 R_{\ell j}\equiv R_{*j}\pmod{\ell^{\bsim}},\qquad
 \sum_j h(\{R_{*j}\})\le\zeta T^2/4,\quad
 \sum_j h(\{R_{ij}:i\ne *\})\le e^{-200X}T^2 .
\end{gathered}
\]
\item For each sufficiently large certificate prime $p$ there is a
quotient $\pi:V\to H=\F_p^b$ with $b\ge1$,
$d_V=\dim V\le\Cdim b$ polynomially bounded in $p$. There are
sections $F^-_\alpha,F^+_{ij,\delta}$ indexed by input and output
masks. Write $\mathbf F^-,\mathbf F^+_{ij}$ for the corresponding
block diagonal maps indexed by $m^-(x),m^+(y)$, respectively. Then
\begin{equation}\label{eq:fourtransport}
\begin{aligned}
 (R_{ij}\otimes I_V)\mathbf F^- -
 \mathbf F^+_{ij}(R_{ij}\otimes I_b)&=E_{ij}+E'_{ij},\\
 \codim\bigcap_i\ker E_{ij}&\le e^{-\lambda B}Db,\qquad
 \rank E'_{ij}\le e^{-\kappa B}Db .
\end{aligned}
\end{equation}
\item Each tuple $v$ of $n$ output masks has a single decoder
$\calD_v:V^{\otimes n}\otimes\F_p^r\to H^{\otimes n}\otimes\F_p^d$.
On pure tensors $u=\bigotimes_j u_j$ with
$u_j\in\im F^+_{ij,v_j}$ except in at most $\beta n$ positions, it gives
\[
 \calD_v(u\otimes Z_i x)=
 \begin{cases}\pi^{\otimes n}(u)\otimes x&i=*,\quad Z_*=S_1,\\
 0&i\ne *,\quad Z_i=D_i .
 \end{cases}
\]
\end{enumerate}
The letter $b$ here denotes a dimension. The prime-power exponent
remains $\bsim$.

\subsection{The cost of replacing exactly one factor}

For each label build the four-site array
\[
 (W_i)_{u,x,y,v}=
 \ind_{u=m^-(x)}\ind_{v=m^+(y)}
 \prod_{j=1}^n (R_{ij})_{y_j,x_j},
 \qquad x,y\in[D]^n .
\]
The sites are in order $A,L,M,T_0$, with masks applied coordinatewise.
For an $r\times d$ matrix put the column at $M$ and the row at $T_0$.
In the following formulas all explicit label vectors are at $M$.
Fix $i_0\in\calP$ and put
\[
\begin{aligned}
 U&=\sum_{i\ne *}e_i\otimes W_i\otimes D_i,&
 U'&=U+e_*\otimes W_*\otimes(S_1-S_2),\\
 C_j&=e_{i_0}\otimes W_*\otimes S_j\quad(j=1,2),&
 X_m&=\sum_{k=1}^m e_k\otimes U^{\otimes(k-1)}\otimes C_1
                       \otimes U^{\otimes(m-k)} .
\end{aligned}
\]
Define $h_0=T^2$, $m_*=\lceil e^{100X}\rceil$,
$\sigma=\zeta/2$, $\alpha=\sigma/(2(\sigma+20))$ and
$L_c=1+w\log(3/(2^\alpha-1))$.

\begin{lemma}\label{lem:fourreplace}
$U\ne0$ and $\calH(X_m)\le m\calH(U)+L_c$ for $1\le m\le m_*$.
\end{lemma}
\begin{proof}
Write $\Lambda(Y)=\sum_v\log^+ F_v(Y)$, with zero contributing zero.
Each of $U,U',C_1,C_2$ has at most
$L_1=(|\calP|+1)m_-^nm_+^nD^{2n}rd$ entries. Thus
$\log L_1\le10XT$ and $\frac12\log(m_*L_1)\le e^{-200X}h_0$
since $T>e^{10000X}$. By disjoint labels and row supports, the joint height bound
in (a) and the single Euclidean norm conversion at infinity,
\[
 \Lambda(U)\le2e^{-150X}h_0,\qquad \Lambda(U')\le5h_0 .
\]
The target block is nonzero since the $R_{*j}$ are invertible
and $S_1,S_2$ have positive rank and disjoint row supports. From $U'$ project to $U$, then duplicate
the $\ell$-block into the target slot to obtain $V_\ell$. Both
operations are at $M$, so $U'-V_\ell$ is also a restriction of $U'$.
At $\ell$ both arrays are integral and
$F_\ell(U'-V_\ell)\le e^{-A_1}$ with $A_1=e^{-410X}h_0/2$.
Apply \eqref{eq:fourlocal} to these decompositions. With
$u=\Lambda(U')/(|\calP|A_1)\le10e^{-491X}$, $x=A_1\eta/w$, we get
\[
 \mathcal N(U)/\mathcal N(U')\ge e^{-ux}-e^{-x}\quad(x>0).
\]
This proves nonvanishing. Taking $x=-\log u/(1-u)$, or a limit if
$u=0$, gives
$m_*(\calH(U')-\calH(U))\le2m_*wu(1-\log u)<1$, using $w<e^X$.

Now set $Y=X_m$. At primes dividing $g=\gcd(S_2)$ let $E_v$ be
$X_m$ with $C_1$ replaced by $C_2$. Elsewhere put $E_v=Y$. Set
$Y_v=Y-E_v$. All $E_v$ are nonzero. Distinct positions are
orthogonal at infinity and occupy disjoint coordinates at finite
places. Put $\Delta=(m-1)\Lambda(U)+\frac12\log(mL_1)\le\zeta h_0/4$.
Taking out the gcd at the selected primes gives
\[
 \sum_v\log F_v(E_v)
 \le\Delta+\zeta h_0/4+\log\|S_1\|-\log g\le-\sigma h_0.
\]
Dropping the gcd saving bounds the sum of positive parts by $10h_0$.
The same bound holds for $\sum_v\log^+F_v(Y_v)$ by integrality of
$S_1-S_2$ and the target height bound.

To see how this forces a large $Y_v$, suppose
$r_1=\max_v\mathcal N(Y_v)/\mathcal N(Y)<(2^\alpha-1)/3$.
Expand $Y^{\otimes q}=(E_p+Y_p)^{\otimes q}$ at each $p\mid g$
and split at $\alpha q$ occurrences of $Y_p$ into a low part and a
high part. Weighting each term of the latter by $2^{k-\alpha q}\ge1$
for $k$ occurrences bounds its normalized $\mathcal N$ by
$\theta^q$, $\theta=2^{-\alpha}(1+3r_1)<1$, since
$\mathcal N(E_p)\le(1+r_1)\mathcal N(Y)$. The low part costs at most
$1+\theta^q$ in the same units. Put $e_v=\log F_v(E_v)$,
$c_v=e_v^++\log^+F_v(Y_v)$ and $b_v=(1-\alpha)e_v+\alpha c_v$.
The two local norms are at most $e^{qb_p}$ and $e^{qc_p}$ by the
ultrametric inequality. Choose $\eta>0$ with
$\eta(c_p-b_p)\le-w\log\theta$ at every selected prime. Then
\eqref{eq:fourlocal} gives $0\le q\eta\sum_v b_v+
\#\{p:p\mid g\}w\log3$, impossible as $q\to\infty$ because
$\sum_v b_v\le-\sigma h_0/2$.

Finally every nonzero $Y_v$ is a restriction of $(U')^{\otimes m}$
at $M$. Keep precisely the words with one star, relabel it $i_0$
and output its position. Thus $\calH(Y)\le m\calH(U')+L_c-1$,
as required.
\end{proof}

\paragraph{Two estimates on the boundary.}
Write $H_U=\calH(U)$ and
$P_{\rm ref}=a_0 n\log m_-+l n\log D+g_0(n\log m_++\log d)$.
We have
\begin{equation}\label{eq:fourbounds}
 H_U\le P_{\rm ref}+g_0n,\qquad
 \calH(W_*)+g_0\log d\ge P_{\rm ref}-5e_0X .
\end{equation}
Indeed $U$ is a restriction of three identities along $AL,LM,MT_0$
of sizes $m_-^n,D^n,m_+^nr$. At $L$ check $u=m^-(x)$. At $M$, given
$x$, output mask $v$ and row index, sum over $i,y$ and columns with
$v=m^+(y)$, using the coefficients of $W_i,D_i$. This proves the
first bound. For $W_*$ alone, varying the common height to $z$ gives
the same upper bound without rows,
\[
 f(z)=\calH_z(W_*)\le
 P_0(z)=n\left(\sqrt{1+z^2}\log m_-+l\log D+
                     \sqrt{G_0^2+z^2}\log m_+\right).
\]
At $z=0$ this is sharp. Add identities of sizes $(D/m_-)^n,(D/m_+)^n$
along the outer edges. Contract at $L,M$ against the respective
numbers of $x,y$ inside their mask fibers. The two endpoints now
recover the entire invertible matrix $\bigotimes_j R_{*j}$, worth
$s_A n\log D$. Subtracting the costs gives $f(0)\ge P_0(0)$.
Convexity and $f(-u)\le f(0)+O(u^2)$ as rational $u\downarrow0$ yield
$f(t)\ge f(0)$ by taking secant slopes.
Finally $2e_0=(a_0-1)+(g_0-G_0)$, so $t^2/6\le e_0\le t^2/2$ and
$(a_0-1)+M_0(g_0-G_0)\le3t^2/4\le5e_0$. Hence
$P_0(t)-P_0(0)\le5e_0X$.

\subsection{Testing one position}

Pass to certificate primes tending to infinity. Require comparison
simultaneously on $U,X_{m_*},X_{m_*-1},W_*$, with a polynomial size
bound covering the calculations that follow. This is possible because
all rational data are fixed before $p$ varies and the only growing
dimensions are bounded by fixed powers of $d_V$. In all subsequent
uses of $H_p$, errors of size $o(1)$ may be added to the displayed
bounds. The number of summands can depend on $T$ but is independent
of $p$.

For $U$ or $C_1$, keep the masks $u,v$ and replace each row vector
$e_j$ at $T_0$ by
\[
 \sum_{a'\in[b]^n} e_{a'}^{(A)}\otimes
 \calD_v\big((\bigotimes_{k=1}^n F^-_{u_k})e_{a'}\otimes e_j\big)^{(T_0)} .
\]
Denote the operation by $\Act$. Its intended result on $C_1$ is
\[
 C_{\rm id}=e_{i_0}^{(M)}\otimes W_*\otimes I_{MT_0}(d)
                    \otimes I_{AT_0}(b^n),\qquad
 P_{\rm id}=P_{\rm ref}+s_A n\log b .
\]

\begin{lemma}\label{lem:fourerr}
$\max\{H_p(\Act(U)),H_p(\Act(C_1)-C_{\rm id})\}
\le P_{\rm id}-c_0X+o(1)$.
\end{lemma}
\begin{proof}
Take all auxiliary labels together or the single target, writing
$\tau(i)=i$ in the first case and $\tau(*)=i_0$ in the second.
Put $B_{ij}=\mathbf F^+_{ij}(R_{ij}\otimes I_b)$ and
$\Delta_{ij}=E_{ij}+E'_{ij}$. Form the rectangle tensor
\[
 \calE=\sum_i e_{\tau(i)}^{(M)}\otimes
 \sum_{\substack{S\subseteq[n]\\|S|>\beta n}}
 \bigotimes_{j=1}^n
 \begin{cases}
 \Delta_{ij}&j\in S,\\ B_{ij}&j\notin S .
 \end{cases}
\]
The two input indices $x,a'$ sit at $L,O$ and the two output indices
$y$ and the $V^{\otimes n}$ index sit at $M,N_0$. Attach the masks
at $A,T_0$, move the two lower indices to those endpoints respectively,
insert $Z_i$ at $M$, transfer its row to $T_0$ and apply the decoder
there. Including all $S$ would give the actual test since
$B_{ij}+\Delta_{ij}=(R_{ij}\otimes I_V)\mathbf F^-$. With
$|S|\le\beta n$ the decoder annihilates the auxiliary terms. For the
target it applies $\pi^{\otimes n}$, which kills every difference
because both maps are sections. The empty set contributes precisely
$C_{\rm id}$. Thus the displayed sum yields the desired error.

For the left--right rank split the differences, marking each channel
by $B,E$ or $E'$. With $k,k'$ occurrences of $E,E'$, the rank for
one pattern, \emph{including} its labels, is at most
\[
 (Db)^n\min\{e^{-\lambda B k},e^{JX-\kappa B k'}\}.
\]
For the first estimate factor through the common quotient by the
intersection of the kernels on every $E$ channel. The second adds the
individual ranks over at most $e^{JX}$ labels. One of $k,k'$ is at
least $\beta n/2$ and $\kappa\beta=10J$. Hence summing over at most
$3^n$ patterns yields $r_h\le(Db)^n e^{-\beta\lambda X/4}$, since
$\log4<\beta\lambda B/4$. For the other rank keep each difference
intact. At fixed $i,x,y$ the slice lies in the product of the spans of
the input and output sections in each channel. Consequently
$r_v\le e^{JX}(m_-+m_+)^n\le e^{(J+M_0+1)X}$.
If $\calE=0$, its value is $-\infty$. Otherwise the rectangle bound gives
$H_p(\calE)\le l n\log(Db)-(25-1/100)c_0 X+o(1)$.

An index of size $u$ moves from $a$ to $b$ by contracting against
$I_{ab}(u)$. A function of a basis index can be copied locally before
the move. Thus the remaining cost is at most
\[
 a_0n\log m_-+g_0n\log m_++n\log b+
 G_0 n\log d_V+g_0\log r+o(1).
\]
The excess over the reference terms is bounded by
$n(G_0\log\Cdim+g_0)<19c_0X$, since $G_0\le2R$, $\Cdim\le R$,
$c_0^{-1}<R^3$ and $B>R^{1000}$. This proves both bounds.
\end{proof}

\paragraph{Recovering a position.}
Put $m=m_*$ and $Z=(m-1)H_U+P_{\rm id}+s_A\log m$.
Let $Y$ be the sum over positions $j$ of $X_m$ tested in position $j$,
with an extra copy of $j$ at each endpoint. This is a restriction of
\[
 X_m\otimes I_{AT_0}(m)\otimes I_{AT_0}(d_V^n).
\]
Indeed the first identity selects the same position at both ends.
Expand the tensor product of input sections in a basis of $V^{\otimes n}$
at $A$ and contract that basis with the decoder at $T_0$ using the
second identity. Keep untested row indices in increasing order.
By \cref{lem:fourreplace} and \eqref{eq:fourbounds},
\[
 H_p(Y)\le Z+L_c+n(g_0+s_A\log\Cdim)+o(1).
\]
In the ideal test $Y_*$ only the marked position survives and $C_1$
there becomes $C_{\rm id}$. The position is shared by $A,M,T_0$.
Copy it to $L$ at cost $\delta\log m$, where
$\delta=a_0+l-|AM|=2l(a_0-1)/(a_0+l+|AM|)\le e_0/10$.
The result is a genuine direct sum. Each of its $m$ blocks has value
$(m-1)H_U+\calH(W_*)+g_0\log d+s_A n\log b+o(1)$, since a fixed
position label can be added and removed by local maps. Thus by
\eqref{eq:fourbounds},
\[
 H_p(Y_*)\ge Z-5e_0X+(e_0-\delta)\log m+o(1)
                \ge Z+85e_0 X+o(1).
\]
For each fixed test position $j$ the error on a hit has the factor
$\Act(C_1)-C_{\rm id}$ and $m-1$ copies of $U$. All misses together
are a restriction of $X_{m-1}\otimes\Act(U)$ by inserting the tested
factor at $j$ and relabeling the other positions in order. Thus only
$2m$ summands are charged. By \cref{lem:fourreplace,lem:fourerr},
\[
 H_p(Y-Y_*)\le Z+L_c-c_0X+e_0\log m+w\log 2+o(1)
       \le Z+L_c+(w+e_0)\log 2+o(1),
\]
where $100e_0\le c_0$. Compare $Y_*=Y-(Y-Y_*)$ by the sum rule,
cancel $Z$ before taking the limit, and divide by $n$. We get
\[
 85e_0 B\le L_c+g_0+s_A\log\Cdim+(2w+e_0)\log2 .
\]
The right side is less than $12R^2$ since $w\le4R$,
$\alpha\ge1/(82R)$ and $3/(2^\alpha-1)<492R$. The left side exceeds
$85R^{989}$ since $t^{-1}<R^5$ and $e_0^{-1}<R^{11}$. This contradiction
proves \cref{thm:obstacle} subject to the two inputs.

\subsection{From the power-height obstruction to local comparison}
\label{subsec:fourcomparison}

We now derive the first input. We adapt the local construction of
\cite[Part~A]{adelic} to finite rational places, where the ultrametric
inequality saves a term in the width of the sum bound. Large powers
of a fixed rational tensor produce a functional at each prime. Only
after these functionals have exact values on all lines do we vary the
prime, following the reduction argument of \cite[Section~9]{abc}.

\paragraph{A local infimum.}
Let $\calH$ be the rational plane functional of \cref{thm:sp-height}.
For a finite site set $S$ write $w(S)$ for its semiperimeter and
$B_w(c_i)=w\log\sum_i e^{c_i/w}$, with $B_0=\max$. Fix $\eta>0$.
At each prime $p$, with $w$ the width of the format, set
\[
 c_p(Y)=\calH(Y)+\eta\log F_p(Y),\quad
 r_p(Y)=\inf_{Y=\sum_iY_i} B_w(c_p(Y_i)),\quad
 b_p(Y)=\lim_{m\to\infty}\frac{r_p(Y^{\otimes m})}{m}.
\]
Here the decompositions are finite and rational. On nonzero inputs the
last limit is an infimum by subadditivity, since $B_w$ adds on lists
of pairwise sums. It lies between $\eta\log F_p(Y)$ and $c_p(Y)$ by
the ultrametric inequality and the one-term decomposition.

In fact $Y^{\otimes m}$ has a decomposition into $e^{o(m)}$ terms
of individual cost $\le mb_p(Y)+o(m)$. Repeat a fixed near-optimal
decomposition of a power, grouping words by multiplicities. For a group
of $N$ words of type $(n_i)$ the cost is bounded by
$\sum n_i c_p(Y_i)+w\log N$, since all words have the same norm.
This is at most $(\sum n_i)B_w(c_p(Y_i))$ by the multinomial expansion.
The number of groups is polynomial for that fixed decomposition.
Use a bounded remaining power and let the approximation improve along
successive thresholds of $m$. Conversely, any such decomposition along
a subsequence implies the corresponding upper bound on $b_p$ by the
sum rule. Consequently $b_p$ ignores extra trivial legs and common
translations, is subadditive on products, homogeneous on powers and
monotone under $p$-integral restrictions.

Writing $h_F(Y)=\sum_v\log F_v(Y)$, the power-height obstruction implies
\begin{equation}\label{eq:fourloss}
 \sum_p(c_p(Y)-b_p(Y))\le\eta h_F(Y).
\end{equation}
Otherwise take a violating finite set containing $2$ and all primes
with $F_p(Y)\ne1$. Set $a_\infty=\log F_\infty(Y)$ and
$a_p=(b_p(Y)-\calH(Y)+3\delta)/\eta$ with $\delta>0$ small enough
that the sum is negative. In the short decomposition at $p$ put the
terms with $\calH<m(\calH(Y)-2\delta)$ into $Z_p$ and all remaining
terms into $E_p$. The former sum has value at most
$m(\calH(Y)-\delta)$ and the latter has $\log F_p(E_p)\le ma_p$
for all large $m$. At infinity use $E_\infty=Y^{\otimes m}$. This is
exactly a prohibited decomposition.

\paragraph{Making the infimum additive.}
For any nonzero $U$ we claim there is a functional $P_p\le b_p$
attaining equality on $U$, additive on products, monotone under
$p$-integral restrictions and satisfying the ordinary sum bound
$B_w$. Start with a finite list of nonzero arrays $A$ including $U$.
On nonnegative integer vectors $z$ put
$T(z)=\bigotimes_A A^{\otimes z_A}$ and $f(z)=b_p(T(z))$.
By homogeneity and subadditivity this defines a convex function on the
nonnegative rational cone. It extends continuously to the real cone.
Indeed, using one fixed ambient format $J$ for $r_p$, we have
\[
 \eta\log F_p(A)\le r_p(V\otimes A)-r_p(V)\le c_p(A).
\]
For the lower bound extract a largest $p$-adic entry, noting that
scalar multiplication shifts the infimum by its logarithmic norm
times $\eta$. These uniform coordinate bounds imply Lipschitz
continuity and $r_p(T(z_n))/n\to f(x)$ whenever $z_n/n\to x$, by
first approximating $x$ with a rational vector.

Let $D=A+B$ have format $S$ of width $w$. Denote coordinate vectors
by $[A]$, and put $h(t)=-t\log t-(1-t)\log(1-t)$. Then
\[
 f(x+u[D])\le
 \max_{0\le t\le1}\{f(x+ut[A]+u(1-t)[B])+wu h(t)\}.
\]
Indeed, clear denominators first and expand $D^{\otimes m}$ with
$m=nu$ alongside $T(nx)$. All words with $k$ copies of $A$ are
permutations of one word. Apply the sum of these permutations to
each term of a decomposition of the entire product. This is an
integral restriction after adjoining an equal label of size
$\binom mk$ at the sites of $S$ only. It therefore costs at most
$w\log\binom mk\le wm h(k/m)$. Combining the $m+1$ types costs
$w(J)\log(m+1)$, negligible after division by $n$. Pass to a
convergent subsequence of maximizing proportions and use continuity.

At any interior point of differentiability the gradient $g$ therefore
satisfies $g_D\le B_w(g_A,g_B)$ by maximizing the differentiated
right-hand side (the error is uniform on the compact set of directions).
Likewise $g_{AB}=g_A+g_B$, and restrictions give the corresponding
inequality by keeping the other factors fixed. We have
$\eta\log F_p(A)\le g_A\le b_p(A)$. Such points are dense. Along
each axis the two one-sided derivatives are ordered and bounded.
The sets where their difference is at least $1/k$ are closed in the
interior by the secant formulas and have empty interior by monotonicity
on lines. Nested balls avoid their countable union. Existence of all
partial derivatives implies differentiability here by bounding a small
increment by a convex combination of axial increments and using the
opposite increment for the lower bound. Take these points tending to
$[U]$. Homogeneity gives $g\cdot x=f(x)$, so $g_U\to b_p(U)$.
Exhaust the countable list of rational tensors, taking a diagonal
subsequence of the bounded coordinates. This yields the claimed
$P_p$, with $P_p(0)=-\infty$ and scalar value $\eta\log|\cdot|_p$.

\paragraph{Removing the cost of lines.}
For a fixed finite list $T_i\ne0$ put $T=\bigotimes_i T_i$.
Adjoin any $u$ lines of alphabet sizes $q_j$ and endpoints $a_j,b_j$
to obtain $V$. In \eqref{eq:fourloss} for $V$ the right side may be
replaced by $\eta h_F(T)$. Indeed take $N^u$ copies translated by
$\sum_j n_j(b_j-a_j)$ for $0\le n_j<N$. Contract consecutive lines
in direction $j$ by equality at their common ends, independently
even if sites coincide. Each chain becomes one line of $N$ times
the length and the same alphabet. Thus $c_p$ of the result is
$N^u c_p(V)$ and $b_p$ is at most $N^u b_p(V)$. The total height is
$N^u h_F(T)+\frac12N^{u-1}\sum_j\log q_j$. Divide by $N^u$ and
let $N$ grow.

Enumerate all rational lines with all alphabet sizes. Adjoin $m$ copies
of each of the first $m$ lines to $T$ and select the additive
functionals attaining the infima there. Each gap $c_p-P_p$ is
nonnegative and additive, hence tends to zero on each fixed line.
Take a diagonal limit over primes and tensors, using the bounds on
each coordinate. The resulting functionals are exact on lines and
satisfy
\[
 \sum_{p,i}(c_p(T_i)-P_p(T_i))\le\eta h_F(T).
\]
For a singleton list $Y$ retain just the losses on $S$ and bound
$P_p(Y)$ by $B_w(c_p(A_p),c_p(B_p))$. This proves
\eqref{eq:fourlocal}. For a fixed list also $P_p(T_i)=\calH(T_i)+o(1)$.

\paragraph{Convexity in all positions.}
The proof of \cref{lem:sp-sync} carries over to $P_p$, despite the
restriction to $p$-integral maps. We spell out the points relevant to
this transfer. To move an index between $a,b$ multiply by the line of
its dimension and contract by the Kronecker pairing. Thus a leg of size
$q$ moves at cost at most $|ab|\log q$ in either direction. The
exterior splitting on the $k$th tensor power uses only exterior
multiplication and signed deletion matrices with entries in
$\{0,1,-1\}$. The same holds for the two maps at the endpoints,
by composing those integral matrices. Each intermediate line joining
rational sites has its exact value. Taking the sum of the two split
arrays changes the normalized upper bound by at most $w(J)\log 2/k$,
where $J$ consists of the moving and fixed sites and the two endpoints.
All these estimates remain valid when sites coincide, by tensoring the
specified maps on the affected legs. Choosing the exterior degree uses
only a choice of integer dimension, even for an irrational difference
of endpoint values. Thus both the one-leg bound and the successive
halving of the mixed term of \cref{lem:sp-sync} hold unchanged, proving
joint convexity for rational interpolation. The same proof applies
directly to $\calH$. In particular $P_p$ is translation invariant.
Indeed its value along any rational line of common translations is
convex and bounded above by the ordinary sum bound on individual
entries, independent of the translation.

\paragraph{Copying labels and direct sums.}
Let $D_I(q)$ be a shared $q$-valued label at all sites of $I$.
Monotonicity in $q$ and additivity on products yield
$P_p(D_I(q))=c(I)\log q$ by comparing $q^n$ to neighboring powers
of two. Suppose $X$ already has a common label $h$ at the $r$ sites of
$I$. We adapt the copying argument of \cite{eg} to $p$-integral
restrictions. We claim that copying the label to $z\notin I$ costs at most
$(c(I\cup\{z\})-c(I))\log q$.

Take all labels in $[0,q-1]$. Introduce $v_j$ at each of the original
sites and $g$ at $z$. Impose $g=h+\sum_{j=2}^r v_j-(r-1)v_1$
by extracting degree $r(q-1)$ in the product of local monomials
\[
 t^{q-1-h+(r-1)v_1},\qquad t^{q-1-v_j}\ (j\ge2),\qquad t^g .
\]
This coefficient tensor is obtainable with a shared label of size
$Ld^r$ where $L=2r(q-1)+1$ and $d=\max(1,\lceil\log_p L\rceil)$.
Lift a monic irreducible of degree $d$ over $\F_p$ to $\Z_{(p)}$
and work in its free quotient algebra. Any $L$ representatives with
distinct residues have pairwise unit differences by invertibility of
their multiplication matrices modulo $p$. Interpolate at these points.
Expand the first $r$ evaluations in a basis containing $1$ and take the
constant coordinate of their basis product times the last evaluation
and interpolation weight. This gives $Ld^r$ products of $p$-integral
local coefficients. Contract the label $h$ with its original copy.

Keeping only terms of least total integral local weight never increases
$P_p$. In the $m$th power these terms are a sum of polynomially many
coordinate projections indexed by the local weight totals. Divide the
sum bound by $m$ and let $m$ tend to infinity. First use weights
$-h^2+2(r-1)hv_1,-2hv_j,g^2$, totalling $(g-h)^2$. Next use
$-(r-1)v_1^2,v_j^2,0$, now totalling $\sum_{j\ge2}(v_j-v_1)^2$.
The result is the desired copy times $D_I(q)$. Apply this construction
to $m$ copies with alphabet $q^m$. Then $\log(Ld^r)=m\log q+o(m)$,
which proves the claim.

Taking $X=D_A(q)$ with an initial common subset $I=A\cap B\ne
\varnothing$, copy to each site of $B\setminus A$ in turn, enlarging
$I$ after each step. The costs telescope to give
$c(A\cup B)-c(A)\le c(B)-c(A\cap B)$.
Convexity lets us add a point in the rational convex hull at no cost,
so $c$ depends only on the polygon $K$. We have $c(K)\le w(K)$ by
control by $c_p$. Put $d(K)=\lim_{u\downarrow0}c(uK)/u$ along
rationals. Convexity at zero gives existence and $d(K)\le c(K)$.
It inherits monotonicity and intersecting submodularity. Interpolate
the two placements of the list of all pairs of vertices, first at
their first coordinates, then at their second. Homogeneity gives
$d(K+L)\le d(K)+d(L)$ for Minkowski sums. To use intersecting submodularity let $V$ be the vertex set of
$K$. For $m\ge1$ apply it to
$\bigcup_{j=0}^{m-1}(V+jv)$ and $(V+(m-1)v)\cup(V+mv)$.
Their intersection contains $V+(m-1)v$. Taking convex hulls to
evaluate $d$ and using translation invariance, induction gives
\[
 m|v|\le d(K+[0,mv])\le d(K)+m(d(K+[0,v])-d(K)).
\]
Thus adding a segment adds its length, using the exact line value
for the upper bound. For oriented polygon edges $e_i$ we have
$K+(-K)=\sum_i[0,e_i]$, as both support functions in each direction
equal the length of the projection (sum the positive edge increments).
Hence $2w(K)\le d(K)+d(-K)\le2w(K)$, proving $c(K)=w(K)$.
For a direct sum take powers and keep words of a fixed type, which
are a shared multinomial label times the ordered product. With
proportions tending to the normalized $e^{P_p(T_i)/w}$, the
multinomial logarithm divided by the power tends to their entropy
by integral bounds on $\log(n!)$. This gives the lower bound $B_w$.
The ordinary sum inequality gives the upper bound, and width zero
needs only projection onto a largest summand.

\paragraph{Reduction modulo $p$.}
Fix a bound $p^{D_0}$ on all array sizes and an upper bound $w_0>0$
on the widths, including the two collapsed rectangles with coordinates
$(2x,0)$ and $(0,2y)$. Choose $\eta>w_0D_0+1$ and the functionals
above for the fixed list of tensors. Set $H_p(0)=-\infty$. On a nonzero
array define $H_p$ by applying $P_p$ to a $p$-integral rational lift
vanishing off the support. For comparison we may take any two lifts
of this nonzero array, including lifts that are nonzero off the support.
Both values are nonnegative by extraction of a unit entry. Their difference costs at most
$(-\eta+w_0D_0)\log p\le-\log p$ by the entrywise sum bound. Thus
their values differ by at most $w_0\log(1+p^{-1/w_0})$, or zero at
width zero. This uniform error transfers every stated algebraic rule
by lifting maps and entries. Indeed the image under a lifted map is a
lift of the output, so the estimate applies to it whenever the output is
nonzero. For a zero output the restriction bound holds automatically.
The estimate also matches the fixed rational
tensors, which are their own lifts for all large primes.
The copying bound follows from the semiperimeter difference, at most
the stated detour cost. Joint convexity at the midpoint of the two
collapsed rectangles yields the rank bound since a matrix over the
residue field is equivalent under restrictions to an identity of its
rank. This completes the first input.

\section{Congruence transport on truncated Witt vectors}\label{sec:witt}

\begin{theorem}[Transport with one auxiliary center]\label{thm:transport}
For the parameters of \cref{thm:obstacle}, let $T\ge 2^{X^2}+1$ and
$1\le f\le Q$. Take the primes and centers of
\cref{def:obstacle}. For arbitrary integers $1\le d\le r$ and arbitrary
$S_1,D_i\in\Z^{r\times d}$ put $Z_*=S_1$ and $Z_i=D_i$ for auxiliary
labels. Then the mask counts and assertions (a)--(c) of the transport
statement in \cref{sec:four} hold. They require no second matrix $S_2$. A certificate prime here only needs a polynomial matrix
satisfying the degree and jet requirements for $GS_1$ and $GD_i$.
The rational matrices are fixed before this prime is chosen.
\end{theorem}

We use the polarization and transport constructions of
\cite[Sections~5--8]{abc} and the congruence correction of
\cite[Section~4]{vojta}. We encode the centers by signs so that
the jet identities can tolerate any $\lfloor\beta n\rfloor$ corrupted
channels. We then transport lists of masks by rational interpolation.
A first expansion is shared by every label. The much smaller errors
of the later maps may depend on the label, as needed in
\eqref{eq:fourtransport}. Throughout let $q=\lfloor T/(\gamma n)\rfloor$,
so $T/(2\gamma n)\le q\le T/(\gamma n)$ and $q\ge2$.

\subsection{Witt operations and the spaces of jets}

\begin{lemma}[Witt calculus]\label{lem:wittcalc}
The ghost recursion gives integral polynomials and a commutative ring
with truncation homomorphisms. Write $E_i(x)$ for the vector supported
at $i$ with entry $x$, taking it to be zero when $i\ge s$, and
$[x]=E_0(x)$. Over a commutative $\F_p$-algebra,
\[
 X=\sum_i E_i(X_i),\qquad
 E_i(x)E_k(y)=E_{i+k}(x^{p^k}y^{p^i}),\qquad
 pX=(0,X_0^p,\ldots,X_{s-2}^p).
\]
In particular $\Z/p^s\Z\simeq W_s(\F_p)$ via the unit, and the ideal
with zero base coordinate has $s$th power zero. Prepending zeros is
additive. For $s\ge2$, split off the first $s-2$ terms in the displayed
sum for $X$. Adding an increment supported on the final two coordinates
leaves the earlier ones unchanged and acts on the last two by the
length-two Witt addition law.

Give a scalar variable at coordinate $j$ energy $jp^j$, extending
additively on monomials and by maximum on polynomials. The $j$th
coordinate of addition and negation is homogeneous of weight $p^j$,
and that of multiplication is homogeneous of that weight separately
in each input. All three have energy at most $jp^j$. Simultaneous
substitution of Witt ring polynomials of ordinary degree at most
$u\ge1$ multiplies the weight bound by at most $u$, never increases
the energy bound and preserves equality of jets through any given
weight.
\end{lemma}
\begin{proof}
In the integer polynomial ring let $\phi$ raise the indeterminates to
their $p$th powers, fixing integers. A sequence $g_j$ with
$g_j\equiv\phi(g_{j-1})\pmod{p^j}$ has a unique integral solution
$g_j=w_j(A)$. Indeed $x\equiv y\pmod p$ implies
$x^{p^m}\equiv y^{p^m}\pmod{p^{m+1}}$ by the binomial theorem.
Use this with $\phi(A_i)\equiv A_i^p\pmod p$ to see that after the
lower terms have been subtracted the numerator is divisible by $p^j$.
The congruence is stable under addition, negation and multiplication.
Injectivity of ghosts over this polynomial ring gives the ring laws
as universal identities. Truncation is triangular, and shifting by $r$
zeros multiplies the shifted ghosts by $p^r$. Comparing ghosts proves
the expansion in $E_i$ and, for $i\le k$, the product formula in the
form $p^i E_k(x^{p^{k-i}}y)$ before reduction. The ghosts of $pX$
and the displayed shifted vector differ by $p^{j+1}X_j$ at $j$.
The same binomial congruence shows inductively that their coordinates
agree modulo $p$. This proves the identities and gives additive order
$p^s$ for $1$. The product rule implies $J_iJ_k\subseteq J_{i+k}$
where $J_i$ consists of vectors vanishing below $i$ and $J_i=0$ for
$i\ge s$.

Homogeneity follows recursively from the ghosts. Addition and negation
are triangular, hence their $j$th coordinate has energy at most $jp^j$.
These bounds are stable under sums. The single-coordinate products
above have energy $(i+k)p^{i+k}$ at $i+k$ and so the same bound holds
for multiplication. Applying the bounds recursively to ring monomials
and sums proves the substitution estimates. Finally each summand of
$U(z+\Xi)-U(z)$ in the ring expansion contains an increment. Separate
homogeneity for multiplication and joint homogeneity for addition
force every term in coordinate $j$ to have increment weight at least
$p^j$. Substitute this difference into the original jet to conclude.
\end{proof}

Let $\calU$ be the unit upper triangular group of size $s+1$ over
$W_s$. On superdiagonal $w$ let $\Usub$ require entries in $J_w$,
and let $\calL$ allow only coordinates $j<w$. The filtration of
the ideals makes $\Usub$ a subgroup, by the path expansion for
multiplication and inversion. Every $g$ has a unique factorization
$N(g)h$ with $N(g)\in\calL$, $h\in\Usub$. Proceed in order of
superdiagonal. Subtract all previously known cross terms from the
entry of $g$, then split the remaining Witt vector at $w$. The two
disjoint coordinate strings add by concatenation. Consequently
$T_g(L)=N(gL)$ is a left action.

Use \emph{large weight} $wp^j$ and \emph{small weight} $p^j$ on
superdiagonal $w$, coordinate $j$. Both multiplication and the
normal-form calculation are homogeneous in large weight by the path
length rule. Each output monomial at $w,j$ has small weight at least
$p^j$, since it uses only superdiagonals of order at most $w$.
For a fixed $g$ the action sends each coordinate to itself plus terms
of strictly smaller large weight. Conjugation of a full increment
$Y$ by a fixed mask preserves the small-weight lower bound, since
$g(Y-I)g^{-1}$ has entries linear in increment entries over the
Witt ring.

Let $V$ be the dual of the formal polynomials on $\calL$ of large
weight at most $L_0 qP$. Define $\calB_g(u)\subseteq V$ as the span
of
\[
 f\longmapsto [\Delta^I]f(T_g(\Delta)),
 \qquad |I|_{\rm small}\le u qP\quad(0<u<1).
\]
Using a full group increment gives the same space by substituting
$N(Y)$ and, conversely, setting the extra coordinates to zero.
Conjugating the increment by $h\in\Usub$ now proves
$\calB_{gh}(u)=\calB_g(u)$. The dual action of left translation by
$g'$ takes these spaces to $\calB_{g'g}(u)$ simultaneously.
Let $b(u)$ be the number of small-weight monomials through $u qP$.
They belong to the polynomial space since $s<L_0$. On them the
displayed coefficient matrix is triangular with diagonal ones when
ordered by large weight. Thus $\dim\calB_g(u)=b(u)$ and, for $b=b(a)$,
evaluation on these $b$ monomials defines a quotient
$\pi:V\to\F_p^b$ whose restriction to $\calB_g(a)$ has an inverse
section $F_g$.

There are $\sum_{w=1}^s(s+1-w)w=W$ variables. For their small weights
$c_i\le P$, the number of monomials through weight $x$ lies between
$x^W/(W!\prod c_i)$ and $(x+\sum c_i)^W/(W!\prod c_i)$ by unit cubes
around the nonnegative lattice points. Thus $\dim V\le (L_0qP+1)^W$.
For the relative bounds this gives
\[
 \frac{\dim V}{b}\le\left(\frac{L_0+W/q}{a}\right)^W\le\Cdim,
 \qquad
 \frac{b(a+u)}b\le\left(1+\frac{u+W/q}{a}\right)^W
 \quad(0\le u\le1/4).
\]

\subsection{A sign code and extension to independent increments}

Choose distinct $z_1',\dots,z_f'\in\F_Q$ and a nontrivial additive
character $\chi:\F_Q\to\{\pm1\}$. Form an $n\times f$ sign matrix
$A$ with entry $\chi(u z_j'+v(z_j')^3)$ in row $(u,v)\in\F_Q^2$
and column $j$. Products of two or four distinct columns average
to zero. For four distinct elements summing to zero the sum of
their cubes is the product of the three pairwise differences among
the first three. Thus, writing $a_i$ for rows, for all real $v$
\begin{equation}\label{eq:fourmom}
 \sum_i(a_i v)^2=n\|v\|_2^2,\qquad
 \sum_i(a_i v)^4\le3n\|v\|_2^4 .
\end{equation}

\begin{lemma}\label{lem:fourfree}
Delete at most $cn$ rows and denote the retained set by $I$.
Over all sufficiently large prime fields, $A_I$ has full column
rank. In $S=k[x_i:i\in I]/(x_i^q:i\in I)$ put
$E_j=\sum_{i\in I}a_{ij}x_i$. There are homogeneous $b_l$ including
$1$ such that $E^\alpha b_l$ of degree $d$ form a basis of $S_d$
simultaneously for $d\le\lfloor cnq\rfloor$.
\end{lemma}
\begin{proof}
Work first over $\R$. Write $\eta_0=\sqrt{3c}$. For nonnegative
weights with $\sum u_i^2\le cn$, Cauchy--Schwarz and
\eqref{eq:fourmom} give $\sum u_i(a_iv)^2\le\eta_0 n\|v\|_2^2$.
Apply this to deleted rows and then to the weights $m_i/q$ for
a surviving monomial $x^m$ of degree at most $cnq$. The first
application proves full rank, and the two together give
\[
 B(m)=\sum_{i\in I}(q-1-2m_i)a_i^{\mathsf T}a_i
 \ \ge\ n(q-1)(1-5\eta_0) I_f >0 .
\]
Make monomials orthogonal with squared norms
$\prod_i m_i!(q-1)!/(q-1-m_i)!$. Then the adjoint of multiplication
by $x_i$ lowers the exponent by one with coefficient $m_i(q-m_i)$.
Hence $[E_l^*,E_j]$ acts diagonally by $B(m)_{lj}$.
On $S_{d-h}\otimes\bigwedge^h\R^f$ use the Koszul differential
$\partial=\sum_j E_j\iota_j$, with $\iota_j$ signed deletion.
The exterior identities give
\[
 \partial\partial^*+\partial^*\partial=
 \sum_j E_jE_j^*+\sum_{l,j}[E_l^*,E_j]\iota_l^*\iota_j .
\]
The second term is at least $hn(q-1)(1-5\eta_0)I$ since
$\sum_j\|\iota_j v\|^2=h\|v\|^2$. A cycle perpendicular to boundaries
is therefore zero in positive exterior degree. Euler characteristics
give the Hilbert series of $S/(E_1,\dots,E_f)$ as that of $S$ times
$(1-z)^f$ through degree $\lfloor cnq\rfloor$. Lift monomial bases
of the quotient. Induction on degree gives spanning by their products
with $E^\alpha$, and the series identity gives independence. All
basis determinants and a full-rank minor are nonzero integers. The
finite set of choices of $I$ allows one common prime threshold.
\end{proof}

\begin{lemma}[Equivariant extension]\label{lem:fourpolar}
For sufficiently large $p$ there is a graded linear map $\calT$
from scalar polynomials of weight at most $D_f=\lfloor cnqP\rfloor$
on $f$ Witt vectors to polynomials on $n$ Witt vectors of weight at
most $sqP$ in each vector. It preserves $1$ and satisfies
\[
 (\calT h)(X+AZ)=\calT(h(\,\cdot+Z))(X)
\]
coefficientwise in $Z$. In particular jets agreeing at $z$ still agree
at $Az$ in all independent increment directions.
\end{lemma}
\begin{proof}
Over $k=\F_p$ let $U_m$ be the direct sum of duals of homogeneous
pieces of the scalar polynomial ring on $m$ vectors. Give it product
$\langle uv,h\rangle=\langle u\otimes v,h(X+Y)\rangle$.
This is a commutative graded algebra with unit evaluation at zero.
Write $R'=U_f$ and
$B'=\bigotimes_{i=1}^n \big(U_1/(U_1)_{>sqP}\big)$.
The transpose of pullback by $A$, followed by
truncation, gives an algebra homomorphism $\phi:R'\to B'$.

We prove that $B'$ is free through degree $D_f$ over $R'$, meaning
there are homogeneous elements $b_l$ such that
$\bigoplus_l R'_{d-\deg b_l}\to B'_d$ by multiplication is an
isomorphism for $d\le D_f$. Normalize the degree-zero element to $1$.
Projection onto its coefficient, zero above $D_f$, is then an
$R'$-linear map to $R'/R'_{>D_f}$. Its transpose is $\calT$.
Indeed pairing the proposed identity with coefficient functionals in
$X,Z$ gives precisely this module identity. Grading preserves the jet
order after translating by $Z=z$.

We use two specializations. In either one the structure matrices in
each degree are polynomial in a parameter, and all nonzero fibers
over $\bar k$ are isomorphic. A basis in the zero fiber works in
some nonzero fiber by nonvanishing of finitely many determinants.
To descend to $k$, lift homogeneous bases of $B'/R'_{>0}B'$.
These generate in the required range by degree induction. Their
numbers are unchanged by field extension, so the matrices are square
and surjective. This argument does not require $p$ to exceed the
degrees of the determinants.

First rescale coordinate $j$ by $t^{jp^j}$ on both sides. In Witt
addition, negation and the sign map all nonlinear lower-coordinate
terms have energy at most $(j-1)p^j$, so acquire strictly positive
powers of $t$ after rescaling. At zero the slots add independently,
with the same linear map $A$ in every slot. In an additive slot $j$
the coefficient functionals $u_m$ multiply by the binomial formula
$u_r u_s=\binom{r+s}r u_{r+s}$. Consequently this algebra is
$k[e_h:h\ge0]/(e_h^p)$ for $e_h=u_{p^h}$ of weight $p^{j+h}$.
Indeed the base-$p$ digits of $m$ in $\prod_h e_h^{m_h}$ contribute
the invertible coefficient $\prod_h m_h!$ on $u_m$, by expanding
$(1+z)^m=\prod_h(1+z^{p^h})^{m_h}$.

Write $y_{\ell jh},x_{ijh}$ for source and channel generators.
The linear part of the image of $y_{\ell jh}$ is
$\sum_i a_{i\ell}x_{ijh}$ by testing on $p^h$th powers, which kill
all products of positive-degree distributions. For the second
specialization scale source generators by $t^{-1}$ before the map
and target generators by $t$ afterwards. The truncations are monomial
ideals, so this retains exactly that linear part at zero.

Take $p>\max(sq,cnq)$. Only digits of weight at most $P$ matter,
as the next weight $pP$ exceeds both cutoffs. In each channel further
quotient by the $q$th powers of its top digits (weight $P$).
The resulting ring $C_i$ has no other truncation besides $p$th powers
of lower digits and these top powers. Indeed each slot then contributes
at most $(q-1)P+(P-p^j)<qP$. Filter the kernel of this quotient by
degree, starting at $qP$. On its successive homogeneous quotients
all positive-degree channel multiplications vanish. Refining these
filtrations one factor at a time gives subquotients that are sums
of $\bigotimes_{i\in I} C_i$ shifted by at least $(n-|I|)qP$.
Subquotients meeting degree $D_f$ or below therefore omit at most
$cn$ channels.

For each lower digit, complete the linear forms from $A_I$ to a
basis. Invertible linear changes preserve the ideal of $p$th powers
and give freeness. At each top digit the required ordinary degree is
at most $\lfloor cnq\rfloor<p$, so \cref{lem:fourfree} gives freeness
through that range. Tensor these bases over digits, grouping by total
weight. In a graded short exact sequence, lifting the basis of the
quotient and adjoining the basis of the submodule preserves freeness
through the same degree, by projecting a relation and then subtracting
a lift. This proves the claim up the filtration and then through both
specializations.
\end{proof}

\paragraph{The decoder.}
Put $y_{ij}=(Az_i)_j$, $\tau(y)=I+yE_{1,s+1}$,
$\tau_{ij}=\tau(y_{ij})$. Since $\log f\le\log X<\min(T/K,e^{-390X}T)$,
\[
 |y_{*j}|\le e^{3T/K},\quad |y_{ij}|\le\exp(e^{-389X}T)\ (i\ne *),
 \qquad y_{\ell j}\equiv y_{*j}\pmod{\ell^s}.
\]
Use $F^-_\alpha=F_\alpha$ and $F^+_{ij,\delta}=F_{\tau_{ij}\delta}$;
integer masks are mapped to Witt matrices by the unit.
The map in \cref{lem:fourpolar} applies to $G$ since $cnq\ge2CT$.
Let $Z(L)=L_{1,s+1}$ and, for an output mask tuple $v$, evaluate
$\calT G$ entrywise at the $n$ arguments
$Z(T_{v_j^{-1}}(L_j))$. Call the resulting matrix $G_v$.
Upon setting $L_j=T_{\tau_{ij}v_j}(\Delta_j)$ these arguments are
$y_{ij}+Z(\Delta_j)$ by centrality and uniqueness of the normal form.
Thus $G_v Z_i-\ind_{i=*}I_d$ in these increments has no terms
of total small weight at most $\rho TP$.

For each tuple of monomials $M_j$ in the quotient defining $\pi$,
define the corresponding output of $\calD_v(u\otimes x)$ to be
$\langle u,(\prod_j M_j)G_v\rangle x$. The product has large weight
at most $(s^2+sa)qP\le L_0qP$ per channel. On good channels the
coefficient functionals through small weight $aqP$ suffice.
On arbitrary channels the full dual is spanned by coefficients
through large weight $L_0qP$ after translation, since translation
is invertible. Thus the total small weight needed is at most
$(a+\beta L_0)nqP\le\rho TP/2$. Multiplication by the test monomials
cannot decrease the order of vanishing. This proves (c) simultaneously
for all labels using a single decoder for each $v$.

\subsection{From jets to rational translation matrices}

For equally long ordered lists $x,y$ of masks and $M\in\GL_d(\Q)$,
where $d$ temporarily denotes list length, put $F_x=\diag(F_{x_j})$
and
\[
 \Delta_{y,x}(M)=(M\otimes I_V)F_x-F_y(M\otimes I_b),\qquad
 \epsilon_{y,x}(M)=\frac{\rank\Delta_{y,x}(M)}{db}.
\]
The lists and matrices are rational data fixed before $p$. Errors
refer to reductions at sufficiently large primes. For composable
transports
\begin{equation}\label{eq:fourcompose}
 \Delta_{z,x}(AM)=(A\otimes I_V)\Delta_{y,x}(M)
                     +\Delta_{z,y}(A)(M\otimes I_b).
\end{equation}
Thus errors are subadditive and unchanged on reversal with the inverse.
Moreover
\[
 1-\epsilon_{y,x}(M)=
 \frac{\dim((M\otimes I_V)\im F_x\cap\im F_y)}{db},
\]
as applying $I_d\otimes\pi$ recovers the coefficients of the two
sections. Hence simultaneous left translation of both lists preserves
the error, even though it need not preserve $\pi$. Direct sums average
errors by length. A permutation matching identical entries except
on a fraction $\delta$ costs at most $\delta$. The smallest such
fraction equals total variation distance of the empirical
distributions, by matching as many copies of each mask as possible.
Use $h_{\rm row}$ for joint height computed with maximum absolute
row sum at infinity and maximum entry elsewhere. Both local norms
are submultiplicative, and on block diagonals take the maximum.
Consequently joint row heights add as upper bounds through a product
and repetitions or permutations have no extra cost.

\paragraph{Lowering the degree on an elementary line.}
Fix $e(z)=I+zE_{i,i+1}$ and a mask $g$. Put
$B_x(u)=\calB_{g e([x])}(u)$, $x\in\F_p$. Any Witt representative
with base coordinate $x$ gives the same space, since the difference
on the right lies in $\Usub$. Given $v_0\in B_t(a)$ choose a linear
combination of the coefficient functionals realizing $v_0$. Replace
$t$ by a variable $T'$ in that combination. This gives $v(T')\in V[T']$
of degree $\le L_0qP$, since $T'$ has large weight one. We have
\[
 [u^d]v(x+u)\in B_x\big(a+d/(qP)\big)
 \quad\text{if }a+d/(qP)<1.
\]
Indeed $h_u=e([x+u]-[x]-[u])\in\Usub$. In
$N(g e([x+u])\Delta)$ the full increment after $g e([x])$ can be
taken to be $e([u])h_u\Delta h_u^{-1}$ by discarding a right factor
$h_u$. The small-weight lower bound for conjugation holds counting
only $\Delta$ before including $u$. Giving $u$ weight one then shows
that extracting $u^d\Delta^I$ uses only coefficients through
$d+|I|_{\rm small}$.

Now form the decomposition into residue classes of exponents
\[
 (T'-t)^{P-1}v(T')=\sum_{r=0}^{P-1}(T')^r G_r((T')^P),
 \qquad w(T')=G_{P-1}(T').
\]
As $(x+u)^P=x+u^P$ for $x\in\F_p$, the coefficient of $u^{hP+P-1}$ on the left
after substitution is precisely $[u^h]w(x+u)$. In particular
$\deg w\le L_0q$, $w(t)=v_0$ and
\begin{equation}\label{eq:fourcartier}
 [u^h]w(x+u)\in B_x(a+(h+1)/q)\qquad ((h+1)/q\le1/4).
\end{equation}
This is the degree reduction that permits the rational interpolation
matrix to be chosen independently of $p$.

\paragraph{Hermite blocks.}
For
$T^{-2/3}\le\sigma\le 2e^{-L_-/32}+e^{-X}$ put
\[
 \nu=\lfloor\sigma q\rfloor,\qquad m=\lceil L_0q/(\sigma\nu)\rceil,
 \qquad N=m\nu,\qquad C_a=2+8W/a .
\]
Here $W/q\le 2X/T\le\sigma$ and
$\sigma\le3e^{-B/(64W)}\le1/(2R^2)\le\min(1/4,a/(2W))$.
It follows that $\nu\ge\sigma q/2$, $m\le3L_0/\sigma^2$,
$N\le3L_0 q/\sigma\le T^3$, and every auxiliary prime exceeds $m$
since $\log\ell\ge e^{-400X}T>\sqrt T>3\log T$.
Take the nodes $0,\ldots,m-1$ in order, each repeated $\nu$ times.
Write $\Phi f=([U^h]f(j+U))_{j,h}$ where $0\le j<m$ and
$0\le h<\nu$, on polynomials of degree $<N$. Define
$R_t\Phi f=\Phi(f(\,\cdot+t))$ for integer $t$.
This matrix transports the list $g e(j)$ to $g e(t+j)$ with
\begin{equation}\label{eq:fourhermite}
 \epsilon(R_t)\le C_a\sigma,\qquad
 h_{\rm row}(\{R_t:|t|\le S\})\le10N\log(2+m+S).
\end{equation}
The inverse is $R_{-t}$.

To prove the arithmetic bound, set
\[
 Q_k(X)=\prod_{j\ne k}\left(\frac{X-j}{k-j}\right)^\nu,\quad
 E_{k,h}(X)=Q_k(X)\sum_{r<\nu-h}
          \big([U^r]Q_k(k+U)^{-1}\big)(X-k)^{r+h},
\]
where the product ranges over the other nodes. These are the dual
interpolation polynomials, since their expansions modulo $U^\nu$
at the nodes are zero except for $U^h$ at $k$. A common denominator
is $(m!)^{2\nu}$, by expanding the inverse in geometric series.
The sum of absolute values of the inverse coefficients through degree
$\nu-1$ is at most $\binom{N-1}{\nu-1}\le2^{N-1}$ by counting
compositions. Use the sum of absolute values of \emph{all}
coefficients in $U,Z$ as the coefficient norm. Thus the norm of
$E_{k,h}(j+t+U+Z)$ is at most $(2(2+m+S))^{N-1}$. Multiplying by $N$ for the row bound
and accounting for the common denominator proves the height estimate.
These formulas work over all local rings at primes exceeding $m$.

For the rank estimate set $b'=b(a+\sigma)$,
$r'=\lceil L_0q/\nu\rceil$. If $r'\ge m$ the bound below is trivial.
Use interpolation on the first $m-r'$ nodes, multiplying each dual
polynomial indexed by node $k$ and order $h$ by each of the $b$
vector polynomials in \eqref{eq:fourcartier} chosen to take a basis
of $B_k(a)$ at $k$. Their degrees are $<N$. They are independent by
testing the first nonzero order at each node, and all samples through
order $\nu-1$ at any $x$ lie in $B_x(a+\sigma)$. Requiring the samples
on both node lists to lie in the smaller $B_x(a)$ therefore costs
codimension at most $2N(b'-b)$. On this subspace, projecting the
initial samples by $\pi$ is injective and intertwines translation
because both lists now lie in the prescribed section images. Thus
\[
 \epsilon(R_t)\le r'/m+2(b'-b)/b\le 2\sigma+8W\sigma/a,
\]
using $b'/b\le\exp(2W\sigma/a)\le1+4W\sigma/a$.

\paragraph{A correction preserving congruence.}
If $\sigma\ge e^{-X}$ and $t_0\equiv t\pmod\ell$, let $c_u$ be
the least nonnegative residue of $(t_0-t)^u$ modulo $\ell^{\bsim}$,
with $c_0=1$ locally. Replace the block by
\[
 \widetilde R_t=\sum_{u<\bsim}c_u[Z^u]R_{t+Z}.
\]
In the monomial basis translation is triangular with diagonal one,
so this correction has determinant one. It is integral at every
auxiliary prime and congruent to $R_{t_0}$ modulo $\ell^{\bsim}$.
For $h+u<\nu$, the coefficient of $Z^u$ in row $(j,h)$ is
$\binom{h+u}h$ times row $(j,h+u)$ of $R_t$. The section difference
depends on nodes alone, so only the final $\bsim$ orders at each
node can increase error rank. The increment is at most
$\bsim\dim V/(\nu b)\le4n\Cdim e^{-9X}\le e^{-8X}$.
For all blocks with common $m,\nu$ and $|t|\le S$, even with
different $\ell,t_0$, all coefficients have the same available
denominator $(m!)^{2\nu}$. Since the norm sums over $Z$ as well as $U$,
weighting the $Z$-coefficients by $c_u$ costs at most one factor
$\max_u |c_u|\le\ell^{\bsim}$ per row. The joint row height is thus at most
\[
 30N\log(2+m+S)+\bsim e^{-399X}T .
\]
In particular if $S=\exp(e^{-370X}T)$ then $m\le3R e^{2X}$,
$N\le3Rqe^X$ and this bound is at most $R^5q e^{-369X}T$, since
$T/q\le2X$. The large integer $t_0$ has disappeared from the bound.

\subsection{Expanding a uniform list of masks}

Write $\mu_L$ for the uniform law on $\calX_L$. Direct counting gives
$\log|\calX_L|\le WL+s^2\log3$, proving the claimed bounds on
$m_\pm$. A mask with entries bounded by $\xi e^{wL}$ on step $w$
moves $\mu_L$ by at most $2s^3\xi$ in total variation under left or
right multiplication. Indeed the increment of a step $w$ coordinate
is independent of that coordinate and at most $w\xi e^{wL}$ in
absolute value. Condition on all other coordinates and sum the
boundary probabilities.

Every element of $\calX_L$ is a product of at most $U_s$ elementary
first-superdiagonal factors $e(t)$ with $|t|\le\lceil e^L\rceil$.
For this, write arbitrary transvections $T_{ij}(z)=I+zE_{ij}$ in
decreasing row order, so that all cross terms vanish. For $w=j-i$
expand $z$ in base $\lceil e^L\rceil$ with $w$ digits, allowing the
last digit to equal the base. Each term is a product of $w$ bounded
integers after padding by ones. If the base is one use the single
product directly. The commutator
$[T_{ij}(x),T_{jk}(y)]=T_{ik}(xy)$, in the convention $aba^{-1}b^{-1}$,
gives length at most $3\cdot2^{w-1}-2$ per product. Summation gives
the stated $U_s$. Every prefix and its inverse have step $w$ entries
bounded by $(2U_s)^w e^{wL}$ by expanding paths. If instead a mask
is congruent to $I$ modulo $\ell^s$, take $w-1$ factors $\ell$ and
one $z/\ell^{w-1}$ for each entry. All translations are then divisible
by $\ell$ and bounded by the larger of $\ell$ and the mask norm.

\begin{lemma}[Expansion]\label{lem:fourexpand}
Choose $L_*\in\{L_-,L_+\}$ and grid points $L_{\rm start}\le
L_{\rm end}\le20T$ on $L_* r_0^j$, $j\ge0$. There is a transport
from $\mu_{L_{\rm start}}$ to $\mu_{L_{\rm end}}$ on equally long
lists, in alternating layers of permutations and ordinary Hermite
blocks. Its length $D'$ and row height in either direction satisfy
\[
 \log D'\le R^5(L_{\rm end}+\log^2 T),\qquad
 h_{\rm row}\le C_s e^{L_*/32}q L_{\rm end},\qquad
 C_s=\frac{90L_0 U_s}{\sqrt{r_0}-1}\le R.
\]
The sum of permutation mismatch fractions and block-layer error
bounds $C_a\sigma$ is at most $e^{-L_*/(64s)}$. Each grid step uses
at most $U_s$ block layers. If there are at most $500X/\log r_0$
steps all block parameters may be required to satisfy $\sigma\ge e^{-X}$.
\end{lemma}
\begin{proof}
For a step $L\to r_0L$ put
\[
 \sigma_L=e^{-L/32}+e^{-L_*/32}\sqrt{L/L_{\rm end}}+\eta',
\]
where $\eta'=0$ or, under the step limit, $\eta'=e^{-X}$.
These lie in the permitted interval since $L_*\le L_+<X$ and
$e^{-L_*/32}/\sqrt{20T}\ge T^{-2/3}$.
Index the step by $(g,u,j,h)$ with $g,u$ running over the small
and large boxes and $(j,h)$ the Hermite nodes and orders for
$\sigma_L$. The endpoints are $g,u$. Choose a word for each $u$
and pad it to length $U_s$. At a step of that word with prefix
$F$ and next letter $e(t)$ use
\[
 gF\ \longrightarrow\ gF e(j)\
       \xrightarrow{R_t}\ gF e(t+j)\
       \longrightarrow\ gF e(t).
\]
At both outer arrows match by permutation over $g$ with $u,j,h$
fixed. The change in $g$ is right multiplication by $F e(j)F^{-1}$.
The step $w$ entry of this conjugate off the diagonal is $j$ times
two entries of $F,F^{-1}$ whose steps sum to $w-1$. Dividing by
$e^{wL}$ and using $m\le3L_0 e^{L/16}$ bounds it by
$\xi_L=3L_0(2U_s)^s e^{-13L/16}$. Finally match $gu$ to $u$ over
the large box, giving total error per grid step at most
\[
 U_s(C_a\sigma_L+4s^3\xi_L)+2s^3e^{-L/(8s)} .
\]
Reversal uses $R_{-t}$ with base $gF e(t)$. Repeat each entire list
to the product of the step lengths and match common distributions
exactly. With no steps simply enumerate the starting box once.
There are at most $2R\log T$ steps by $1/\log r_0\le8s+1$.
The product length bound follows by summing the box counts and
$\log N\le3\log T$, using $\sum L\le8sL_{\rm end}$.

For each exponent $u=1/32,13/16,1/(8s)$ one has
$\sum e^{-uL}\le2e^{-uL_*}$ since $L_*\ge R^{998}$.
Also $\sum\sqrt{L/L_{\rm end}}\le1/(\sqrt{r_0}-1)\le24s$,
and the accumulated optional term is at most $500RXe^{-X}$.
Thus $\sum\sigma_L\le503R e^{-L_*/32}$ and the total error is
bounded by $R^{10}e^{-L_*/(32s)}\le e^{-L_*/(64s)}$.
Each block layer has joint row height at most $90L_0 q L/\sigma_L$
by \eqref{eq:fourhermite}, since $|t|\le\lceil e^{r_0L}\rceil$.
Use the square-root term in $\sigma_L$ and the same geometric sum
to obtain the height claim.
\end{proof}

\subsection{Matching the central translations at all auxiliary primes}

Fix a channel $j$ and temporarily suppress it on $\tau_i,y_i$.
On the grid starting at $L_+$ take $L_{\rm sk},L_b,L_e$ to be
the first points at or above
\[
 e^{-388X}T,\qquad e^{-300X}T,\qquad 10T/K,
\]
respectively. Each is less than twice its threshold. Since $K<n<X$
and $\log T>X^2/2$, these satisfy
$L_+\le L_{\rm sk}\le L_b/2<L_b<L_e\le20T/K$.
Let $N_b$ be the Hermite block length at $\sigma=e^{-X}$.
We seek a common list $x$ with law that of $hg$, for independent
$h\sim\mu_{L_b}$, $g\sim\mu_{L_{\rm sk}}$, and matrices $M_i$ from
$x$ to $\tau_i x$ congruent to $M_*$ modulo $\ell^{\bsim}$ for
$i=\ell$. Two issues are that the target translation can be enormous,
and that separately reducing the interpolation blocks at $\ell$ may
destroy the equality of matched entries between layers.

\paragraph{Repairing one match.}
Suppose $u\equiv v\pmod{\ell^s}$ are masks with
$\log\max(\|u\|,\|v\|)\le A_0=e^{-380X}T$.
On lists $hu$ and $hv$ indexed by $h\in\calX_{L_b}$ and an extra
index in $[N_b]$, we construct a transport congruent to the identity
modulo $\ell^{\bsim}$. Factor $u^{-1}v$ by the divisible word
construction. For each intermediate mask $g$ starting from $u$ and
each next letter $e(t)$, the translations and conjugates obey
\[
 \log\max(1,|t|,\|g e(j')g^{-1}\|)\le e^{-370X}T\le L_b/2
 \qquad(0\le j'<m).
\]
Indeed with $D(g)=\log\|g\|$ we have
$D(gg')\le D(g)+D(g')+\log(s+1)$ and
$D(g^{-1})\le sD(g)+(s+1)\log(s+1)$ by the finite geometric
series. Thus $D(u^{-1}v)\le4RA_0$, $D(g)\le6R^2A_0$,
$D(g^{-1})\le12R^3 A_0$, and $\log m\le3X<A_0$.
The bound follows from $R^{20}A_0\le e^{-370X}T$.

Write the extra index as a node $j'$ and an order. Match $hg$ to
$hg e(j')$ by the permutation extending
$h\mapsto h g e(j')g^{-1}$ wherever this stays in the box, taking
the latter as input index for output $h$. This loses at most
$2s^3 e^{-L_b/2}$. Interpolate to $hg e(t+j')$ by a corrected block
with $t_0=0$ since $\ell\mid t$. Remove the offset by precisely the
inverse permutation, with the same mismatch bound because the two
letters in this direction commute. The resulting conjugated matrix
is congruent to the identity even on mismatched indices. Hence the
whole repair costs at most
\[
 U_s\delta_{\rm rep},\qquad
 \delta_{\rm rep}=C_a e^{-X}+e^{-8X}+4s^3e^{-L_b/2}\le R^4e^{-X}.
\]
For any finite family of repairs pad by identity layers. Their joint
row height is at most $U_s R^5 q e^{-369X}T$ by the corrected block
bound at each layer.

\paragraph{The common intermediate list.}
Use \cref{lem:fourexpand} with $L_*=L_+$ from $L_{\rm sk}$ to $L_e$.
There are at most $500X/\log r_0$ steps, so choose $\sigma_L\ge e^{-X}$.
Denote its endpoint lists by $g_a,w_a$. Match $w_a$ to $\tau_*w_a$
by a permutation. Only the top-right coordinate changes, so the
mismatch fraction is at most $e^{3T/K-sL_e}\le e^{-(10s-3)T/K}$.
Then follow the inverse expansion left translated by $\tau_*$ to
$\tau_*g_a$. Combine consecutive permutations, adding at most their
mismatch fractions by a union bound on paths. There are at most
$1000R^2X$ interpolation layers and one more permutation layer,
including permutations at both ends. The sum of permutation losses
and bounds $C_a\sigma_L$ is at most
\[
 E_0=2e^{-(\kappa+1)B}+e^{-(10s-3)T/K},
\]
because $L_+/(64s)=\lambda M_0 B$. Give every index $a$ independent
extra indices $h\in\calX_{L_b}$ and $c'\in[N_b]$, translating each
copy on the left by $h$. This defines $M_*$ from $x_{a,h,c'}=hg_a$
to $\tau_* x_{a,h,c'}$ by centrality. The list $x$ is independent of
the translations, and its length $D_m$ satisfies
\[
 \log D_m\le R^7(L_e+L_b+\log^2T),\qquad
 h_{\rm row}(M_*)\le2C_s e^{L_+/32}qL_e .
\]
These follow by adding $\log|\calX_{L_b}|+\log N_b$ to the expansion
length bound and charging the two directions for height.

For label $i=\ell$, before adjoining $h$, keep $g_a$ and replace
the final list by $\tau_i g_a$. In each interpolation block reduce
its base mask and its signed translation $t_0$ independently modulo
$\ell^s$ to least nonnegative representatives off the diagonal and
a translation $t'$. This includes reverse blocks written as forward
blocks with negative translation. Retain the node and order indices.
The new lists agree entrywise with the old ones modulo $\ell^s$.
After adjoining $h$ use the corrected block for $t'$ with reference
$t_0$, costing at most $C_a\sigma_L+e^{-8X}$.

Because adjacent permutations were combined, the only masks incident
to permutation edges before adjoining $h$ are outer endpoints or
the new interpolation lists. They have log norm at most
$(2R+2)e^{-388X}T\le e^{-380X}T$ by $s\log\ell\le R e^{-399X}T$,
$\log m\le3X$, $L_{\rm sk}\le2e^{-388X}T$ and the auxiliary center
bound. On an originally matched edge the new masks are congruent
modulo $\ell^s$. Replace its identity on the extra indices by the
repair just proved. Keep the identity on mismatched edges, charging
their full fraction. Each layer is now congruent to the target layer
modulo $\ell^{\bsim}$ and integral at all auxiliary primes. Repairs
may mix the extra indices, but their output ordering is the input
ordering of the next layer, so no new indices are required. Composition
gives $M_i$ with
\[
 \epsilon(M_i)\le E_0+R^{20}X e^{-X},\qquad
 h_{\rm row}(\{M_i:i\ne *\})\le R^{20}X q e^{-369X}T .
\]
Indeed each permutation adds at most $U_s\delta_{\rm rep}$ beyond
its old loss, and each interpolation adds at most $e^{-8X}$. The
respective joint heights per layer are bounded by
$U_sR^5 q e^{-369X}T$ and $R^5q e^{-369X}T$. The layer counts above
suffice for both estimates. In particular there is no multiplier
equal to the number of primes.

\subsection{Final assembly and the common kernel}

Apply \cref{lem:fourexpand} twice with no optional term, first from
$L_-$ to $L_+$ with $L_*=L_-$ and then from $L_+$ to $L_b$ with
$L_*=L_+$. Write these transports as $u\xrightarrow{P_0}v$ and
$v'\xrightarrow{P_1}w$. Repeat both and the intermediate list to
the product $D$ of the three lengths. Take $m^-,m^+$ to be the
masks in $u,v$, which have uniform fibers. Match $v$ to $v'$ exactly
by a permutation $H_1$, and $w$ to $x$ by $H_2$ with mismatch at
most $\delta_0=2s^3e^{-L_b/2}$. For the latter, average the box
estimate over right multiplication by $g\in\calX_{L_{\rm sk}}$,
using $L_{\rm sk}\le L_b/2$.

Restoring the channel index, set
\[
 Q_{ij}'=H_1^{-1}P_1^{-1}H_2^{-1}M_{ij}H_2P_1H_1,\qquad
 R_{ij}=Q_{ij}'P_0 .
\]
After the central translation the inverse layers act on the same
lists left translated by $\tau_{ij}$, so $Q'_{ij}$ transports $v$
to $\tau_{ij}v$. Only the middle matrix depends on the label. Thus
integrality and all required congruences follow, since inverse
ordinary blocks are again ordinary blocks.

For clarity, the numerical estimates use
\[
 \frac{\log^2T}{T}\le e^{-300X},\qquad
 \frac{L_++2L_b}{T}\le e^{-299X},\qquad
 H'=\frac{C_s e^{L_+/32}}{\gamma}\le\min(e^X,\sqrt K).
\]
The first follows from $\log T>X^2/2$, the second from the grid
bounds, and the third from $\log H'\le2\log R+B^2/64\le B^2$
and $\log K>B^4/2$. Consequently
\[
\begin{aligned}
 \frac{\log D}{T}
 &\le R^7\frac{L_++2L_b+L_e+3\log^2T}{T}
 \le4R^7 e^{-299X}+20R^7/K\le1,\\
 \frac{\sum_j h(\{R_{*j}\})}{T^2}
 &\le H'\frac{L_++2L_b+2L_e}{T}
 \le e^{-298X}+40/\sqrt K\le\zeta/4,\\
 \frac{\sum_j h(\{R_{ij}:i\ne *\})}{T^2}
 &\le H'\frac{L_++2L_b}{T}
                 + R^{21} X e^{-369X}\le e^{-200X}.
\end{aligned}
\]
Here $nq\le T/\gamma$ and $R^{21}X\le X^{22}\le e^{X/2}$.

Finally $\epsilon(P_0)\le e^{-\lambda B}$ and
$\epsilon(P_1)\le\theta=e^{-(\kappa+1)B}$. As $(\kappa+1)B<X/4$
and $\min(L_b,T/K)\ge8X$, each of $\delta_0,e^{-(10s-3)T/K}$ and
$R^{20}X e^{-X}$ is at most $\theta$. Hence
$\epsilon(Q'_{ij})\le8\theta\le e^{-\kappa B}$. Split
\eqref{eq:fourcompose} in this final product as
\[
 E_{ij}=(Q'_{ij}\otimes I_V)\Delta_{v,u}(P_0),\qquad
 E'_{ij}=\Delta_{\tau_{ij}v,v}(Q'_{ij})(P_0\otimes I_b).
\]
Every $E_{ij}$ has exactly the kernel of the first expansion error.
This proves the common codimension bound and leaves the individual
rank bound on $E'_{ij}$ unchanged. All chosen rational matrices and
their inverses reduce at every sufficiently large prime since the
lists are finite. The quotient and decoder already constructed give
the remaining assertions of \cref{thm:transport}, completing the
proof of \cref{thm:obstacle}.

\section{Counting primes jointly and separating powers}\label{sec:count}

We adapt the Witt jet and height-scale arguments of \cite{abc,vojta}
to rational lines. The obstruction in \cref{def:obstacle,thm:obstacle} concerns integer
matrices. We first explain which primes the matrices count. A prime
can detect a contact with a marked point on each of several lines at
once. We must charge that prime only once, even if all the contacts
have large multiplicity. This is the reason for using a \emph{single}
factor in the Witt polynomial construction below.

\subsection{The scale and the assertion needed for the algorithm}

We return to the setting of \cref{def:support}. In a model $M$ of
$\ZC$, fix $H\in{}^*\R$ greater than all standard integers. Recall
that $O(H)$ uses standard constants and $o(H)/H$ is infinitesimal.
For $a/b$ in lowest terms with $b>0$, our fields at scale $H$ are
\[
 h(a/b)=\log\max(|a|,b),\qquad
 k=\{u\in{}^*\Q:h(u)=o(H)\},\qquad
 L=\{u\in{}^*\Q:h(u)=O(H)\}.
\]
For an internally finite set $S$ of rational places write
$s(S)=\sum_{p\in S,\ p<\infty}\log p$. At a prime $p$ use $|p|_p=p^{-1}$.
A standard number field has its usual internal presentation by a
fixed monic irreducible polynomial and a power basis.

\begin{theorem}[Small prime support]\label{thm:small}
From an enumeration of a sufficient family $\calA$ of true matrix
obstructions one can uniformly enumerate a consistent first-order
theory $\ThPlus$ extending $\ThA$ and having property $\mathsf S$.
Explicitly, the following conclusion holds.
In every countably saturated $M\models\ThPlus$, at every scale $H$
as above, let $K/\Q$ be a standard finite Galois extension and let
$k'$ be the relative algebraic closure of $k$ in $^*K$.
Suppose a standard finite list $y_1,\ldots,y_t\in({}^*K)^\times$
has rational coordinates in $L$. Suppose further that, outside an
internally finite $S_0$ containing infinity with $s(S_0)=o(H)$, every
$y_i$ is a unit for every internal extension of the absolute value.
If $y_i/y_j\notin k'$ for $i\ne j$, the list is linearly independent
over $k'$.
\end{theorem}

The first intermediate goal is the following joint count, denoted by
$\Pline$. For standard $r\ge1$, take $y_1,\ldots,y_r\in L$
algebraically independent over $k$ and sets
$\calM_i\subset\Pone(k)$ of standard finite sizes $D_i\ge2$. Then
\begin{equation}\label{eq:line-count}
 \sum_i(D_i-2)h(y_i)\le R+o(H),\qquad
 R=\sum_{\substack{q\ {\rm prime}\\
     [y_i:1]\equiv a\bmod q\ \text{for some }i,\ a\in\calM_i}}\log q .
\end{equation}
Reduction uses primitive integral coordinates. The positive part of
the excess on the left must be $o(H)$. In this section the letters
$K,T,X$ in the construction of a matrix refer to the parameters of
$\Obs$, independently of the number field in \cref{thm:small}.

\subsection{Finite algebra used in the theory}

We use the Witt conventions of \cref{lem:wittcalc}. In particular $P=p^{s-1}$,
the coordinate of level $j$ has weight $p^j$ and energy $jp^j$,
and scalar degree means weighted degree. Write
$\partial^{[\alpha]}f=[\Xi^\alpha]f(X+\Xi)$ for Witt translation.
We give the two finite algebra assertions that we will include in
the theory. Stating the bounds is important because the model will
use them at nonstandard primes.

\begin{lemma}[Eliminating the upper coordinates]\label{lem:count-elim}
Let $s,m,a\ge1$, $n=m(s-1)$, $a_0=a$ and $a_{i+1}=a_i(1+a_i)$.
For $p>1+\sum_{i=0}^{n}a_i$, let $f\ne0$ on $m$ Witt vectors of
length $s$ have degree at most $aP$ over $\overline{\F}_p$.
Then, with $X_0^P$ denoting componentwise powers, one has
\[
 B(X_0^P)=\sum_{\wt(\alpha)\le2msP}R_\alpha\partial^{[\alpha]}f,\quad
 0\ne B,\quad \deg_{\rm ord}B\le a_n,\quad
 \deg R_\alpha\le R_0'P,\qquad R_0'=n+\sum_{i=1}^n a_i .
\]
\end{lemma}
\begin{proof}
Record an expression in the derivative ideal by a pair $(u,v)$
bounding the derivative weight and multiplier degree. Translation
by two increments and associativity express an iterated derivative
as a constant linear combination of derivatives of the summed
weight. This follows by extracting coefficients of the sum of the
increments, whose coordinates are homogeneous. The product rule then
shows that a derivative of weight $w$ changes the pair to $(u+w,v)$.

Induct on $s$, the case $s=1$ being immediate. Set $q=P/p$. In one
vector write $z,Y$ for the last two coordinates. Translation by a
penultimate increment $t$ adds
$(z^p+t^p-(z+t)^p)/p$ to $Y$, computed over $\Z$ before reduction.
The first derivative in $t$ therefore satisfies
\[
 D=\partial_z-z^{p-1}\partial_Y,\qquad D^p=\partial_Y .
\]
Indeed $D^p$ is a derivation by the binomial formula and sends $Y$
to $-(p-1)!=1$, killing every other generator. At step $i<m$ the
current nonzero polynomial $F$ has degree at most $a_iP$, hence
ordinary $Y$-degree $d\le a_i<p$. Over the field of fractions in the
remaining variables, $F,DF,\ldots,D^dF$ are independent. A first
dependence would make the span of the preceding terms $D$-stable,
yet that span would then contain $\partial_Y^jF$ for $0\le j\le d$,
of distinct degrees. The determinant of the coefficient matrix in
$1,Y,\dots,Y^d$ is nonzero and eliminates $Y$. Adding to the first
column the others multiplied by the corresponding powers of $Y$
expresses the determinant by cofactors times $D^jF$. Its degree and
the cofactor degrees are at most $a_{i+1}P$. The cost in our pair is
at most $(dq,a_{i+1}P)$. After all $m$ steps the resulting $H_1$
in the shortened vectors $U$ has degree $\le a_mP$ and pair
$(P,P\sum_{i=1}^m a_i)$ by the bound on $p$.

Write $H_1=\sum_{I<p}U^I H_I(U)^p$ by residues of exponents, with
$I<p$ componentwise. Here $\deg H_I\le a_m q$.
In the algebra with $V_{ij}^p=U_{ij}^p$, the $V^I$ for $I<p$ form
a free basis over the ring in $U$. Solve $U+T=V$ by triangular
Witt addition. Each $T_{ij}$ is homogeneous of weight $p^j$ and has
$p$th power zero. Compare coefficients of $V^I$ in
\[
 \sum_{I<p}V^I H_I(U)^p=H_1(V)
   =\sum_{L'<p}T^{L'}\partial^{[L']}H_1(U).
\]
Reduction preserves weight, and $\wt(L')\le m(P-1)$. Thus each
$H_I^p$ costs at most another $m(P-1)$ in both entries. Shortened
derivatives agree with full derivatives padded by zero since
truncation commutes with addition. Apply induction to some $H_I\ne0$
with parameter $a_m$ and take the $p$th power of the identity.
The derivative of index $\beta$ becomes that of index $p\beta$ on
$H_I^p$. Substitution costs at most
$P+m(P-1)+2m(s-1)P\le2msP$ in derivative weight and
$P\sum_{i=1}^m a_i+m(P-1)+(n-m+\sum_{i=m+1}^n a_i)P\le R_0'P$
in multiplier degree. Frobenius on the coefficients preserves the
ordinary degree bound for $B$.
\end{proof}

For a second assertion take positive integers $K,f,T,s,C$ with
$s\ge2$, $C\ge3$, $T\ge f$ and rational parameters
\[
 0<\rho<1/4,\qquad 0<\delta<D<C-1,\qquad
 D-\delta+2\rho C\le d_a<D,\qquad d_b=C.
\]
Take a nonzero $m_0\in\Z[Y_1,\ldots,Y_f]$ of ordinary degree
$\le K(C-1)$ and define
\[
 J=\lfloor\rho T\rfloor,\qquad h_a=1,\quad h_b=m_0^{T-2J},\qquad
 L_e=\lceil Kd_eT\rceil+J-\deg h_e \quad(e=a,b).
\]
Both $L_e$ are at least $J$. The integer matrices $S_{z,e}$ have
columns $|R|\le J$, rows $(e',I)$ with $|I|\le L_{e'}$, zero entries
off block $e$, and entries in that block given by
\begin{equation}\label{eq:contact-taylor}
 S_{z,e}[(e,I),R]=[u^R]\,h_e(z+u)(z+u)^I .
\end{equation}

\begin{lemma}[A simultaneous inverse for every column]\label{lem:count-columns}
Let $p$ preserve the degree of $m_0$, and $z_*\in\calZ\subseteq\Z^f$.
Suppose scalar polynomials $F_a,F_b$ on $f$ length-$s$ Witt vectors
$Z$ over $\overline{\F}_p$ have degree at most $CKP$, energy at
most $CP$, and satisfy
\[
 \deg F_a\le K(D-\delta)P,\qquad m_0(Z_0^P)\mid F_b.
\]
Suppose their jets through weight $P/2$ agree at all integer images
of $\calZ$, with nonzero common value at $z_*$. There is a polynomial
matrix $G_{\rm all}$ over $\F_p$ of degree $\le(C+4)TP$, of the
transposed size of $S_{z,e}$, such that through weight $\rho TP$
at every $z\in\calZ$,
\[
 G_{\rm all}S_{z,a}=G_{\rm all}S_{z,b},
 \qquad\text{with common jet } I\text{ at }z_* .
\]
\end{lemma}
\begin{proof}
Use two independent increments, a Witt tuple $\xi$ truncated above
weight $W=\rho TP$ and an ordinary tuple $u$ truncated above degree
$J$. Thus the $u^R$ form a free basis over the truncated ring in
$\xi$. Substitution at $z$ means $Z=\widehat z+\xi$, $Y=\bar z+u$,
where hats denote the integer image in the Witt ring and bars
reduction mod $p$. Put $U=Z_0^P$. Then $U-Y$ maps to $\xi_0^P-u$.

Let $\Phi_b=F_b^T$ and truncate the expansion of
$(F_a+(F_b-F_a))^T$ after $\lfloor2\rho T\rfloor$ factors of the
difference to get $\Phi_a$. Every omitted term maps to zero. Both
energies are at most $CTP$ and the degrees are at most $Kd_eTP$,
by the bound on $d_a$. Write $\Phi_e=H_e(U)B_e(Z)$ with $H_a=1$
and $H_b=m_0^T$. In a term of $B_e$, move all multiples of $P$ in the
exponents of base coordinates into $U$. After restoring $H_e$ this
gives $m(Z)Q(U)$ with $Q(Y)=cY^\beta H_e(Y)$. The positive levels
contribute at most their energy, so $\deg m\le CTP+f(P-1)$.
Additivity of degree in products gives $\deg Q\le Kd_eT$.

Replace each such term by
\[
 m(Z)\sum_{|\alpha|\le2J}([v^\alpha]Q(Y+v))(U-Y)^\alpha .
\]
Higher terms vanish after substitution since either more than $J$
factors supply $\xi_0^P$ or more than $J$ supply $u$. The sum
$\Psi_e$ has ordinary $Y$-degree at most $Kd_eT$ and $Z$-degree at
most $(C+1)TP+2JP$. Also $h_e(Y)\mid\Psi_e$, since at most $2J$
factors of $m_0(Y+v)^T$ supply positive $v$-degree. The two sums
have the same image $\Omega_z$ at every center, invertible at $z_*$
by its nonzero constant term and nilpotence of the increments.

For each $|\alpha|\le J$, take the truncated representative of
$u^\alpha/\Omega_{z_*}$ and replace the increments by
$Z-\widehat z_*,Y-\bar z_*$. Call the result $V_\alpha$.
It has degrees at most $W,J$ respectively. Use as entry
$(\alpha,(e,I))$ the coefficient $[Y^I](V_\alpha\Psi_e/h_e)$.
The $Y$-degree is at most $L_e$, so multiplication by
\eqref{eq:contact-taylor} gives the coefficient of $u^R$ in the
image of $V_\alpha$ times $\Omega_z$. This is independent of $e$
and equals $\ind_{\alpha=R}$ at the target. The degree is at most
$(C+1)TP+2JP+W$. Project the coefficient space linearly over
$\F_p$ onto the span of $1$, fixing $1$. The equations are linear
over $\F_p$, so the projected matrix works.
\end{proof}

\paragraph{Exactly which sentences are added.}
In addition to $\ThA$, take the following assertions.
\begin{enumerate}[label=(\roman*)]
\item For all primes and lengths, the ghost recursions for addition,
negation and multiplication have integral polynomial solutions.
Impose the formal ring identities, projection and truncation,
the length-two addition law on the subgroup supported on the last
two levels (when $s\ge2$), multiplication by
Teichm\"uller vectors, nilpotence of order $s$ for the kernel of the
base projection, triangularity and the weight and energy bounds of
\cref{lem:wittcalc}. Include the isomorphism
$\Z/p^s\Z\simeq W_s(\F_p)$ given by multiples of $1$.
\item For each fixed triple of numerals $s,m,a$, include
\cref{lem:count-elim} for all allowed primes and all finite fields
of that characteristic, with output in the input field.
\item Include the universal statement of \cref{lem:count-columns}
for finite fields and finite $\calZ$, quantifying \emph{all}
parameters including $T,K$. The output remains over the prime field.
\end{enumerate}
The first group uses formal coefficients, including the energy
inequalities for each operation. These follow from the Witt rules
of \cref{lem:wittcalc}. For (ii) embed the given finite field in
the algebraic closure, normalize a nonzero coefficient of $B$ to
one, then project coefficients to the input field fixing one.
For (iii) the output already descends. This proves ordinary truth
of all three groups. Tables for fields, sparse polynomials, equalities
of coefficients under translation, and finite computation records
give first-order formulas. Enumeration interleaves these sentences,
$\ZC$, and the selected matrix sentences. No test of the truth of a
real equality occurs in the enumeration.

Externally $V_{\omega+\omega}$ is a model. Each finite number of
rank increments above a fixed rank in it stays below $\omega+\omega$.
This gives the basic set operations and all subsets of each member,
hence full Separation by relativization and Choice by taking the
graph of an external choice function. It has the ordinary integers,
all finite tables and all real cuts, including the sequences and
graphs defining exponentials and logarithms. Thus the matrix
sentences, including the quantifier over arbitrarily large primes,
have their ordinary truth values. This proves consistency.

Inside any model, lists over $A$ are coded by graphs in
$\calP(\omega\times A)$. Induction extends finite records, and
Separation extracts their graphs. To form $\overline{\F}_p$,
successively adjoin roots of the nonconstant polynomials of degree
$\le j+1$ over the finite field at stage $j$, using least coded
irreducible factors and quotient tables. The finite stage records
are natural numbers. Identify elements agreeing at a common stage,
taking least codes as representatives. Each polynomial occurs by
some stage and all elements are algebraic. Every finite coefficient
list, including divisibility witnesses, lies in a finite subfield.
Thus (ii) and (iii) apply inside this closure. For (iii) one may keep
one center per class mod $p^s$, retaining $z_*$ in its class, since
the Witt image and the reduced Taylor matrices are identical in
each class. These arguments also explain why Replacement is
unnecessary for the internal finite constructions below. In particular, the first two
groups apply with standard $m,s,a$ and arbitrary internal primes,
whereas group (iii) must also apply with a nonstandard exponent $T$.

\subsection{Recording the contacts}

Fix a countably saturated model of $\ThPlus$ and a scale $H$.
We use the following elementary form of avoidance. An internally
finite list of at least $\exp(\eta H)$ distinct rational numbers,
for standard rational $\eta>0$, has a member transcendental over
$k(u)$ for any standard finite tuple $u$ of internal rationals.
Indeed, let $N_d$ count the monomials through degree $d$ in the
variables of $u$ and one more variable. Avoid the roots of every
polynomial of degree $\le d$ whose coefficients have heights
$\le\eta H/(4N_d)$ and which stays nonzero as a polynomial in the last
variable after specialization at $u$. This single first-order condition
excludes at most $d\,3^{N_d}\exp(\eta H/2)$ entries by counting
numerators and denominators. Finitely many standard degrees still
leave a choice. Saturation realizes all conditions, which suffice
after clearing denominators in $k(u)$. The argument quantifies over
bounded coefficients internally and requires no enumeration of $k$.

Suppose \eqref{eq:line-count} fails by at least $\sigma H$ for
standard rational $\sigma>0$. Write $z_i=(u_i,v_i)^{\mathsf t}$ for
primitive coordinates of $y_i$, and $A_{ij}=F_{ij}z_i$ for the
determinant against mark $j$, with $F_{ij}$ a primitive row of
height $o(H)$. None vanishes. Write $\ell_i=\min_j\log|A_{ij}|$
and $h_i=h(y_i)$. Any two rows have nonzero determinant of height
$o(H)$. Applying their adjugate shows that except for one minimum
all $\log|A_{ij}|$ equal $h_i+o(H)$. Complete the minimizing row
to a unimodular matrix of height $o(H)$ by the Euclidean algorithm.
The resulting pairs $\widetilde x$ have total height
$T_1\le\sum_i(\ell_i+h_i)+o(H)$.

At a prime $q$ counted by $R$, retain only $n_i(q)=\max_j\ord_q A_{ij}$
on each line, breaking ties by order of the marks. Every discarded
power divides the determinant of its row and the retained row since
$z_i$ is primitive. On summing, all discarded logarithms cost at
most the sum of the log absolute determinants of the row pairs,
which is $o(H)$. Thus
\[
 S=\sum_{q,i} n_i(q)\log q
  =\sum_i((D_i-1)h_i+\ell_i)+o(H)=O(H),\qquad
 S-R-T_1\ge3\sigma H/4 .
\]
For a large standard integer $E$ put
$a_q=\lceil\max_i n_i(q)/(2E)\rceil$, $e_i(q)=\lfloor n_i(q)/a_q\rfloor$.
The loss in replacing $\sum_i n_i(q)-1$ by
$a_q(\sum_i e_i(q)-1)$ is at most
$(r+1)(a_q-1)\le (r+1)\sum_i n_i(q)/(2E)$.
Choose $E$ making the weighted loss $\le\sigma H/4$.
Group primes by the retained rows and exponents. There are standard
finitely many groups $\nu=1,\dots,N$. Put $g_\nu=\prod_{q\in\nu}q^{a_q}$
and let $M_{\nu i}$ be the corresponding rows in the new coordinates.
The $g_\nu$ are pairwise coprime, $e_{\nu i}\le2E$, and
$d_\nu=\sum_i e_{\nu i}\ge1$.

Finally multiply each pair by its own positive integer $\le e^{\eta H}$
with $2r\eta\le\sigma/4$. By avoidance with exponent $\eta/2$ we can
make these integers algebraically independent over $k(\widetilde x)$.
The resulting $m=2r$ integers $x_j$ are independent over $k$, since
they recover the ratios $y_i$ and their odd coordinates are independent
over $k(\widetilde x)$. The forms remain primitive of height $o(H)$.
Writing $w_a=\st(h(a)/H)$ for the standard part of a bounded
height ratio, we have obtained
\begin{equation}\label{eq:count-surplus}
 g_\nu^{e_{\nu i}}\mid M_{\nu i}(x),\qquad
 \sum_\nu(d_\nu-1)w_{g_\nu}>\sum_jw_{x_j}=:W_x .
\end{equation}
Each form is supported on its own pair. The subtraction of one per
group in this inequality is precisely what the next construction
can afford.

\subsection{A common Witt factor}

Here and below the finite arguments take place inside the model
after the standard parameters have been chosen. A Witt ring polynomial
of ordinary degree $b$ has level $j$ of weight at most $bp^j$ and
energy at most $jp^j$. Indeed addition is jointly homogeneous and
multiplication homogeneous separately in its two inputs, with
the energy bounds of group (i). Induction on arithmetic expressions
then gives the claim by expanding into monomials. Substitution increases
scalar degree by at most a factor $b$ and does not increase energy.
If a ring polynomial vanishes at the center, its translated level $j$
has increment weight at least $p^j$. Expand the difference of values
in the Witt ring, where each remaining term has an increment vector
as a factor, and use the same homogeneities. This also proves that
pullback respects jet congruences.

\begin{lemma}\label{lem:common-witt}
Fix standard rational $0<\epsilon<1$. For all sufficiently large
standard $s$, then sufficiently large standard $A$, put
$b_\nu=\max(0,\lfloor(d_\nu-1-\epsilon)A\rfloor)$.
For every prime $p>2E$ there is a nonzero scalar polynomial $h$ over
$\overline{\F}_p$ in $m$ Witt vectors of length $s$ of total degree
$\le(m+1)AP$ and degree $\le(1+\epsilon)AP$ per vector with the
following property. For each $\nu$ complete the rows $M_{\nu i}$
to unimodular changes of pairs $(U_i,V_i)$, with $U_i=M_{\nu i}$.
Express $\partial^{[\alpha]}h$ in these coordinates and substitute
\[
 U_i=G^{e_{\nu i}}Y_i+\Delta_i .
\]
For every $\wt(\alpha)\le 2msP$, all coefficients of $\Delta$-weight
$\le P$ are divisible by $G_0^{b_\nu P}$. The same $G$ is used
for all $i$ in this substitution.
\end{lemma}
\begin{proof}
Set $D_1=AP$, $\tau=\epsilon/(8m(E+1))$, $t=\tau/(4m)$ and
$C_1=(2E+1)(m+1)$. Write
\[
 h_1=s-1,\quad n=mh_1,\quad a=n+1,\quad
 u=\sum_{j=1}^{h_1}1/j,\quad \Lambda=a/u,\quad
 \gamma_1=64m/(t^2u^2).
\]
Choose $s$ so $\gamma_1\le1/2$ and
$(2N+1)(C_1+1)^m\gamma_1<(\tau/(2m))^m/2$.
Then choose $A\ge4u$ so $\delta_1=mh_1^2/A\le t/8$,
$(1+\delta_1/\Lambda)^n\le2$, and
$(2E+s)(2ms+1)\le\epsilon A/2$.

Among positive-level exponent arrays of energy $\le\Lambda D_1$,
all but a fraction at most $\gamma_1$ have each vector's
positive-level weight in $[(1-t)D_1,(1+t)D_1]$. To see this, tile
the integer orthant by boxes based at $y_{ij}=jp^jI_{ij}$ with
side lengths $jp^j$. The selected boxes contain the nonnegative
integer simplex of sum $\le M_1=\lfloor\Lambda D_1\rfloor$ and lie
in the simplex of sum $\le L_1=M_1+mh_1^2P$. The ratio of the two
simplex sizes is at most $(1+\delta_1/\Lambda)^n\le2$.
For a uniform point $x$ of the larger simplex, append a slack
coordinate to obtain a uniform composition of $L_1$ into $a$ parts.
Its means are $L_1/a$ and covariances
\[
 \operatorname{Cov}(x_b,x_c)
   =\frac{L_1(L_1+a)}{a^2(a+1)}(a\ind_{b=c}-1).
\]
Indeed the generating functions for $x_b(x_b-1)$ and $x_bx_c$
for $b\ne c$ are $2z^2(1-z)^{-a-2}$ and $z^2(1-z)^{-a-2}$
respectively. Thus $\sum_j x_{ij}/(jD_1)$ has mean within
$\delta_1$ of one and variance at most $8/u^2$, using
$\sum j^{-2}\le2$ and $L_1+a\le2\Lambda D_1$.
The statistic varies by at most $\delta_1$ inside a box.
Chebyshev's inequality at $t/2$, the union bound over $i$ and the
size ratio prove the claim.

If $N_+$ arrays are allowed, the space of weight $\le(m+\tau)D_1$
and energy $\le\Lambda D_1$ has dimension at least
$N_+(\tau/(2m))^mD_1^m/2$. Indeed each typical array allows
independent base exponents up to $\lfloor\tau D_1/(2m)\rfloor$.
In the original expression, each changed expression, and each
changed expression with $U_i=G^{e_{\nu i}}Y_i$ and one $Y_{i_0}=1$
where $e_{\nu i_0}>0$, kill all atypical coefficients. Each expression
uses $m$ vectors, has energy $\le\Lambda D_1$ and weight $\le C_1D_1$.
Thus these linear conditions number at most
$(2N+1)\gamma_1 N_+(C_1D_1+1)^m$, strictly less than the dimension.
Choose a nonzero solution. In the first two kinds of expression the
total weight is at most $(m+\tau)D_1$ and every vector contributes
at least $(1-\tau)D_1$. This gives the required upper bound per
vector. In the third expression multiplication homogeneity gives
$G$-weight at least $(1-\tau)d_\nu D_1$. Its positive levels use
at most $(1+t)D_1$, so the exponent of $G_0$ is at least
$(d_\nu-1-\epsilon/2)D_1$.

To free $Y_{i_0}$, every Witt unit over the algebraic closure has
an $e_{\nu i_0}$th root. Lift a root in the base field by Newton
correction through the nilpotent base kernel, using $p>2E$.
Absorb that root into $G$ and compensate in the other $Y_i$.
Polynomial identity on the dense set of units proves the divisibility
with all variables free. For increments set $\lambda=2E+s$.
The Teichm\"uller power $[G_0]^\lambda$ is a multiple of
each $G^{e_{\nu i}}$ by expanding $(G-(G-[G_0]))^\lambda$,
since the base kernel has $s$th power zero.
Scale both the perturbations $\Delta$ and the original derivative
increments by this power. After the linear change the perturbations
are absorbed into the $Y_i$ and the unrestricted $V_i$, so
divisibility persists. Scaling level $j$ multiplies it by
$G_0^{\lambda p^j}$. Undoing the scaling costs at most
$\lambda(2ms+1)P\le\epsilon D_1/2$ in the exponent, as required.
\end{proof}

\subsection{Integer labels with small lifts}

Choose standard rational $\gamma>0$ less than a quarter of the
strict excess in \eqref{eq:count-surplus}. First choose $\epsilon$
sufficiently small, then $s,A$ as in \cref{lem:common-witt}, increasing
$A$ if necessary so that
\begin{equation}\label{eq:count-gap}
 D_d:=\sum_\nu b_\nu w_{g_\nu}>(1+\epsilon)AW_x+2\gamma A .
\end{equation}
Indeed the losses divided by $A$ are at most
$\epsilon(W_x+\sum w_{g_\nu})+\sum w_{g_\nu}/A$.
Fix $a=(m+1)A$, and write $D_B=a_n$ and $R_0'$ for the constants in
\cref{lem:count-elim}. We now build labels which will detect
\emph{any} polynomial of degree at most $D_B$ returned by elimination.

Let $\mathbf a=(x^\beta)_{|\beta|\le D_B}$ have length $l$.
There are a standard integer $M_0$ and rational $0<c<1$ such
that for every internal positive integer $t$ with $\log t=M_0H+o(H)$
there are $l$ internal integer rows, independent over $^*\Q$, of the form
\begin{equation}\label{eq:count-short}
 v_{i\beta}=u_i x^\beta+t w_{i\beta},\qquad
 0\le u_i<t,\qquad |v_{i\beta}|\le t\exp(-cH).
\end{equation}
All the integers on the right have heights $O(H)$ uniformly.
Indeed the shortest nonzero integral relation on $\mathbf a$ in
max norm has log length at least $2cH$ for some such $c$, by
independence over $k$ applied to an internal minimizer.
If $|x_j|\le e^{BH}$ take $M_0=D_B B+4$ with $B$ a standard
positive integer. A shorter congruence relation mod $t$ would
already vanish by size.

For clarity, apply the following elementary lattice argument to
$\Gamma=\Z\mathbf a+t\Z^l$ internally. At each step take a shortest
nonzero orthogonal projection of a lattice vector off the preceding
span, calling it $g_i$. These projections are rational with a common
denominator at each step, so the minimum exists. Subtract preceding
vectors in reverse order to obtain $b_i=g_i+\sum_{j<i}\mu_{ij}g_j$
in $\Gamma$ with $|\mu_{ij}|\le1/2$. Minimality applied to the
projection of $b_{i+1}$ gives $\|g_i\|_2^2\le(4/3)\|g_{i+1}\|_2^2$.
Summing the geometric series gives
$\|b_i\|_2\le(2/\sqrt3)^{l-1}\|g_l\|_2$.
Every last projection is an integral multiple of $g_l$ by minimality.
Thus $t g_l/\|g_l\|_2^2$ pairs with $\Gamma$ into $t\Z$, is integral
by testing $t$ times the coordinate vectors, and is a nonzero
congruence relation. Its norm is at least $e^{2cH}$. This proves
\eqref{eq:count-short} after reducing the multipliers mod $t$,
and $|w_{i\beta}|\le1+|x^\beta|$.

For every sufficiently large standard $K$ use a variable $\theta$
and represent each of the polynomials
\[
 X_j,\quad G_\nu,\quad Y_{\nu i},\quad Q_\nu,\quad
 V_{i\beta},\quad U_i,\quad W_{i\beta}.
\]
in the form $F=\sum_{j=0}^{n_F-1}d_{F,j}\theta^j$, with a fresh list
of digit variables for each $F$.
Set $t=\theta^{KM_0}$, $d=\prod_\nu G_\nu^{b_\nu}$ and $m_0=td$.
The set $\calZ$ of labels is the internal integer solution set of
\begin{equation}\label{eq:count-labels}
 \begin{aligned}
 M_{\nu i}(X)&=G_\nu^{e_{\nu i}}Y_{\nu i},&
 \sum_\nu Q_\nu\prod_{\mu\ne\nu}G_\mu^{b_\mu}&=1,\\
 V_{i\beta}&=U_iX^\beta+tW_{i\beta}.&&
 \end{aligned}
\end{equation}
For the target $z_*$ take $\theta=\lceil e^{H/K}\rceil$,
$X=x$, $G_\nu=g_\nu$, the indicated quotients and the short
rows of \eqref{eq:count-short}. The middle identity has solutions
$|Q_\nu|\le(N+2)g_\nu^{b_\nu}$. For pairwise coprime
$h_\nu=g_\nu^{b_\nu}$ choose residues $0\le q_\nu<h_\nu$
inverting the complementary products mod $h_\nu$ (zero for
$h_\nu=1$). The discrepancy from one is a multiple of the full
product with multiplier of absolute value $\le N+1$, so correcting
one coefficient suffices.

For each assigned value with standard part of its height ratio at most $\lambda_F$
take $n_F=\lfloor K\lambda_F\rfloor+1$ and use signed base-$\theta$
digits. This works by the strict inequality $\lambda_F<n_F/K$.
Use $w_{x_j},w_{g_\nu},M_0-c$ respectively for $X_j,G_\nu,V_{i\beta}$
and a common standard bound otherwise. Thus $f$, the number of
variables, is standard for fixed $K$. The target has
$\log\|z_*\|\le H/K+o(H)$ and
\[
 \deg F\le K\lambda_F+1\le qK,\quad
 D_0:=M_0+D_d=\st(\log|m_0(z_*)|/H),\quad
 \deg m_0\le KD_0+\sum_\nu b_\nu ,
\]
where $q$ is fixed independently of $K$. Here the degree bounds compare standard numbers. In what follows,
a degree bound written as $cP$ with an external real $c$ compares the
standard part of the degree divided by $P$ with $c$. A strict standard
margin will be left before imposing any internal rational bound.

For any internal prime $\ell\nmid\prod g_\nu$ with $\log\ell/H$
bounded below by a standard positive rational, there is a label
$z_\ell\equiv z_*\pmod{\ell^s}$ with
$\log\max(1,\|z_\ell\|)\le B_K\log\ell$, for one standard $B_K$
independent of this lower bound. To prove this, put $u=\ell^s$.
Every coefficient of $M_{\nu i}$ has magnitude $\le u$. Choose
new $G_\nu$ successively in the required classes mod $u$ and equal
to one modulo the preceding product. At each step one can take a
positive representative at most $u$ times that product, so the
final product $\Delta$ is at most $u^{2^N-1}$. Choose new $X_j$
as multiples of $\Delta^{2E}$ by residues in $[0,u)$ to match their
target classes. The quotients $Y_{\nu i}$ are integral and match
by invertibility. For the middle identity start with residues of
the original $Q_\nu$ and add the discrepancy times a bounded
solution for the new $G_\nu$ as above. The discrepancy is divisible
by $u$. Reduce $\theta,U_i,W_{i\beta}$ to residues and compute
$V_{i\beta}$ by the last equation. All values have standard
polynomial bounds in $u$ at fixed $K$. Reduce the higher digits
separately to residues, then set the constant digit to give the
required value exactly. This preserves its class and the polynomial
bounds, proving the assertion. The lifted labels need no determinant
condition.

\subsection{Two representatives of the same jets}

Choose standard rationals
$0<\delta<\min(c,\gamma A)/4$ and $D_0-\delta<D<D_0$.
We claim there is a standard integer $C>D_0+2$, independent of
$K$, such that for all sufficiently large standard $K$ the labels
above give the input to \cref{lem:count-columns} at every sufficiently
large internal prime $p$. We have
$\deg m_0\le K(C-1)$ and $\log|m_0(z_*)|\ge DH$.
Take $p$ beyond the elimination threshold, $2E$, the absolute
value of $m_0(z_*)$ and that of the nonzero target determinant of
$V$. Write $U=Z_0^P$ for the tuple of base powers and use $\equiv$
for equality of jets through $P/2$ at all labels.
For a digit polynomial $F$, $F(Z)$ uses Witt operations and $F(U)$
ordinary ones. We have $F(Z)_0^P=F(U)$, and $U$ translates to
$\bar z+\xi_0^P$, so all identities \eqref{eq:count-labels} hold
at $U$ modulo this jet congruence.

For $h$ from \cref{lem:common-witt} and $\wt(\alpha)\le2msP$ put
$H_\alpha=(\partial^{[\alpha]}h)(X(Z))$. We have
\begin{align}
 H_\alpha&\equiv d(U)L_\alpha,\qquad
 \deg H_\alpha\le(1+\epsilon)A(KW_x+m)P,\label{eq:count-der}\\
 \deg L_\alpha&\le q(1+a(2E+1)^2)KP,\qquad
 \max(\en H_\alpha,\en L_\alpha)\le(s-1)aP .\nonumber
\end{align}
The degree of $H_\alpha$ follows by vectorwise homogeneity of
translation. For each $\nu$ express the derivative in the changed
coordinates, substitute as in \cref{lem:common-witt} and discard
terms of $\Delta$-weight $>P$. Divide formally by $G_0^{b_\nu P}$.
Now substitute $G=G_\nu(Z)$, $Y_i=Y_{\nu i}(Z)$, the complementary
rows evaluated at $X(Z)$ and
$\Delta_i=M_{\nu i}(X(Z))-G_\nu(Z)^{e_{\nu i}}Y_{\nu i}(Z)$.
The discarded terms vanish in the jets since each $\Delta_i$
vanishes at each center. This gives
$H_\alpha\equiv G_\nu(U)^{b_\nu}L_{\alpha\nu}$.
The two substitutions increase degree by factors at most $2E+1$
and $(2E+1)qK$ respectively, preserving the energy bound. Multiply
by $Q_\nu(U)\prod_{\mu\ne\nu}G_\mu(U)^{b_\mu}$ and sum. The middle
identity in \eqref{eq:count-labels} proves \eqref{eq:count-der}
with $L_\alpha=\sum Q_\nu(U)L_{\alpha\nu}$. This argument never
divides by a value at a label.

If some $H_\alpha$ is nonzero at the target, use
$F_a=t(U)H_\alpha$ and $F_b=m_0(U)L_\alpha$. These have the required
degrees by \eqref{eq:count-gap} and the choice of $\delta,D$.
Otherwise apply \cref{lem:count-elim} to $h$, obtaining
\[
 B(X(U))=\sum_\alpha R_\alpha(X(Z))H_\alpha,\qquad
 B=\sum_\beta\lambda_\beta Y^\beta\ne0 .
\]
Choose a row $i$ so that $V=\sum_\beta\lambda_\beta V_{i\beta}(U)$
is nonzero at the target, possible by invertibility. Put
$W=\sum_\beta\lambda_\beta W_{i\beta}(U)$. The last label equation
gives
\[
 d(U)V-m_0(U)W\equiv\sum_\alpha T_\alpha H_\alpha,\qquad
 T_\alpha=d(U)U_i(U)R_\alpha(X(Z)).
\]
Here $U_i$ in $U_i(U)$ denotes the digit polynomial of the row
multiplier. Split monomials at the power $t(U)=\theta_0^{KM_0P}$,
writing $T_\alpha=A_\alpha+t(U)C_\alpha$ with
$\deg_{\theta_0} A_\alpha<KM_0P$. Write $b=\sum b_\nu$. Both pieces
have weight at most $q(b+1+R_0')KP$ and energy at most
$(s-1)R_0'P$. Crucially,
\[
 \deg A_\alpha\le(KM_0+b+1+sR_0')P .
\]
Indeed with $\theta$ held fixed each $X_j$ is Witt-linear in
the digits, so all digits together contribute at most
$(b+1+R_0')P$. Upper levels of $\theta$ contribute at most their
energy. Only the base level costs a term growing with $K$.

Now use
\[
 F_a=d(U)V-\sum_\alpha A_\alpha H_\alpha,\qquad
 F_b=m_0(U)\left(W+\sum_\alpha C_\alpha L_\alpha\right).
\]
They agree in the jets by \eqref{eq:count-der}, and at the target
the first equals $d(U)V\ne0$. The terms in $F_a$ have degrees
bounded respectively by $[K(D_0-c)+b+1]P$ and
$[K(D_0-2\gamma A)+b+1+sR_0'+m(1+\epsilon)A]P$.
For large $K$ these are $\le K(D-\delta)P$. In both cases
it suffices to take $C$ greater than
\[
 \max\{3,D_0+2,(s-1)(R_0'+a),
 M_0+qb+q(b+1+R_0')+q(1+a(2E+1)^2)\}.
\]
This bounds energy by $CP$ and degree by $CKP$, independently of
the number of terms. The constants are chosen before $K$.

\subsection{Producing the forbidden matrices}

Set $C_*=C+4$, $\rho=\delta/(16C)$, $\zeta=\delta/(16(C+1))$,
$d_a=D-\delta/2$ and $T=\lceil(C+1)H\rceil$. The hypotheses on
$d_a$ in \cref{lem:count-columns} hold. For each sufficiently
large standard $K$ fix the preceding labels, and use the matrices
\eqref{eq:contact-taylor}. Let $E_0$ select columns $|R|\le
j_0=\lfloor J/2\rfloor$ and put
$S_1=S_{z_*,a}E_0$, $S_2=S_{z_*,b}E_0$. They have disjoint row
supports and full column rank. Indeed replacing $(z_*+u)^I$ by
$u^I$ by triangular row operations leaves a square minor on
$|I|\le j_0$ with diagonal $h_e(z_*)\ne0$. With
$N(v)=\binom{v+f}{f}$ the sizes satisfy
\[
 r=N(L_a)+N(L_b)\le2((KC+2)T)^f,\quad d=N(j_0),\quad
 r/d\le2(2(KC+2)/\rho)^f .
\]
In particular $\log r\le T$, and $\log(r/d)\le\sqrt X$, $f^4\le X$
for every sufficiently large standard $X$ at this $K$.

If $A_0$ is the sum of absolute coefficients of $m_0$, expansion
gives $\|S_{z,e}\|\le A_0^T(2\max(1,\|z\|))^{\lceil Kd_eT\rceil+J}$.
Hence $\|z_*\|\le e^{2T/K}$ and the two log norms divided by $TH$
are at most $d_e+\rho/K+o(1)$, giving the required size bound.
Every entry of $S_2$ is divisible by $m_0(z_*)^{T-2J-j_0}$,
since only $j_0$ more factors can supply positive degree. Thus
\[
 \frac{\log\gcd(S_2)-\log\|S_1\|}{TH}
 \ge\delta/2-\rho/K-5\rho D/2-o(1)>\delta/4>\zeta T/H.
\]

Choose $\lceil e^{901X}\rceil$ primes $\ell\nmid\prod g_\nu$ with
$e^{-400X}T\le\log\ell\le e^{-399X}T$. There are enough internally.
Indeed $\binom{2n}n\ge4^n/(2n+1)$ and the power of any prime dividing
it is at most $2n$, by the factorial valuation formula. Hence
$\pi(2n)\log(2n)\ge2n\log 2-\log(2n+1)$. Taking
$n=\lfloor\exp(e^{-399X}T)/2\rfloor$ leaves more than $3^{901X}$
primes even after discarding the lower interval and $O(H)$ divisors.
The chosen cardinality is standard finite. Lift each center as above.
Then $\log\max(1,\|z_\ell\|)\le B_K e^{-399X}T\le e^{-390X}T$.

For $\bsim=\lfloor e^{-10X}T\rfloor$ form $U_\ell$ with rows
$|R'|\le J$, columns $|R|\le j_0$, taking the least nonnegative
residue of $\binom{R'}R(z_*-z_\ell)^{R'-R}$ mod $\ell^{\bsim}$
when $R'\ge R$ and zero otherwise. Taylor translation loses only
terms divisible by $\ell^{s(J+1-j_0)}$. For sufficiently large
standard $X$, $s(J+1-j_0)\ge s\rho T/2\ge\bsim$. Hence
\[
 D_\ell=(S_{z_\ell,a}-S_{z_\ell,b})U_\ell
 \equiv S_1-S_2\pmod{\ell^{\bsim}} .
\]
The expansion bound gives
$\log\max(1,\|D_\ell\|)/T^2\le
 (KC+1)B_K e^{-399X}+e^{-409X}+o(1)\le e^{-150X}$
for sufficiently large standard $X$.

For arbitrarily large internal $p\equiv1\bmod4$ preserving
$\deg m_0$, use the representatives already constructed. Such
primes occur above each bound $n$ by taking a prime divisor of
$(2n!)^2+1$, for which $2n!$ has order four. By
\cref{lem:count-columns}, $G=E_0^{\mathsf t}G_{\rm all}$ has
the required degree, satisfies $GS_1=GS_2=I_d$ at $z_*$ and
$GD_\ell=0$ at each $z_\ell$, all through weight $\rho TP$.
The auxiliary matrices were fixed before choosing $p$.

We have obtained $\neg\Obs(s,C_*,\rho,\zeta,K,X,H_0)$ in $M$
for all sufficiently large standard $K$, all sufficiently large
standard $X$ depending on $K$, and every standard $H_0$, since
$T$ is infinite. Sufficiency chooses first such a $K$ admitting
arbitrarily large $X$, then such an $X$ and $H_0$ with the positive
sentence in $\ThPlus$. This contradiction proves \eqref{eq:line-count}.

\subsection{From marks to logarithmic differentials}\label{subsec:jac-charts}

Return to a standard Galois number field $K$. For $r\ge1$ standard
and $x\in L^r$ algebraically independent over $k$, let
$E\subseteq{}^*K$ be an external finite extension of $k(x)$.
The partials $\partial_j=\partial/\partial x_j$ extend uniquely
to $E$. Indeed a derivation on the coefficients of a minimal
polynomial $Q$ forces $Dz=-(D_{\rm coeff}Q)(z)/Q'(z)$ at its root
$z$, and this prescription respects the ideal of $Q$.
A chart is an $r$-tuple of nonzero functions in $E$ with
$J_f=\det(\partial_j f_i/f_i)\ne0$. Equivalently,
$\bigwedge_i d\log f_i=J_f\,dx_1\wedge\cdots\wedge dx_r$.
For every nonempty standard finite list $\calF$ of charts we will prove
\begin{equation}\label{eq:jac-bound}
 \sum_{v\in S}\log\max_{f\in\calF}|J_f|_v\le s(S)+o(H)
\end{equation}
for any internally finite set $S$ with $s(S)=O(H)$ containing
infinity and all denominator primes of $x$, and any internal family
of extensions of the indicated absolute values to $^*K$.
The chart realizing the maximum may vary from place to place.

\paragraph{Marks over extensions.}
We first allow on each line a reduced set of marks defined over $k$,
containing infinity and consisting of at least two geometric points. Its finite part is cut out by a squarefree
polynomial in $k[T]$. Count contact by vanishing of the primitive
integral homogeneous equation mod $q$. For split sets this agrees
with \eqref{eq:line-count}, since products of primitive forms are
primitive by reduction modulo every prime.

Induct on the total number of nonrational geometric marks, where
rational here means over $k$. On a line with $l>0$ such marks let
$P$ be the monic polynomial having just those roots. Send the
marks forward by $P$ and add all finite critical values, deleting
repetitions. The new set is defined over $k$ by taking squarefree
parts of characteristic polynomials of multiplication by $P$ in
the corresponding quotient algebras. It contains $0,\infty$ and
at most $l-1$ nonrational marks. The coordinate $P(x_i)$ preserves
joint independence by algebraicity of $x_i$ over $k(P(x_i))$.

If the old and new counts are $d,d'$, the reduced inverse image
has $2+l(d'-2)$ points. Indeed all $l-1$ finite critical
multiplicities are accounted for, and infinity has one preimage.
Thus it contains $b=l(d'-2)-(d-2)$ extra points. Their homogeneous
equation has degree $b$ over $k$, obtained by removing repetitions
and the old factors from the pullback. Outside primes of weight
$o(H)$ from clearing small coefficients, a new contact therefore
comes from an old contact or this extra equation. Here monicity
ensures the homogeneous map $[P^{\rm hom}(A,B):B^l]$ takes primitive
pairs to primitive pairs locally at every good prime. Evaluating
the extra equation on primitive coordinates gives a nonzero integer
with log absolute value at most $b h(x_i)+o(H)$, bounding the extra
prime weight. On the other hand $h(P(x_i))=l h(x_i)+o(H)$.
Indeed $h(u)=\sum_v\log^+|u|_v$ for nonzero rationals by factorization.
At each place the monic term dominates for $|x_i|_v$ larger than the
maximum of one and the coefficient norms, with a factor $2l$ in
the threshold at infinity. Below that threshold the summed loss
is at most $l$ times the sum of coefficient heights plus $O(1)$.
The matching upper bound follows from the triangle inequality.
The extra $b h(x_i)$ on the left thus pays for all new primes on
the right, proving the induction.

\paragraph{Separated charts.}
Suppose each component is a nonconstant rational function of its
own variable over $k$. Mark the union of its finite zeros and poles
over the entire list and add infinity. Let $F_i$ cut out the finite
marks with integral coefficients of height $o(H)$ and let $d_i$
count all marks. For every such component $g$,
$F_i g'/g$ is a polynomial of degree at most $d_i-2$ because the
finite poles of $g'/g$ are simple and it vanishes at infinity.
Consequently the summand in \eqref{eq:jac-bound} is bounded by
\[
 U_v+c_v,\qquad
 U_v=\sum_i\left((d_i-2)\log^+|x_i|_v-\log|F_i(x_i)|_v\right),
\]
where $\sum c_v=o(H)$ by the coefficient heights and the standard
number of terms. By the rational product formula
$\sum_v U_v=\sum_i(d_i-2)h(x_i)$. Outside $S$, $U_p\ge0$ and
$U_p\ge\log p$ at every contact. Subtracting these terms from the
extended joint count proves \eqref{eq:jac-bound}.

\subsection{Allowing changes of coordinates}

Call a chart generated if it is a separated chart precomposed with
a standard finite word of the following transformations, applied to
any ordered subtuple and fixing the remaining coordinates.
At level one allow $U\mapsto e+c(U-e)$ for $e\in k$, $c\in k^\times$,
and
\[
 (X_1,\ldots,X_l)\longmapsto(1/X_1,X_2/X_1,\ldots,X_l/X_1).
\]
At level $d\ge2$ replace one coordinate by a monic polynomial
$F(U)$ of degree $d$ with coefficients polynomial in the others
over $k$. These transformations have nonzero Jacobian, hence
preserve independence. Level one already realizes every invertible
linear change and polynomial shear. Two reflections translate a
coordinate. Applying the displayed operation to $(V,U)$ and
inverting the first output divides $U$ by $V$, and reversing
multiplies it by $V$. Conjugating translations by these operations
adds arbitrary monomials. Elementary row operations then suffice.

\begin{lemma}[Paying for new primes]\label{lem:contact-interpolation}
For a transformation $b$ of level $d$ and $a\in\{0,1\}$ there is a
rational interpolation $Y=g_t(X)$ over $k$, regular in $t$ over
$k(X)$ at $0,1,\infty$ with values $\id,b,b_a$ respectively,
where $b_0=\id$, $b_1=b$. Put $\Delta=\det(\partial Y/\partial X)$.
There is a fixed standard finite list of charts $\psi(Y,t)$
generated using levels $<d$ such that, outside a fixed prime set of
weight $o(H)$, if the independent input $(x,t)$ is $p$-integral and either
$y=g_t(x)$ is nonintegral or $\Delta$ is a nonunit, then
\[
 \max_\psi|\Delta(x,t)J_\psi(y,t)|_p\ge p .
\]
\end{lemma}
\begin{proof}
Use $\lambda=4t/(1+t)^2$ for $a=0$ and
$\lambda=t^2/(2-t)^2$ for $a=1$. It takes values $0,1,a$ at the
specified points. Exclude $p\le\max(2,d)$ and primes of nonzero
small coefficients, including those in factorizations and B\'ezout
identities below. This costs $o(H)$. To detect a zero mod $p$ of
a fixed nonzero polynomial in $t$, include as final components all
its nonconstant irreducible factors $Q$. Some factor vanishes there
but $Q'$ is a unit by coprimality, so $|Q'/Q|_p\ge p$.
Otherwise we may take $t$ itself. Unchanged coordinates also give
logarithmic derivative of norm at least one. The chain rule identifies
the displayed product with the pulled-back logarithmic Jacobian,
so $dt$ terms in the earlier rows drop out.

For a dilation use $Y=e+B(U-e)$, $B=1+(c-1)\lambda$.
An exceptional output requires $|B|_p\ne1$. Use $Y-e$ in that slot,
whose pulled-back logarithmic derivative is $1/(U-e)$, and detect
the numerator or denominator of $B$ in the final slot.

For the projective change write $\lambda=A/D$ in lowest terms and use
\[
 L_0=D-A+AX_1,\quad M_0=A+(D-A)X_1,\qquad
 Y_1=M_0/L_0,\qquad Y_i=DX_i/L_0\quad(2\le i\le l).
\]
The Jacobian diagonal consists of $D(D-2A)/L_0^2$ and $D/L_0$.
If $D,D-2A,L_0$ are all units nothing needs to be paid.
Using $Y_1-c$ and the remaining $Y_i$ gives the block factor
\[
 \frac{D(D-2A)}{L_0(M_0-cL_0)}\prod_{i=2}^l X_i^{-1}.
\]
If $D$ vanishes take $c=-1$ and cancel $D$ using
$M_0+L_0=D(1+X_1)$. If $D-2A$ vanishes take $c=1$ and use
$M_0-L_0=(D-2A)(X_1-1)$. These two events are disjoint, leaving
a unit numerator. Detect $D(D-2A)$ in the last slot. If only $L_0$
vanishes take $c=0$ for the gain directly.

For a monic replacement take $Y=G(U)=(1-\lambda)U+\lambda F(U)$,
so $\Delta=G'(U)$. When $|\lambda|_p<1$ both requirements hold
automatically. Otherwise $|Y|_p,|G'(U)|_p\le|\lambda|_p$.
If $|G'(U)|_p=|\lambda|_p$, a bad prime requires
$|\lambda|_p>1$ and the component $Y$ together with a denominator
detector suffices. In the remaining case take a closest root
$\alpha$ of $G'$ in a splitting field at $p$. Then
$R=|U-\alpha|_p<1$ by the product of distances since the leading
coefficient is $d\lambda$. The coefficient of $W^j$ in
$G'(U+W)/G'(U)$ has norm at most $R^{-j}$ by factoring. Integrate
term by term to obtain $|Y-G(\alpha)|_p\le |G'(U)|_p R$, as
$p>d$. Form the monic critical-value polynomial
\[
 Q(V)=\prod_{G'(\xi)=0}(V-G(\xi))
\]
with multiplicity, of degree $d-1$. By symmetry its coefficients
belong to $k[X',\lambda,\lambda^{-1}]$ for the fixed slots $X'$.
In the Taylor expansion of $Q(G(\alpha))/Q(Y)=0$, the $i$th term
has norm at most $(B|Y-G(\alpha)|_p)^i$, where
$B=\max_{0\le j<d-1}|Q^{(j+1)}(Y)/Q^{(j)}(Y)|_p$.
The constant term is one, so $B|G'(U)|_p\ge R^{-1}>1$.
The product is the norm of a rational number and hence at least $p$.

Normalize each $Q^{(j)}$ to a monic polynomial $Q_j$ of degree
$e<d$. Its denominators can be cleared by a split polynomial $A_1(t)$
since the zeros and poles of $\lambda$ split. First replace $Y$ by
$V=A_1(t)Y$ using level one, then replace $V$ by
$A_1(t)^e Q_j(V/A_1(t))$ using level $e$ or a shear. With final
component $t$ the extra logarithmic differential of $A_1$ drops out.
This realizes the required derivative ratio. All alternatives
are listed before choosing the prime.
\end{proof}

\paragraph{One integer chooses all the local charts.}
Induct simultaneously in every dimension on the vector of counts
of transformations in the entire list, lexicographically from the
highest level down with a fixed upper level. The zero vector is
the separated case. Select a first transformation $b$ of one word
and write $f_j=\theta_j\circ b_{\tau_j}$, with $\tau_j=1$ for the
selected word and $0$ otherwise. Add the identity chart with
$\tau_j=0$ and enlarge $S$ by $2$ and the exceptional primes of
\cref{lem:contact-interpolation} for both choices of $a$. This costs
$o(H)$ and the identity has norm of logarithmic Jacobian at least
one on the added primes. At each $v\in S$ choose a maximizing
$j(v)$ by first index. Use $a=\tau_{j(\infty)}$ and write
\[
 I_j(t)=\Delta(x,t)J_{\theta_j}(g_t(x)).
\]
It takes the value $J_{f_j}(x)$ at $\tau_j$, and also at infinity
if $\tau_j=a$, by regularity and the chain rule.

Expand numerator and denominator in $t-\tau_j$ and normalize each
by its nonzero constant term. For $p\in S$ finite let $m_p$ be one
plus the largest denominator valuation among normalized coefficients
for $j(p)$. Then $t\equiv\tau_{j(p)}\bmod p^{m_p}$ preserves the
desired norm. The product $M_1=\prod p^{m_p}$ has
$\log M_1\le s(S)+\sum_c h(c)=O(H)$ over the full coefficient list.
At infinity use the expansion in $1/t$. Above $e^{CH}$ for a
standard $C$ the desired norm loses at most a factor two. Increase
$m_2$ to make $M_1\ge e^{CH}$, still with $\log M_1=O(H)$.
The Chinese remainder class in $[M_1,M_1e^{\eta H}]$ contains at
least $e^{\eta H/2}$ integers for any standard rational $\eta>0$.
Avoidance gives a $t$ transcendental over $k(x)$ in this class.
The tuple $(y,t)=(g_t(x),t)$ is in $L^{r+1}$ and independent, since
$\Delta$ specializes to one at zero and is therefore nonzero.

Enlarge $S$ to $S'$ by denominator primes of $y$ and nonunits of
$\Delta$, still at cost $O(H)$. Apply induction to
$(\theta_j(Y),t-\tau_j)$ and the compensation charts of
\cref{lem:contact-interpolation}. One transformation has disappeared
and all added ones have lower level. Multiplying all determinants by
$\Delta$ does not change their summed log maximum by the product
formula. Each prime of $S'\setminus S$ contributes at least $\log p$,
so the sum over $S$ is at most $s(S)+o(H)$. On $S$ the first family
supplies $I_{j(v)}(t)/(t-\tau_{j(v)})$. Its extra contribution is
at least $\log M_1-\log t\ge-\eta H$, apart from $\log2$ at infinity.
Letting the standard $\eta$ decrease gives \eqref{eq:jac-bound}
for all generated lists.

\subsection{Domination of algebraic charts}\label{subsec:jac-domination}

We record the absolute-value details, since we will compare
differentials of algebraic functions external to the model.
Write $F={}^*K$ and let $\Omega$ be an external algebraic closure.
A standard monic integral irreducible polynomial $P_0$ defining
$K=\Q(\theta)$ remains irreducible internally. A monic rational
factor would have integral coefficients by primitivity of products,
and its values at $\deg P_0+1$ standard integers avoiding the zeros
would be standard integer divisors. Interpolation would give a
standard factor. The Galois action and multiplication table persist
by their finite identities.

\paragraph{Internal and external extensions.}
At a finite prime the absolute value extends internally to any
finite extension of the completed rational field by
$|a|=|\det(m_a)|_p^{1/e}$ for the multiplication matrix in degree
$e$. On the coordinate unit sphere the determinant norm is bounded
above and bounded away from zero by compactness. Sequential
compactness follows by successive subsequences with stable residues
modulo $p^j$ and completeness. Scaling by base-field elements
therefore gives equivalence to the coordinate max norm. Apply the
max norm to the binomial expansion of $(a+b)^n$ and use equivalence
in both directions to bound $|a+b|^n$ by a fixed constant times
$\max(|a|,|b|)^n$. Taking $n$th roots and an internal limit proves
the ultrametric inequality. Taking a factor of $P_0$ over the
completion gives an extension to $F$. This construction also
justifies the finite splitting fields used in the interpolation
argument. Any given internal extension at $p$ is ultrametric by
the same binomial argument with the factor $n+1$.

For each given finite-place absolute value on $F$, extend it
externally to $\Omega$ as follows. Among local subrings of $\Omega$
dominating its valuation ring, take a maximal one $(R,\mathfrak m)$
under domination, using unions of chains. If
$\mathfrak m R[t]$ is proper, localization at a maximal ideal over it
shows $t\in R$. Otherwise $1=\sum_{i=0}^n a_i t^i$ with
$a_i\in\mathfrak m$ shows $t^{-1}$ is integral over $R$ for $t\ne0$.
Now $\mathfrak m R[t^{-1}]$ must be proper. Otherwise a finite
generating column $w$ including one satisfies $w=Aw$ for a matrix
over $\mathfrak m$, contradicting invertibility of $I-A$. Thus
$t^{-1}\in R$. This makes $R$ a valuation ring with the prescribed
restriction. Write $\nu$ for its ordered-group valuation.
In any polynomial relation over $F$ the minimum valuation among
nonzero terms occurs at least twice. Hence each $t\ne0$ satisfies
$d\nu(t)=\nu(b)$ for some standard $d\ge1$, $b\in F^\times$.
Assign the internal real value $|t|=|b|^{1/d}$. Common multiples
show independence of the choice, multiplicativity and compatibility
with the ordering.

At infinity any internal extension is induced by a complex embedding.
Indeed its value on the rational power basis extends continuously to
a multiplicative seminorm on $^*\R[T]/(P_0)$ by the triangle
inequality and density. This real algebra splits as a product of
real and complex fields. For completeness, internally a complex
polynomial of positive degree attains minimum modulus in a large
square by nested subdivision. If the minimum were nonzero, expand
the quotient by the central value as $1+cw^j+\cdots$, $c\ne0$.
Among powers $\omega^l$ of a primitive $2^b$th root of unity with
$2^b>2j$ some $\Re(c\omega^{lj})<0$, since their sum is zero and
$\omega^j$ is nonreal. Such roots are obtained by repeated square
roots. Moving a small distance in this direction strictly decreases
the modulus. This proves splitting over the complex field, and the
real product description follows by pairing conjugate roots.
Exactly one orthogonal idempotent of the product has seminorm one.
On the selected complex factor $N(i)=1$, and
$N(z)^n\le|\Re z^n|+|\Im z^n|\le2|z|^n$ internally. Passing to the
limit and applying the result to the inverse gives $N(z)=|z|$.
An embedding thus obtained extends externally to $\Omega$ by
successive algebraic extensions, since the internal complex field
has roots of all standard-degree polynomials. These constructions
require only pointwise extensions. They will disappear before we
take internal sums.

\paragraph{Removing algebraic functions at fixed dimension.}
Say a positive factor $C_v$ is harmless if it is bounded by a
standard $N\ge2$ at infinity and primes $\le N$, and by one
otherwise. Finite products and maxima of standard finite families
of such factors are harmless. An absolute value of a finite sum
is bounded by its largest term times a harmless factor. Our goal,
inductively on dimension, is to dominate $|J_f|_v$ for any chart
algebraic over $B=k(x)$ in $\Omega$ by
\begin{equation}\label{eq:jac-majorize}
 C_v \max_{g\in\calG}|J_g|_v
\end{equation}
with a fixed nonempty standard finite list of generated charts.
The list and the standard bound for the factors must be independent
of the place and extension.

First, for any nonzero algebraic function $a$ we can list finitely
many expressions for $d\log a$ as linear combinations of
$d\log r_i$ with $r_i\in B^\times$, such that at each place one
expression has all coefficient norms harmless. Induct on the
degree over $B$, the degree-one case being immediate.
Let $P$ be the minimal polynomial of degree $d>1$. Choose $\alpha$
from zero and the roots of $P'$ minimizing $R=|a-\alpha|_v$.
Separability gives $0<R\le|a|_v$. Write $P(\alpha+T)=\sum c_iT^i$.
Then
\[
 |c_i|_vR^i\le C_v|P'(a)|_v R .
\]
Indeed in $P'(a+T)=P'(a)\prod_\beta(1+T/(a-\beta))$ the product
has weighted coefficient max norm at radius $R$ at most one at
finite places, and weighted sum norm at most $2^{d-1}$ at infinity.
Integrate with zero constant term since $P(a)=0$, losing at most
$R\max_{1\le j\le d}|1/j|_v$ at finite places and $R$ at infinity.
Translating by $\alpha-a$ costs at most one or $2^d$, respectively.
Differentiation now gives
\[
 d\log a=\frac{\alpha}{a}\,d\log\alpha
  -\sum_i\frac{c_i(a-\alpha)^i}{P'(a)a}\,d\log c_i ,
\]
omitting terms with zero argument. All coefficients have harmless
norms, and the arguments belong to $B(\alpha)$ of degree at most
$d-1$. Apply induction to every candidate before selecting the
place. Expanding the wedge of the resulting expressions for all
components reduces \eqref{eq:jac-majorize} to rational charts,
discarding zero wedges.

\paragraph{Lowering the dimension of a rational chart.}
Dimension one is the separated case. In higher dimension choose
a direction over the infinite field $k$ where all top homogeneous
parts of the nonconstant numerators and denominators are nonzero.
Complete it to the last column of a matrix $T$, and write
$x=T(u,U)$. Up to constants the polynomials are now monic in $U$.
The linear change is generated at level one, and the same
determinant occurs on both sides on returning to $x$. Factor
over an algebraic extension of $k(u)$. Each logarithmic differential
is an integral combination of $d\log(U-\alpha)$ for roots $\alpha$.
For $s=U-\alpha$, $t=U-\beta$, distinct roots give
\[
 d\log s\wedge d\log t
  =(d\log s-d\log t)\wedge d\log(t-s).
\]
Equal roots contribute zero. Repeating the identity leaves one
factor involving $U$ in each surviving term. The others are
logarithmic differentials of root differences, so only $dU$ from
the last numerator contributes. Each term is consequently a
standard integer times $J_\theta^u/(U-\alpha)$ for a lower-dimensional
algebraic chart $\theta$ of root differences. The superscript
indicates differentiation in the base coordinates $u$.

For a monic $P(u,U)$ of degree $q$ in $U$ with root $\alpha$, put
$B_v=\max_{0\le j<q}|P^{(j+1)}(U)/P^{(j)}(U)|_v$.
Taylor expansion at $U$ of $P(\alpha)/P(U)=0$ bounds the norm of
the $j$th term by $(B_v|U-\alpha|_v)^j/|j!|_v$.
At a finite place some nonconstant term has norm at least one.
At infinity $B_v|U-\alpha|_v\le1/2$ would make their sum of norms
less than one. Thus $|U-\alpha|_v^{-1}\le C_vB_v$ with a harmless
factor. For every lower-dimensional generated chart $g$ supplied
by induction, the products $J_g^u P^{(j+1)}(U)/P^{(j)}(U)$ are
generated Jacobians. First replace $U$ by the monic normalization
of $P^{(j)}$ using a shear or a monic replacement, then apply the
word of $g$ in the base coordinates, leaving the last component
unchanged. All pairings give \eqref{eq:jac-majorize}.

Finally, take the union of the lists and a common $N$.
The two sides of the comparison, using $N$ at infinity and primes
$\le N$ and one elsewhere, involve only the original internal
absolute values and standard finite tuples. Hence the comparison
can be summed internally over $S$. The loss is at most
$(N+1)\log N=o(H)$. The generated case proves \eqref{eq:jac-bound}
in full.

\subsection{The ratios of logarithmic minors}

\begin{proof}[Conclusion of the proof of \cref{thm:small}]
List all Galois conjugates of the $y_i$ as $z_1,\dots,z_m$, including
the original entries. Let $a$ be the list of rational coordinates
in the power basis of $\theta$. The conjugate Vandermonde matrix
is invertible, so $E=k(K,a)=k(K,z_1,\dots,z_m)$. Outside $S_0$ and
the prime divisors of $\disc P_0$ its inverse has integral entries,
so the coordinates are integral. Choose a maximal independent
subtuple $x$ of $a$ over $k$, of length $r$. If $r=0$, all entries
belong to $k'$ and the hypotheses force $t\le1$. Otherwise $E$ is
finite over $k(x)$ and
\[
 B=(\partial_j z_i/z_i)_{i,j}
\]
has rank $r$ since $x$ is obtained by $K$-linear combinations of
the $z_i$. Index its nonzero maximal minors by $I$ and write them
as $J_I$. Each $z_I$ is independent over $k$, since differentiating
a polynomial relation of least degree would give a nontrivial row
dependence in characteristic zero. Thus $E$ is algebraic over
$k(z_I)$, giving relations
\[
 \sum_{j=0}^{e_I} A_{Ij}(z_I)J_I^j=0,\qquad
 A_{Ij}\in k[T_1,\ldots,T_r],\qquad A_{I e_I}\ne0 .
\]
The coordinates of all elements of $E$ lie in $L$ by the fixed
multiplication table and linear equations for inverses.

Enlarge $S_0$ to $S_1$ by the discriminant primes, numerator and
denominator primes of all nonzero coefficients of the $A_{Ij}$,
and primes up to their maximum degree. Then $s(S_1)=o(H)$.
Let $U$ further contain denominator primes of the coordinates
of every $J_I,J_I^{-1}$, so $s(U)=O(H)$ and all minors are units
outside $U$. Choose an internal family of extensions on $U$.
For each fixed $\sigma\in\Gal(K/\Q)$ compose it with $\sigma$,
using the resulting norms in the next argument. Put
\[
 M_v=\max_I|J_I|_v,\qquad
 S=S_1\cup\{p\in U\setminus S_1:M_p>1\}.
\]
At an added prime take a maximizing $I$. Then
$|A_{I e_I}(z_I)|_p<1$ or the leading term would dominate.
The leading polynomial remains nonzero modulo $p$ with degree
$<p$. Taylor expansion gives some partial derivative with unit
value at $z_I$. Take a derivative of least such order and remove
its final differentiation. The resulting polynomial $F_1$ and
coordinate $j$ satisfy
\[
 0<|F_1(z_I)|_p\le p^{-1},\qquad
 |(\partial F_1/\partial T_j)(z_I)|_p=1 .
\]
Nonvanishing follows from independence. For the upper bound write
the integral value as $Q(\theta)$ with $p$-integral coefficients,
possible by the support and discriminant exclusions. The minimal
polynomial $A$ of the residue of $\theta$ over $\F_p$ divides
$\bar Q$ and $\bar P_0$. Write $\bar P_0=A B_1$. Separability gives
$B_1(\bar\theta)\ne0$. Lifting the factorization modulo $p$ and
evaluating at $\theta$ gives $|A(\theta)|_p\le p^{-1}$ for a lift
of $A$, and then the same bound for $Q(\theta)$.

Replace component $j$ of $z_I$ by $F_1(z_I)$. Its logarithmic
Jacobian is $J_I z_{I_j}(\partial F_1/\partial T_j)(z_I)/F_1(z_I)$,
of norm at least $pM_p$. All candidate replacements come from
a standard finite list. Discard zero Jacobians, retain the original
charts too, and apply \eqref{eq:jac-bound}. It gives
\[
 \sum_{v\in S}\log M_v+\sum_{p\in S\setminus S_1}\log p
       \le s(S)+o(H),\qquad
 \sum_{v\in U}\log M_v\le o(H),
\]
as the omitted terms are nonpositive.

Return to the initial norms. Fix a nonzero minor $J_{I_0}$.
Subtract $\log|\sigma J_{I_0}|_v$ for each $\sigma,v$ from the
corresponding log maximum and sum. The total subtracted is zero
by the rational product formula for the norm of $J_{I_0}$.
Consequently every $w=J_I/J_{I_0}$ satisfies
$\sum_{v\in U}\sum_\sigma\log^+|\sigma w|_v=o(H)$.
The rational coefficients of $\prod_\sigma(T-\sigma w)$ have
height $o(H)$ by the elementary symmetric bounds, losing at most
$[K:\Q]\log2$ at infinity. Thus all minor ratios lie in $k'$.

By Cramer's rule $BB_{I_0}^{-1}$ has entries in $k'$. If there is
a relation $\sum_{i\in I} c_i y_i=0$ over $k'$ of minimal nonempty
support, differentiate it and multiply the resulting row by
$B_{I_0}^{-1}$. The partials extend to $Ek'$ and kill $k'$.
Each column now gives a relation with the original coefficients
multiplied by entries of the normalized matrix. Minimality forces
these multipliers to be constant on the support, by subtraction
of a multiple of the original relation. Thus the original logarithmic
rows agree on the support. Every ratio of two such entries has
all partials zero, so is algebraic over $k$. Indeed a transcendental
ratio could be included in a transcendence basis of $E/k$ and
differentiated to one. That derivation is an $E$-linear combination
of the original partials by uniqueness on $k(x)$. This contradicts
the assumption on ratios since the support has at least two elements.
\end{proof}

\section{Putting the algorithm together}\label{sec:end}

\begin{proof}[Proof of \cref{thm:main}]
By \cref{lem:machine,thm:sp-flat}, the failure of the crossing rule gives
a modular Euclidean plane. By \cref{thm:sp-height} a single rational
plane functional $\calH$ satisfies the simultaneous power-height
obstruction. The construction of \cref{sec:four} uses this same $\calH$
for the global inequality and the residue tests. With the transport
of \cref{thm:transport}, \cref{thm:obstacle} gives a sufficient family
$\calA$ of true sentences. Its enumeration is independent of the choice
of plane.

More explicitly, enumerate the admissible $s,C,\rho,\zeta$ and the
integers $R,B,K$ satisfying the lower bounds in \cref{sec:four}.
For each choice enumerate powers of two $Q\ge2$ with $Q^2>K$, taking
$X=Q^2B$ and $H_0=2^{X^2}+1$. Interleave these enumerations, for
example by bounding all input codes at each stage. Output the
corresponding tuple $(s,C,\rho,\zeta,K,X,H_0)$. Only comparisons of
explicit numbers enter this procedure. Neither the values of $\calH$
nor the index from which a residue test works enter the code.

Apply \cref{thm:small} to obtain a fixed enumerator for a consistent
$\ThPlus$ with property $\mathsf S$ of \cref{def:support}. Use it
as the enumerator in \cref{thm:search}. The machine first computes
the branches and then finds a certified cutoff for each nonempty list.
Since the enumerator can be fixed before the recurrence is given, the
result is a single machine on all finite inputs.
\end{proof}

\paragraph{Order of choices.}
The proof uses two different kinds of uniformity. Within a comparison
the same witness must work for many tests. Across recurrences the same
axiom enumerator must work for every input. The first requirement is
used to prove the second. The dependencies most relevant to the search
are collected in \cref{tab:choices}.

\begin{table}[htbp]
\caption{Which choices may depend on later data?}\label{tab:choices}
\centering\small
\renewcommand{\arraystretch}{1.23}
\begin{tabular}{@{}>{\raggedright\arraybackslash}p{.21\linewidth}
>{\raggedright\arraybackslash}p{.345\linewidth}
>{\raggedright\arraybackslash}p{.385\linewidth}@{}}
\toprule
Argument & Fixed first & May be chosen afterwards\\
\midrule
Crossing (\cref{sec:crossing}) &
One bad width against all admissible lists at the given bounds &
The offending four labels may depend on the proposed list.\\
Local simulation (\cref{sec:height}) &
The boundary tensors $D,Y$, then a large grid and a local array for a given power &
The seed partition may vary. Regrouping must recover that same local array.\\
Transport (\cref{sec:witt}) &
The rational matrices $R_{ij}$ for all labels and channels &
Sections and decoders may depend on the certificate prime. The decoder for a mask tuple works for all labels.\\
Counting (\cref{sec:count}) &
Standard $s,C,\rho,\zeta$ and then an admissible large $K$ &
The standard $X$ can be increased after the number of variables is known. The obstruction still covers internal $T\ge H_0$.\\
Search (\cref{sec:algorithm}) &
The axiom enumerator for $\ThPlus$ &
The progression step, branch formulas, proofs and cutoffs may depend on the recurrence.\\
\bottomrule
\end{tabular}
\end{table}

\paragraph{Where effectiveness stops.}
The argument supplies a computable output by searching proofs. It does
not estimate the length of the shortest proof found, even when the
recurrence has a small description. A cutoff proved in \eqref{eq:certificate}
need not be the least valid one, since every larger integer also gives
a valid cutoff. Two quantitative questions remain. Can the
independence argument give an explicit bound for a nondegenerate branch
directly in terms of its power-basis data? Can one replace the proof
search by a restricted class of certificates with controlled verification
cost?

\paragraph{Use of AI and scope of verification.}
GPT-6.3 Astra produced the core proof of \cref{thm:main}. We also used
AI tools to explore mathematical approaches, check intermediate arguments,
and prepare the manuscript. We take responsibility for the mathematical
claims and their presentation. The formal result used in
\cref{lem:machine} is due to the OpenAI development \cite{lean}.
\Cref{sec:count} explains how the standard finite obstruction is applied
to internal parameters.

\clearpage
\phantomsection
\addcontentsline{toc}{section}{References}
\begingroup
\small
\newcommand{\paperlink}[2]{\href{https://github.com/openai/math/tree/2c4c41bc28c6b9ea621a8ca587988cfff55c269c/preprints/#1}{\emph{#2}}}

\endgroup

\end{document}